\documentclass[12pt]{article}
\usepackage[T1]{fontenc}
\usepackage{lmodern}
\usepackage[margin=1in]{geometry}
\usepackage{amsmath,amssymb,amsthm,mathtools}
\usepackage{microtype,xcolor,enumitem,array,booktabs,longtable,float}
\usepackage{pgfplots}
\pgfplotsset{compat=1.18}
\usepackage{xurl}
\usepackage[colorlinks,linkcolor=blue,citecolor=blue,urlcolor=blue]{hyperref}
\hypersetup{pdftitle={The Abrikosov ratio in the lowest Landau level: sharp values, rigidity, and stability},pdfauthor={Qihao Cheng},pdfsubject={Lowest Landau level, Gaussian Fourier bounds, rigidity and stability}}

\numberwithin{equation}{section}
\newtheorem{theorem}{Theorem}[section]
\newtheorem{proposition}[theorem]{Proposition}
\newtheorem{lemma}[theorem]{Lemma}
\newtheorem{corollary}[theorem]{Corollary}
\theoremstyle{definition}

\newtheorem{hypothesis}[theorem]{Hypothesis}
\theoremstyle{remark}
\newtheorem{remark}[theorem]{Remark}
\newenvironment{appendixproof}{\par\pushQED{\qed}\normalfont\ignorespaces}{\popQED\par}
\newcommand{\C}{\mathbb C}
\newcommand{\R}{\mathbb R}
\newcommand{\Z}{\mathbb Z}
\newcommand{\N}{\mathbb N}
\newcommand{\OO}{\mathcal O}
\newcommand{\LLL}{\mathcal H}
\newcommand{\DD}{\mathcal D}
\newcommand{\Sch}{\mathcal S}
\newcommand{\ThetaTri}{\Theta_{\triangle}}
\newcommand{\Eset}{\mathcal E}
\newcommand{\Nodes}{\mathcal N}
\newcommand{\btri}{b}
\newcommand{\ENorm}{\mathrm N_{\!E}}

\DeclareMathOperator{\tr}{tr}

\DeclareMathOperator{\End}{End}
\DeclareMathOperator{\dist}{dist}
\DeclareMathOperator{\supp}{supp}
\DeclareMathOperator{\rank}{rank}
\DeclareMathOperator{\covol}{covol}
\title{The Abrikosov ratio in the lowest Landau level:\\
sharp values, rigidity, and stability}
\author{Qihao Cheng}
\date{}
\begin{document}
\makeatletter
\begin{center}
  {\LARGE\@title\par}
  \vspace{0.75em}
  {\large\@author\par}
\end{center}
\makeatother

\begin{abstract}
We study the fourth moment of a lowest-Landau-level field divided by
the square of its second moment, both averaged over the same region.
Assuming a planar Gaussian Fourier certificate, we prove that the
sharp lower bound on integer-flux magnetic tori is the triangular
lattice value, classify equality by the compatible triangular zero
sets, and give a global stability constant on each compatible torus.
On a disk of radius $R$, a boundary variation lowers the ratio below
the triangular value by at least $c/R$ for all sufficiently large $R$.
Under the same certificate the gain is at most $C/R$.
A direct calculation gives the Hessian at a triangular state. Its least
projective eigenvalue is asymptotically proportional to the fourth
power of the shortest reciprocal-lattice length as that length tends
to zero. Under the certificate and an additional radial interpolation
hypothesis we obtain linear control of
smooth radial correlations by the energy deficit. On growing tori a
vanishing deficit can coexist with a positive root-mean-square zero
displacement from every single crystal. We give a sufficient
condition on translation overlaps for local zero matching.
\end{abstract}
\clearpage

\section{Introduction}\label{sec:introduction}

Abrikosov's analysis of type-II superconductors posed the problem of
selecting periodic vortex states near the upper critical magnetic
field~\cite{abrikosov}. In this regime, the lowest-Landau-level
approximation to the Ginzburg--Landau energy restricts the order
parameter to the lowest eigenspace of the magnetic kinetic energy
\cite{as,kachmar}. At fixed $L^2$ norm, all of these fields have the same
magnetic kinetic energy. The fourth moment distinguishes them. Its
scale-invariant form is the Abrikosov ratio, which measures the
relative fluctuation of the superconducting density $|u|^2$. The zeros
of $u$ mark the vortex centers, so the minimization also asks what
arrangement of vortices is selected by the quartic energy.

With one flux quantum per period cell, the state space at prescribed
boundary phases is one-dimensional. Its only zero, repeated by the
periods, gives a lattice of vortices. Minimizing in this class reduces
to minimizing a Gaussian theta sum over cell shapes, and the optimum
is triangular \cite{montgomery}. On a cell with $N$ flux quanta there
are $N$ complex degrees of freedom and $N$ zeros counted with
multiplicity. The period cell and its magnetic boundary phases leave
the vortex configuration free to vary within the cell. The sharp
bound in the larger space must therefore control arbitrary LLL fields
on that cell. We show, under the Gaussian input stated below, that
even in this larger space one obtains the triangular lower bound.
A cell attains it exactly when its periods are compatible with a
triangular lattice of vortices.

The next question is how the energy detects a departure from
triangular order. On a fixed compatible cell, a small energy excess
controls both the field, up to a constant phase, and the displacement
of its zeros. The best local coefficient deteriorates as the shortest
reciprocal vector shrinks, and the scale depends on the cell shape.
On growing cells, the energy still controls radial correlations of
magnetic translates, uniformly in the flux. A small energy excess can
also coexist with a positive global matching distance of the zeros
from every single triangular lattice. This distinction motivates a
local question about the proportion of windows in which triangular
zero patterns can be found.

We also study the problem on disks, where the competitor is an entire
LLL field chosen separately at each radius and the quotient is
computed only on the disk. The plane and torus formulations have the
same bulk constant. On a disk the boundary permits a strict gain,
and the gain in the averaged quotient is comparable to the
perimeter divided by the area.

\subsection{Previous results}

For a one-flux state, the Abrikosov ratio is the Gaussian theta sum of
the reciprocal lattice \mbox{\cite[Proposition~5.5]{nier}}.
Montgomery's theta minimization therefore gives the triangular value
in the lattice class~\cite[Theorem~1]{montgomery}. For a triangular
supercell, Nier expressed the ratio using magnetic translation
overlaps and computed the Hessian of the triangular
state~\cite[Propositions~5.5 and~6.1]{nier}. These
are two distinct inputs to the larger-cell problem. The first
identifies the candidate value, and the second gives a representation
of the functional and information about its local behavior.
Table~\ref{tab:previous-results} traces the problem from its physical
formulation to the present results.

\begin{table}[H]
\centering
\small
\renewcommand{\arraystretch}{1.12}
\begin{tabular}{@{}>{\raggedright\arraybackslash}p{.13\linewidth}
  >{\raggedright\arraybackslash}p{.30\linewidth}
  >{\raggedright\arraybackslash}p{.51\linewidth}@{}}
\toprule
Year & Work & Contribution \\
\midrule
1957 & Abrikosov~\cite{abrikosov}
 & Quartic ratio for selecting periodic vortex states near \(H_{c2}\). \\
1988 & Montgomery~\cite{montgomery}
 & Triangular minimizer of the Gaussian lattice theta sum. \\
2006--2007 & Nier~\cite{nier}
 & Translation-overlap formula and Hessian on triangular supercells. \\
2007 & Cohn and Kumar~\cite{ck}
 & Fourier linear-programming bounds for Euclidean energy minimization. \\
2020 & Hedenmalm~\cite{hedenmalm}
 & Exponent-two planar discrepancy problem on disks. \\
2025 & Germain, Schwinte, and Thomann~\cite{gst}
 & Low-frequency dispersion for LLL states on strips. \\
2026 & OpenAI~\cite{atomic}
 & Gaussian certificate and radial interpolation for the triangular lattice. \\
2026 & Di Fratta and Slastikov~\cite{difratta-slastikov}
 & Sharp magnetic-periodic bound and triangular coefficient in the
 Thomas--Fermi limit for a rotating condensate. \\
\midrule
2026 & \textbf{This work}, Theorems~\ref{thm:overview}--\ref{thm:intro-radial}
 & Sharp bound (independently) and equality for arbitrary integer flux under (G),
 \(R^{-1}\) disk error, and stability estimates. \\
\bottomrule
\end{tabular}
\caption{The vortex-lattice problem and selected results on the Abrikosov ratio.}
\label{tab:previous-results}
\end{table}

Montgomery's theta minimization gives the triangular value among
one-flux lattice states \cite{montgomery}; lowest-Landau-level and
Husimi descriptions appear in \cite{nier,nv,abn}. Nier derived a
Gaussian-weighted translation formula and analyzed the Hessian on
triangular supercells \cite[Propositions 5.5 and 6.1, Corollary 6.2]{nier}.
Germain--Schwinte--Thomann proved linear stability on strips and
computed the low-frequency dispersion \cite[Theorem 1.2 and Section 5]{gst}.
Here the form factor and finite Fourier identities are derived for
all cell shapes, integer fluxes and boundary phases. Pure-state
translation identities also appear in phase-space formulations
\cite{ov2005,ov2018}. Haldane's many-body structure function and its
use with reduced density matrices involve different positivity
conditions \cite{haldane,gao}.

Di Fratta and Slastikov~\cite[Section~8 and Theorem~8.1]{difratta-slastikov}
derive the sharp lower bound for magnetic-periodic LLL states from the
Gaussian minorant of~\cite{atomic}. They identify the same coefficient
in the free-square limit and in the Thomas--Fermi functional for a
rapidly rotating condensate. We independently derived the magnetic-periodic
bound using the same Gaussian certificate. The statement and proof appear in
a working draft recorded privately on 4 November 2026 and now publicly
available~\cite{cheng-working-draft}. In the present paper the
quantitative remainders of the certificate also yield the classification
and stability of the equality states.

The Gaussian comparison is an application of the energy
linear-programming method \cite[Proposition 9.3]{ck} with the
interpolant of \cite{atomic}. Related radial Fourier interpolation
formulas are known in the plane and in dimensions eight and
twenty-four \cite{sardari,ckmrv}. Finite cyclic short-time Fourier
transforms with minimal support are classified in \cite{nicola}.
Our arithmetic argument derives the support size from an integer-shell
condition using rank one. The integer norm cone may have more than
$N$ labels, while Nicola's classification starts with minimal support.
The interpolation argument uses a bounded inverse on the specified
coefficient space. Its conclusion is the existence of test pairs
with controlled remainders.

Petrache--Serfaty's conditional crystallization result concerns
Coulomb and Riesz point energies \cite[Theorem 2]{ps}. Lebl\'e's local
coercivity estimate controls small displacements of point lattices
\cite[Proposition 3.1]{leble}. The observables here are built from
magnetic translations of a field. Gaussian Gabor frame estimates
also relate Gaussian lattice sums to lattice shape
\cite[Theorem 8.2]{faulhuber}, and Gabor duality has been used to
construct auxiliary functions for packing \cite{manin}.

The disk result concerns the exponent-two planar discrepancy of
\cite[Section 7.1]{hedenmalm}. The square-cell limit uses the
Abrikosov normalization of \cite{as,kachmar}.
Section~\ref{sec:disks} identifies the corresponding homogeneous
quartic coefficient; trapped rotating gases involve an additional
density limit \cite{nguyenrougerie,nguyenrougerieerratum}.

\subsection{Main results}

We work at magnetic field $2\pi$, identifying the plane with $\C$.
A lowest-Landau-level field has the form
$u(z)=e^{-\pi|z|^2/2}F(z)$ with $F$ entire. A period lattice $\Lambda$
with cell $Q$ of area $N\in\N$ carries $N$ flux quanta. The magnetic
boundary phases are held fixed when comparing states on $Q$.
On a bounded region $\Omega$ of positive area, write
$\langle v\rangle_\Omega=|\Omega|^{-1}\int_\Omega v$. The ratio and the
triangular benchmark are
\[
 \beta_\Omega(u)=\frac{\langle |u|^4\rangle_\Omega}
                        {\langle |u|^2\rangle_\Omega^2},
 \qquad
 \ThetaTri=\sum_{a\in A}e^{-\pi|a|^2}=1.1595952669\ldots ,
\]
where $A$ is an area-one triangular lattice. A period lattice is
\emph{compatible} if it is contained in a rotated copy of $A$.
Let $\delta(u)=\beta_Q(u)-\ThetaTri$. The disk infimum $b_R^*$ is over
nonzero entire factors with the ratio evaluated on the disk of
radius $R$.

The sharp bound and the equality classification use the planar
Gaussian certificate (G). The uniform radial estimates also use the
radial interpolation input (I). Both inputs are stated in
Section~\ref{subsec:planar-inputs}. Section~\ref{sec:main-proofs}
gives the formal statements and assembles their proofs.

\begin{theorem}[Sharp values on tori and disks, informal version of
Theorem~\ref{thm:overview}]
Under (G), every nonzero state on an integer-flux magnetic torus
satisfies $\beta_Q(u)\ge\ThetaTri$. A compatible triangular state
attains this value. On disks,
\[
 \ThetaTri-b_R^*\asymp R^{-1}
\]
as $R\to\infty$, with absolute positive comparison constants. The
limiting square-cell Abrikosov energy per unit area is $-1/(2\ThetaTri)$.
\end{theorem}

\begin{theorem}[Equality and fixed-cell stability, informal version of
Theorems~\ref{thm:intro-rigidity} and~\ref{thm:intro-dispersion}]
Under (G), equality holds exactly for states whose zeros form a
compatible triangular lattice up to translation. On a fixed
compatible cell, distance to the equality set and the largest
matched displacement of the zeros are $O(\sqrt{\delta})$ near
equality. The direct Hessian calculation gives the least quadratic
coefficient at a triangular state of order $\rho_\Lambda^4$,
where $\rho_\Lambda$ is the shortest
nonzero reciprocal length. This gives the scales $N^{-2}$ for
bounded-shape cells and $N^{-4}$ for one-row cells.
\end{theorem}

\begin{theorem}[Uniform radial stability, informal version of
Theorem~\ref{thm:intro-radial}]
Under (G) and (I), each compactly supported smooth radial test of the
magnetic translation overlaps differs from its triangular lattice
value by at most a constant times $\delta$. The constant depends on
the test and is uniform in the cell shape, flux and boundary phases.
\end{theorem}

Uniform radial control is compatible with global geometric
obstructions. A small deficit can coexist with a positive distance
from every single crystal on growing cells. On triangular supercells,
an additional bound on overlaps in one direction gives quantitative
zero matching in fixed-size windows.

\section{Overview of the proof}\label{sec:proof-overview}

The two basic steps are to express the fourth moment in terms of
magnetic translation overlaps, and then to convert the resulting
deficit into sharp variational and geometric conclusions. The first
step is carried out in Section~\ref{sec:torus}, and the second in
Section~\ref{sec:torus-rigidity}.

\subsection{Previous techniques}

The one-flux calculation uses the fact that all compatible magnetic
translations act by a phase on a one-dimensional space. Parseval
then gives the Gaussian theta sum without any free overlap weights.
For larger flux the space has dimension $N$, so different states
on the same cell give different weights. A theta comparison of cell
shapes alone does not give a lower bound for these weighted sums.

The Gaussian linear-programming argument pairs a point measure on
one side with its Fourier transform on the other \cite{ck,atomic}. To transfer it to
LLL fields, two questions matter. First, which positive measure
represents the fourth moment, and what fixes the two origin masses?
Second, what can the resulting nonnegative deficit tell us about a
state, its zero set, and the energy in a large region?

\subsection{Gaussian representation and positive Fourier weights}

Let $J$ be the positive quarter-turn, $\Lambda^*$ the reciprocal
lattice, and $v=u/\|u\|_{L^2(Q)}$. Write $T_h$ for magnetic
translation through $h$. The measure replacing the lattice counting
measure is
\[
 \mu_v=\sum_{k\in\Lambda^*}|\langle v,T_{Jk}v\rangle_Q|^2\,\delta_k ,
\]
where $\delta_k$ is the point mass at $k$. The LLL form factor relates
the $k$th Fourier coefficient of $|v|^2$ to the corresponding magnetic
overlap, with the Gaussian factor $e^{-\pi|k|^2/2}$. Parseval therefore
gives $\beta_Q(u)=\int g_1\,d\mu_v$, with $g_1(x)=e^{-\pi|x|^2}$.

The squared overlaps are matrix coefficients of the conjugation
action of the finite Weyl operators on the rank-one projection onto
$v$. Expanding this projection in the Weyl basis identifies the
finite Fourier transform of its squared overlaps. Poisson summation
then gives $\widehat\mu_v=J_*\mu_v$ on the plane. Consequently
$\mu_v$ and $\widehat\mu_v$ are positive and both have unit mass at
the origin. These normalizations allow the Gaussian minorant to
recover the sharp triangular constant.

\subsection{From the overlap deficit to sharpness and stability}

The Gaussian minorant $f$ has $f\le g_1$ and $\widehat f\ge0$.
It contacts $g_1$ at all nonzero points of $A$, and its Fourier
transform vanishes at all nonzero points of $A^*$. After separating
the origin terms, Poisson summation turns these contacts into
\[
 \delta(u)=\int_{x\ne0}(g_1-f)(x)\,d\mu_v(x)
        +\int_{\xi\ne0}\widehat f(\xi)\,d\widehat\mu_v(\xi).
\]
The two integrals are nonnegative. The one-flux triangular state
attains equality, and magnetic translation realizes every prescribed
holonomy on a compatible larger cell.

At equality the strict remainder places every nonzero overlap on an
integer shell in the squared-radius coordinate $s(x)=\sqrt3|x|^2/2$.
This restricts lengths. To recover directions and weights, we use
the Eisenstein norm and factor the finite Weyl system prime by prime.
Rank one forces the overlap weights to be the indicator of a
subgroup. The subgroup lifts to a triangular frequency lattice, and
equality in Cauchy--Schwarz converts unit overlaps into magnetic
periods of $u$. For small positive deficit, interpolation of the
values and derivatives of a radial test bounds its two Fourier
remainders by the same terms in the deficit formula. The resulting
test estimate detects the true triangular shells even though the
interpolation nodes include extra radii.

Fixed-cell stability uses two further versions of this rigidity
argument. Linearizing the forbidden overlaps gives coercivity at
the equality rays. A magnetic Bloch basis gives the full projective
Hessian, and the quadratic term of its lower branch cancels at zero
frequency. Quantifying the prime-power support argument gives a
bound valid for every state on a fixed cell. Near an equality ray,
holomorphic zero counting converts field estimates into zero
displacement bounds.

For the disk lower bound, glue the competitor inside the disk to a
triangular state outside it on a larger torus. A distance weight and
the LLL projection bound the resulting error by the perimeter. For
the matching upper bound on the disk infimum, project the first
variation of a translated triangular state restricted to the disk.
The half-plane limit of the boundary layer gives a strict gain of
the same order. The square-cell argument uses the same localization
principle together with amplitude optimization.

Finally, phase variations and grain constructions compare local and
global zero geometry. The phase energy controls changes of adjacent
phase increments, which makes many windows close to translated
triangular states. Uniform shear and two-grain states exhibit the
global mismatch even as the deficit tends to zero.

\section{Preliminaries}\label{sec:conventions}

We fix the lattice, Fourier and magnetic conventions used in the
proofs. The planar inputs are stated in Section~\ref{subsec:planar-inputs}.

\subsection{Lattices and normalizations}

Write $x=(x_1,x_2)\in\R^2$, identify it with $z=x_1+i x_2\in\C$,
and use Lebesgue area $d^2x=dx_1\,dx_2$. Thus
$x\cdot y=x_1y_1+x_2y_2$ and $|x|=(x\cdot x)^{1/2}$. Set
\[
 J=\begin{pmatrix}0&-1\\1&0\end{pmatrix},\qquad
 x\wedge y=(Jx)\cdot y=x_1y_2-x_2y_1,\qquad
 R_\theta=\cos\theta\,I_2+\sin\theta\,J
 \quad(\theta\in\R),
\]
where $I_2$ is the identity matrix. In complex coordinates $Jz=iz$
and $R_\theta z=e^{i\theta}z$. We write $\mathrm{SO}(2)=\{R_\theta:\theta\in\R\}$.

Define the length $\ell$, the vectors $a_1,a_2$, and the reference triangular lattice $A$ by
\begin{equation}\label{eq:primitive-basis}
 \ell=\sqrt{\frac{2}{\sqrt3}},\qquad
 a_1=\ell(1,0),\qquad a_2=\ell(1/2,\sqrt3/2),\qquad
 A=\{m a_1+n a_2:m,n\in\Z\}.
\end{equation}
Indeed $\det[a_1\ a_2]=\ell^2\sqrt3/2=1$ and
$|m a_1+n a_2|^2=\ell^2(m^2+mn+n^2)$, so the cell has area one and the shortest nonzero lattice vector has length $\ell$.
For any oriented lattice $\Lambda=D\Z^2$, with basis matrix
$D=[d_1\ d_2]$ and $\det D>0$, define
\[
 Q=D[0,1)^2,\qquad \covol\Lambda=|Q|=\det D,
\]
\[
 \Lambda^*=\{k\in\R^2:k\cdot\lambda\in\Z\ (\lambda\in\Lambda)\}
           =D^{-T}\Z^2,\quad D^{-T}=(D^{-1})^T .
\]
Translations of $Q$ will also be used as fundamental cells.
The dual basis of $(a_1,a_2)$ is $(-Ja_2,Ja_1)$, so $A^*=JA$.
For a reciprocal frequency $k$, the Fourier character is
$x\mapsto e^{2\pi i k\cdot x}$. Our Fourier transform is
$\widehat f(k)=\int_{\R^2}f(x)e^{-2\pi i k\cdot x}\,d^2x$.
Put
\begin{equation}\label{eq:normalizations}
 b=\ell^{-2}=\sqrt3/2,\quad s(x)=b|x|^2,\quad g_1(x)=e^{-\pi|x|^2},
 \qquad
 \ThetaTri=\sum_{a\in A}g_1(a)=1.1595952669\ldots .
\end{equation}
The positive shell coordinates are
$\Eset=\{s(a):a\in A\setminus\{0\}\}
=\{m^2+mn+n^2:m,n\in\Z\}\setminus\{0\}$.

\subsection{Magnetic translations and the state space}

Take the magnetic field to be $2\pi$. With
$\partial_{\bar z}=(\partial_{x_1}+i\partial_{x_2})/2$, define the
lowest Landau level (LLL) on the plane by
\begin{equation}\label{eq:torus-LLL}
 \DD=\partial_{\bar z}+\tfrac{\pi}{2}z,\qquad
 \DD u=0\quad\Longleftrightarrow\quad
 u(z)=e^{-\pi|z|^2/2}F(z),\quad F\ \text{entire}.
\end{equation}
The equivalence follows by applying $\partial_{\bar z}$ to
$e^{\pi|z|^2/2}u(z)$~\cite[Section~3]{as}. No plane integrability condition is imposed.
For $h\in\C$ the magnetic translation is
\begin{equation}\label{eq:magnetic-translation}
 (T_hu)(z)=e^{i\pi\operatorname{Im}(z\bar h)}u(z-h).
\end{equation}
Substitution gives $T_aT_b=e^{i\pi(a\wedge b)}T_{a+b}$.
On a period lattice suppose that the flux in units of $2\pi$ is
$N=|Q|\in\N=\{1,2,\ldots\}$. A choice of magnetic boundary phases,
or holonomy, is a map $\tau:\Lambda\to\{w\in\C:|w|=1\}$ with
\begin{equation}\label{eq:torus-cocycle}
 \tau_{\lambda+\eta}=e^{-i\pi(\lambda\wedge\eta)}\tau_\lambda\tau_\eta
 \qquad(\lambda,\eta\in\Lambda).
\end{equation}
For instance, prescribing $\tau_{d_j}=e^{i\theta_j}$ determines
$\tau_{m d_1+n d_2}=e^{i(m\theta_1+n\theta_2)-i\pi Nmn}$
for all integers $m,n$. The state space and its inner product are
\[
 \LLL_{\Lambda,\tau}=\{u\in C^\infty(\C;\C):\DD u=0,\ 
               T_\lambda u=\tau_\lambda u\ \ (\lambda\in\Lambda)\},
 \qquad \langle u,v\rangle_Q=\int_Q\overline u v\,d^2x .
\]
In particular $|u|$ is periodic. A unit state has
$\|u\|_Q^2:=\|u\|_{L^2(Q)}^2=\langle u,u\rangle_Q=1$. Its ray $[u]$ identifies
all $e^{i\theta}u$ for $\theta\in\R$. Write
$\mathbb P(\LLL_{\Lambda,\tau})$ for the set of these unit rays.

From \eqref{eq:magnetic-translation}, for $a,b,h\in\R^2$,
\begin{equation}\label{eq:torus-weyl-law}
 T_aT_b=e^{i\pi a\wedge b}T_{a+b}
       =e^{2\pi i a\wedge b}T_bT_a,\qquad T_h^{-1}=T_{-h}.
\end{equation}
If $u=e^{-\pi|z|^2/2}F$ then
\begin{equation}\label{eq:translated-entire}
 (T_hu)(z)=e^{-\pi|z|^2/2}e^{\pi z\bar h-\pi|h|^2/2}F(z-h).
\end{equation}
In particular $T_h$ preserves the plane LLL. It maps the torus space
with holonomy $\tau$ unitarily onto the space with holonomy
$\tau'_\lambda=e^{2\pi i\lambda\wedge h}\tau_\lambda$:
the norm identity follows by integrating the periodic density on the
translated cell $Q-h$. The scalar boundary rule is
\begin{equation}\label{eq:boundary}
 u(z+\lambda)=s_\lambda(z)u(z),\qquad
 s_\lambda(z)=\tau_\lambda^{-1}e^{i\pi\operatorname{Im}(z\bar\lambda)}
       \qquad(\lambda\in\Lambda).
\end{equation}
Below a \emph{section} means a function on the plane satisfying
\eqref{eq:boundary}; $L^p$ norms of sections are taken on $Q$ with
Lebesgue area. This convention also applies to sections outside the LLL.

\begin{proposition}[Dimension]\label{prop:dimension}
For every such $\Lambda,\tau$ one has
$\dim_{\C}\LLL_{\Lambda,\tau}=N$.
\end{proposition}
The proof is given in Appendix~\ref{app:proof-dimension}.

\begin{proposition}[Zero count]\label{prop:zero-count}
For $0\ne u\in\LLL_{\Lambda,\tau}$ the multiset $Z_Q(u)$ has
cardinality $N$. If $N=1$, every zero is simple and
$Z(u)=z_0+\Lambda$ for any zero $z_0$.
\end{proposition}
\begin{proof}
The local factorization $F(z)=(z-p)^{m_p}F_p(z)$ with
$F_p(p)\ne0$ defines the multiplicity $m_p$ of a zero $p$. With
$\Delta=\partial_{x_1}^2+\partial_{x_2}^2$, the distributional
identity $\Delta\log|z|=2\pi\delta_0$ and the Gaussian factor give
\[
 \Delta\log|u|=2\pi\sum_{p\in Z(u)_{\rm distinct}}m_p\delta_p-2\pi.
\]
On $\mathbb T_\Lambda$, the locally integrable periodic function
$\log|u|$ has Laplacian of integral zero by pairing with the constant
test function one. Thus $\sum_{p\bmod\Lambda}m_p=|Q|=N$.
\end{proof}

\subsection{Tools from previous work}\label{subsec:planar-inputs}

We state the planar inputs in the normalization in which they are
used. For $x$ in a Euclidean space and a nonempty set $E$ in that
space, $\dist(x,E)=\inf_{y\in E}|x-y|$. Write $\Sch(\R^2)$ for
the smooth functions whose derivatives of every order decay faster
than any inverse power of $1+|x|$. Set
\[
 I=\{0,1,3,4,7,9,12,13,16,19,21,25,27,28,31\},
\]
\[
 \Nodes=\{n\in\N:n\bmod36\in I\},\qquad h=17/50.
\]
The modular calculation in Section~\ref{sec:certificate} gives
$\Eset\subset\Nodes$. Throughout the paper, \textup{(G)} and
\textup{(I)} denote the following hypotheses.

\smallskip
\noindent\textbf{Gaussian certificate (G).}
There are a real radial $f\in\Sch(\R^2)$ and a constant $a_0>0$ such that
\[
 f(a)=g_1(a)\quad(0\ne a\in A),\qquad
 \widehat f(k)=0\quad(0\ne k\in A^*),
\]
\[
 \min\{g_1(x)-f(x),\widehat f(x)\}
 \ge a_0 e^{-\pi h s(x)}\dist(s(x),\Nodes)^2
 \qquad (x\in\R^2).
\]
\noindent\textbf{Radial interpolation (I).}
Let $\varphi$ belong to $C_c^\infty([0,\infty);\R)$, the space of restrictions of
smooth real functions to the half-line with compact support there.
There are real radial Schwartz functions $F_1$ and $F_2=\widehat F_1$
with profiles $\psi_i$ defined by $F_i(x)=\psi_i(s(x))$ such that
\[
 (\psi_1(n),\psi'_1(n))=(\varphi(n),\varphi'(n)),\qquad
 (\psi_2(n),\psi'_2(n))=(0,0)\qquad(n\in\Nodes),
\]
\[
 \sup_{s\ge0}\left|\frac{d^2}{ds^2}
         \big(e^{\pi hs}\psi_i(s)\big)\right|<\infty\qquad(i=1,2).
\]
The proposed Gaussian construction is described in \cite{atomic}.
Sections~\ref{sec:certificate} and~\ref{sec:linear-shell} state the
estimates taken from it and derive (G) and (I), including an
admissible value of $a_0$ and a bound for the interpolation operator.
The torus lower bound uses only the contacts and signs in (G).
Equality classification and the explicit global stability estimate
use the lower bound for the two remainders in (G). The uniform estimates for radial observables
also use (I). The local Hessian calculation, the disk trial state
and the geometric constructions on large cells have direct proofs.

\subsection{The reproducing projection}

For $z,w\in\C$ put
\begin{equation}\label{eq:kernel}
 K(z,w)=e^{-\pi(|z|^2+|w|^2)/2+\pi z\bar w},\qquad
 |K(z,w)|=e^{-\pi|z-w|^2/2}.
\end{equation}
Write $Pv(z)=\int_\C K(z,w)v(w)\,d^2w$ when $v$ is bounded or
in $L^2(\C)$. The Gaussian bound gives absolute convergence at every
$z$ in both cases.

\begin{proposition}[Plane and torus projections]\label{prop:projector}
On $L^2(\C)$, $P$ is the orthogonal projection onto the closed
subspace of LLL fields. If $H$ is entire and
$|H(w)|\le C e^{\pi|w|^2/2+C_1|w|}$ for constants $C,C_1\ge0$, then
\begin{equation}\label{eq:reproduce}
 \int_\C e^{-\pi|w|^2+\pi\zeta\bar w}H(w)\,d^2w=H(\zeta)
       \qquad(\zeta\in\C).
\end{equation}
For sections with fixed holonomy, let
\[
 K_Q(z,w)=\sum_{\lambda\in\Lambda}K(z,w+\lambda)s_\lambda(w),
 \qquad \Pi_Q v(z)=\int_Q K_Q(z,w)v(w)\,d^2w.
\]
Then $\Pi_Q$ is the orthogonal projection from cell $L^2$ onto
$\LLL_{\Lambda,\tau}$. On a bounded section it equals the plane
kernel integral on the magnetic extension.
\end{proposition}
\begin{proof}
Polar integration gives the squared norms $n!/\pi^n$ for $z^n$ in
the plane holomorphic space of weight $e^{-\pi|z|^2}$. Angular
orthogonality on each circle and monotone convergence in the radius
show that the Taylor series of each element converges in that norm.
Summing the orthonormal monomial kernels gives
$\sum_{n\ge0}(\pi z\bar w)^n/n!=e^{\pi z\bar w}$. Conversely any
square-summable normalized coefficient sequence converges locally
uniformly by Cauchy--Schwarz and the same exponential sum. This proves
closedness and the plane projection formula after multiplication by
the two Gaussian factors. For $0<r<1$ apply the resulting reproduction
identity to $w\mapsto H(rw)$, an element of the weighted space.
The majorant $C e^{-\pi|w|^2/2+(C_1+\pi|\zeta|)|w|}$ permits
$r\uparrow1$ and proves \eqref{eq:reproduce}.

Folding the plane integral over the translates $Q+\lambda$ gives
$K_Q$. Its sum and all derivatives converge uniformly on compact
sets by Gaussian decay. In particular
$e^{\pi|z|^2/2}K_Q(z,w)$ is entire in $z$. Directly from the
definition of the kernel,
\[
 K(z+\lambda,w+\lambda)
 =s_\lambda(z)\overline{s_\lambda(w)}K(z,w),\qquad
 s_{-\lambda}(z)=\overline{s_\lambda(z-\lambda)} .
\]
These identities give \eqref{eq:boundary} for the output and
$K_Q(z,w)=\overline{K_Q(w,z)}$ by reindexing $\lambda\mapsto-\lambda$.
The cell operator is therefore self-adjoint with range in the LLL.
Every cell LLL field has bounded modulus and satisfies the growth
hypothesis of \eqref{eq:reproduce} for its entire factor. Hence the
operator fixes every vector in that range space, proving the claim.
\end{proof}

\begin{lemma}[Uniform projection error]\label{lem:projection-error}
For every smooth section $v$ the following estimates hold:
\begin{equation}\label{eq:projection-error}
 v(z)-\Pi_Q v(z)=\frac1\pi\int_\C
       \frac{K(z,w)}{z-w}(\DD v)(w)\,d^2w,\qquad
 \|v-\Pi_Q v\|_{L^4(Q)}\le\sqrt2\|\DD v\|_{L^4(Q)} .
\end{equation}
\end{lemma}
The proof is given in Appendix~\ref{app:proof-projection-error}.

\subsection{Variational quantities and overlap measures}

For a bounded measurable $\Omega\subset\R^2$ of positive area write
$\langle f\rangle_\Omega=|\Omega|^{-1}\int_\Omega f\,d^2x$. If
$0<\int_\Omega|u|^2<\infty$ and $\int_\Omega|u|^4<\infty$, define
\begin{equation}\label{eq:beta}
 \beta_\Omega(u)=\frac{\langle|u|^4\rangle_\Omega}
                        {\langle|u|^2\rangle_\Omega^2},
 \qquad \delta(u)=\beta_Q(u)-\ThetaTri
 \quad(0\ne u\in\LLL_{\Lambda,\tau}).
\end{equation}
Thus $\beta_\Omega(cu)=\beta_\Omega(u)$ for $0\ne c\in\C$.

Let $B_R=\{z\in\C:|z|<R\}$ for $R>0$ and define
\[
 b_R^*=\inf_{F\ {\rm entire},\ F\not\equiv0}
           \beta_{B_R}(e^{-\pi|\cdot|^2/2}F).
\]
Write $Z(u)$ for the zeros of the entire factor of $u$ in the plane,
counted with their orders of vanishing, and
$Z_Q(u)=Z(u)/\Lambda$ for the corresponding multiset in the torus
$\mathbb T_\Lambda=\R^2/\Lambda$. The torus distance is
$d_\Lambda(x,y)=\min_{\lambda\in\Lambda}|x-y-\lambda|$ for any lifts
of $x,y$. For unit rays put
\[
 d([u],[v])=\min_{\theta\in\R}\|u-e^{i\theta}v\|_{L^2(Q)}
            =\sqrt{2-2|\langle u,v\rangle_Q|},
\]
\[
 \mathcal Z_{\Lambda,\tau}=\{[v]:v\in\LLL_{\Lambda,\tau},\ \|v\|_{L^2(Q)}=1,\ \delta(v)=0\}.
\]
The distance from $[u]$ to a set of rays is the infimum of $d$ over
that set. Call $\Lambda$ compatible with a triangular lattice if
$\Lambda\subset R_\theta A$ for some $\theta\in\R$.

Write $\rho_\Lambda=\min_{k\in\Lambda^*\setminus\{0\}}|k|$
for the shortest nonzero reciprocal length.

For a point $k$ write $\delta_k$ for its unit point mass.
For a unit state $u$ the overlap measure is
\[
 \mu_u=\sum_{k\in\Lambda^*}|\langle u,T_{Jk}u\rangle_Q|^2\,\delta_k .
\]
Its weights are squared correlations of fields under translation.
For a tempered measure $\mu$ we define its distributional Fourier
transform by $\langle\widehat\mu,\phi\rangle=
\langle\mu,\widehat\phi\rangle$ for $\phi\in\Sch(\R^2)$, using
bilinear distributional pairing.

\section{Translation overlaps and Gaussian Fourier estimates}\label{sec:torus}

We prove the sharp bound by representing the quartic ratio as a
Gaussian integral against a positive translation-overlap measure.
Its Fourier transform is also positive. The same representation
supports a quantitative comparison with triangular radial sums.

\begin{theorem}[Sharp torus bound]\label{thm:torus-bound}
Assume the Gaussian signs and contacts in (G). For each
$0\ne u\in\LLL_{\Lambda,\tau}$ and $v=u/\|u\|_{L^2(Q)}$ one has
\begin{equation}\label{eq:torus-bound}
 \beta_Q(u)\ge\ThetaTri .
\end{equation}
More precisely, with $f$ as in (G),
\begin{equation}\label{eq:two-slacks}
 \delta(u)=\int_{x\ne0}(g_1-f)(x)\,d\mu_v(x)
          +\int_{\xi\ne0}\widehat f(\xi)\,d\widehat\mu_v(\xi).
\end{equation}
If $\Lambda\subset R_\theta A$ for some $\theta$, equality is
attained for every compatible boundary phase map $\tau$.
\end{theorem}
Section~\ref{sec:certificate} obtains a quantitative certificate
from the planar Gaussian estimates. We derive the form factor and
the finite Weyl Fourier identity in the next two subsections.
Section~\ref{sec:linear-shell} constructs the radial test functions
used for near equality. The last subsection combines these estimates
to prove Theorem~\ref{thm:torus-bound} and the radial bounds.

\subsection{A quantitative Gaussian certificate}\label{sec:certificate}

The Fourier transform of a real radial Schwartz function on $\R^2$ is
again real and radial. Here $\Sch(\R^2)$ denotes the space of smooth
functions $f$ for which
$\sup_{x\in\R^2}|x^\gamma\partial^\nu f(x)|<\infty$ for all
multi-indices $\gamma,\nu\in\Z_{\ge0}^2$. The estimates
needed for $g_1(x)=e^{-\pi|x|^2}$ apply at the positive nodes $\Nodes$ of Section~\ref{sec:conventions} and in the intervals between them.
Indeed $s(ma_1+na_2)=m^2+mn+n^2$, where $s(x)=b|x|^2$ and
$b=\sqrt3/2$. Modulo $4$ this quadratic form has residues
$0,1,3$, and modulo $9$ it has residues $0,1,3,4,7$ by direct
enumeration. The simultaneous residue classes modulo $36$ give $I$.
Since $A^*=JA$, the positive radii of the dual lattice give the same
subset of $\Nodes$.

Use $t\ge0$ for the independent variable of a squared-radius
profile. Define
\begin{align*}
 h&=17/50, &\kappa_0&=\pi/36,
 &P(t)&=\prod_{j\in I}[2\sin(\kappa_0(t-j))]^2,\\
 Q_1&=\tfrac12P''(1), &z&=\frac{1}{\pi(1/b-h)},
 &\mathfrak d&=Q_1 z e^{1/z}.
\end{align*}
The zero of $P$ at $1$ has order two and the remaining factors are
positive there, so $Q_1>0$. Also $z>0$ and $\mathfrak d>0$. Put
\[
 G(t)=Q_1 z e^{(1-t)/z}.
\]
Then $\mathfrak d^{-1}e^{-\pi ht}G(t)=e^{-\pi t/b}$.
For a twice differentiable profile $H$ and $m>0$, define its
second divided difference from $m$ by
\[
 U_m H(v)=
 \begin{cases}
 [H(m+v)-H(m)-vH'(m)]/v^2,&v\ne0,\\
 H''(m)/2,&v=0.
 \end{cases}
\]

\begin{hypothesis}[Atomic estimates for the Gaussian]\label{hyp:atomic-gaussian}
Assume that there exist real $C^2$ profiles $J_1,J_2$ on $[0,\infty)$
with the following three properties.

\emph{Fourier pair and interpolation.} Put
$f_i(x)=\mathfrak d^{-1}e^{-\pi h s(x)}J_i(s(x))$ for $i=1,2$.
Then $f_1,f_2\in\Sch(\R^2)$, $\widehat f_1=f_2$, and, for every
$m\in\Nodes$,
\[
 (J_1(m),J'_1(m))=(G(m),G'(m)),\qquad
 (J_2(m),J'_2(m))=(0,0).
\]

\emph{Estimates near the first seven nodes.}
In each row, for every $v$ in the indicated closed interval, the
last two entries are lower bounds for the displayed divided
differences.
\[
\begin{array}{c|c|r|r}
 m&v& U_m(G-J_1)(v)&U_mJ_2(v)\\ \hline
 1&[-1,0]&.032&.032\\
 1&[0,1]&.00053652&.007\\
 3&[-1,1/2]&.00039&.00081\\
 4&[-1/2,3/2]&.00031&.00081\\
 7&[-3/2,1]&.00264&.00264\\
 9&[-1,3/2]&.00374&.00374\\
 12&[-3/2,1/2]&.00184&.00184\\
 13&[-1/2,3/2]&.00184&.00184
\end{array}
\]

\emph{Curvature beyond the near region.} Set
$J_1^0=J_1+.006P$ and $J_2^0=J_2-.006P$. For $i=1,2$ require
\[
 \frac{|(J_i^0)''(t)|}{2}\le
 \begin{cases}
 .0140109,&29/2\le t\le23,\\
 .00008363,&t>23.
 \end{cases}
\]
\end{hypothesis}

These are the analytic inputs from the atomic construction at Gaussian
parameter one \cite[Proposition~5.1, Lemmas~4.1 and 6.1--6.3,
and the proof of Proposition~6.4]{atomic}. For example, at $m=4$ the
two polynomial tests for the divided differences have margins
$.00047$ and $.00097$ before the approximation
error $.00016$ is subtracted. In the exceptional right half-cell at
$m=1$, the direct-side comparison has margin $.003$ and the error is
at most $46\cdot10^{-5}+1160\cdot3\cdot10^{-9}+.002=.00246348$.
The hypothesis states the needed bounds on the functions themselves.

\begin{proposition}[A quantitative Gaussian certificate]
\label{prop:quantitative-certificate}
Assume the estimates in Hypothesis~\ref{hyp:atomic-gaussian} and let
$a_0=.00024037/\mathfrak d$.
There is a real radial $f\in\Sch(\R^2)$ such that
\[
 f(a)=g_1(a)\quad(0\ne a\in A),\qquad
 \widehat f(a^*)=0\quad(0\ne a^*\in A^*).
\]
Writing $\dist(t,X)=\inf_{r\in X}|t-r|$ for real $t$ and a
nonempty $X\subset\R$, one has for all $x\in\R^2$
\begin{equation}\label{eq:lower}
 \min\{g_1(x)-f(x),\,\widehat f(x)\}
 \ \ge\ a_0 e^{-\pi h s(x)}\dist(s(x),\Nodes)^2 .
\end{equation}
\end{proposition}
\begin{proof}
Take $f=f_1$, so $\widehat f=f_2$. The value conditions follow from
the node identities and the inclusion of the lattice radii in $\Nodes$.
Set $D_1=G-J_1$ and $D_2=J_2$. Since $D_i(m)=D_i'(m)=0$,
$D_i(m+v)=v^2U_mD_i(v)$. The table covers $0\le m+v\le29/2$,
and each lower bound exceeds $.00024037$. This also deals with
$t=0$, for which $\dist(0,\Nodes)=1$.

For $t\ge29/2$ we need a lower bound on the elementary product $P$.
Let $\mathcal R=36\Z+I$, let $m\in\mathcal R$ be a nearest node to
$t$, and let $m_-,m_+$ be its two neighboring nodes. On the closed
interval $[(m_-+m)/2,(m+m_+)/2]$ the logarithm of
$P(t)/(t-m)^2$ is concave, using the continuous value at $t=m$.
Indeed $(\log|\sin(\kappa_0 u)|)''=-\kappa_0^2/\sin^2(\kappa_0 u)$
and $(\log|\sin(\kappa_0 u)/u|)''\le0$ by
$|\sin(\kappa_0 u)|\le\kappa_0|u|$. Thus a lower bound on the two
endpoint quotients is a lower bound throughout that cell.

Here is a finite rational evaluation of the endpoints. For consecutive
$a,c$ in $I\cup\{36\}$, put $y=(a+c)/2$,
$d_j=\min(|y-j|,36-|y-j|)$, $x_j=(314159/100000)d_j/36$, and
$p(x)=x-x^3/6+x^5/120-x^7/5040$. The alternating Taylor bound and
$314159/100000<\pi$ give
$0\le p(x_j)\le\sin(\pi d_j/36)$ since $d_j\le18$.
For these fifteen midpoints, in increasing order, define
$L_y=\lfloor1000 (y-a)^{-2}\prod_{j\in I}[2p(x_j)]^2\rfloor$.
Rational substitution gives the ordered vector
\[
\begin{split}
 (L_y)_y={}&(165,120,54,481,656,1118,337,3129,\\
             &\hspace{1em}9256,8189,19078,2346,706,6804,14109).
\end{split}
\]
Periodicity gives
$P(t)\ge .054(t-m)^2$ on every cell. The four midpoint bounds at
$29/2,35/2,20,23$ have $L_y>3000$,
so $P(t)\ge3(t-m)^2$ for $29/2\le t\le23$, taking $m=16,19,21$
in the three successive cells.

For $t>23$ choose a nearest $m\ge25$. In both ranges $m\in\Nodes$
and the segment from $m$ to $t$ lies in the same curvature range.
Write $K$ for the corresponding curvature bound. Since $P(m)=P'(m)=0$,
the jets of $J_i^0$ at $m$ agree with those of $J_i$. Taylor's
integral remainder and $G''\ge0$ therefore give
\[
 \min\{D_1(t),D_2(t)\}\ge .006P(t)-K(t-m)^2 .
\]
The two coefficients obtained are $.006\cdot3-.0140109=.0039891$
and $.006\cdot.054-.00008363=.00024037$. Since
$|t-m|\ge\dist(t,\Nodes)$ in every case, multiplication by
$e^{-\pi ht}/\mathfrak d$ proves \eqref{eq:lower}.
\end{proof}

The fixed formalization of \cite{atomic} contains the theorem
\texttt{sharp\_gaussian\_minorants} for all positive Gaussian
parameters. At parameter one its contact conditions in our Fourier
convention are $f|_{A\setminus\{0\}}=g_1|_{A\setminus\{0\}}$ and
$\widehat f|_{A^*\setminus\{0\}}=0$. The proof above specifies the
additional estimates on the particular interpolant that give the
two quantitative remainders in \eqref{eq:lower}.

\subsection{The form factor and the fourth moment}

For $k\in\Lambda^*$, $\lambda\wedge Jk=\lambda\cdot k\in\Z$, so
$T_{Jk}$ is an operator on the fixed holonomy space. The following
Gaussian factor relates a translation overlap to a Fourier
coefficient of the density.

\begin{proposition}[Form factor]\label{prop:form-factor}
For $u\in\LLL_{\Lambda,\tau}$ and $k\in\Lambda^*$ one has
\begin{equation}\label{eq:form-factor}
 \Pi_Q(e^{-2\pi i k\cdot z}u)
   =e^{-\pi|k|^2/2}T_{Jk}u .
\end{equation}
For $u\ne0$, set $v=u/\|u\|_{L^2(Q)}$. For each $j\in\Z^2$ define
\begin{equation}\label{eq:measure}
 k_j=D^{-T}j,\quad U_j=T_{Jk_j},\quad
 q_j=|\langle v,U_jv\rangle_Q|^2,\qquad
 \mu_v=\sum_{j\in\Z^2}q_j\delta_{k_j}.
\end{equation}
Then
\begin{equation}\label{eq:beta-overlap}
 \beta_Q(u)=\sum_{j\in\Z^2}e^{-\pi|k_j|^2}q_j=\int_{\R^2}g_1\,d\mu_v .
\end{equation}
\end{proposition}
\begin{proof}
Identify $k$ with $k_1+ik_2$, so $Jk=ik$. For $u=e^{-\pi|z|^2/2}F$
write $e^{-2\pi i k\cdot w}=\exp[-\pi i(\bar k w+k\bar w)]$ and use
\eqref{eq:reproduce} at $\zeta=z-ik$ with $H(w)=e^{-\pi i\bar k w}F(w)$.
The growth condition follows from boundedness of $|u|$. Since the
multiplier is $\Lambda$-periodic, folding gives
\[
 \Pi_Q(e^{-2\pi i k\cdot z}u)(z)
   =e^{-\pi|z|^2/2}e^{-\pi i\bar k(z-ik)}F(z-ik).
\]
This is \eqref{eq:form-factor} by \eqref{eq:translated-entire}.
For the density $\varrho=|u|^2$, its coefficient
$\varrho_k=N^{-1}\int_Q\varrho(z)e^{-2\pi i k\cdot z}\,d^2z$
therefore satisfies
$\varrho_k/\varrho_0=e^{-\pi|k|^2/2}\langle v,T_{Jk}v\rangle_Q$,
by self-adjointness of $\Pi_Q$. Substitution in
$N^{-1}\int_Q\varrho^2=\sum_{k\in\Lambda^*}|\varrho_k|^2$
proves \eqref{eq:beta-overlap}.
\end{proof}

\subsection{Finite Weyl duality and the two origin atoms}

The matrix identity $NJD^{-T}=DJ$ follows by multiplying out the
two-by-two matrices with $\det D=N$. If $j$ is replaced by $j+Nn$,
the additional displacement is $DJn\in\Lambda$ and $U_j$ changes by
a scalar of modulus one. Thus $q_j$ descends to
$G=(\Z/N\Z)^2$. Write $U_j$ on this group using one lift per class;
scalar changes leave all conjugations and squared overlaps invariant.
Equation~\eqref{eq:torus-weyl-law} gives $q_{-j}=q_j$, and unitarity
gives $0\le q_j\le q_0=1$.

\begin{proposition}[Pure-state self-duality]\label{prop:selfdual}
For $j,l,h\in G$ one has
\begin{align}
 U_jU_l&=e^{2\pi i(j\wedge l)/N}U_lU_j,
 &\operatorname{tr}(U_j^*U_l)&=N\mathbf1_{\{j=l\}},
 \label{eq:weyl}\\
 \frac1N\sum_{j\in G}q_je^{-2\pi i j\cdot h/N}&=q_{Jh},
 &\sum_{j\in G}q_j&=N .
 \label{eq:qconstraints}
\end{align}
Here $U^*$ is the Hilbert space adjoint, $\operatorname{tr}$ is the
finite-dimensional trace and $\mathbf1_E$ the indicator of $E$.
As tempered measures,
\begin{equation}\label{eq:measure-self-duality}
 \widehat\mu_v=J_*\mu_v,\qquad
 \mu_v\ge0,\quad\widehat\mu_v\ge0,\qquad
 \mu_v(\{0\})=\widehat\mu_v(\{0\})=1 .
\end{equation}
\end{proposition}
\begin{proof}
The commutator follows from $\det(JD^{-T})=1/N$. For nonzero $j$
there exists $l$ with $j\wedge l\ne0\bmod N$ (take a coordinate
vector). Conjugation by $U_l$ then shows that $\tr U_j=0$.
Applying this to $l-j$ gives the trace identity. The Hilbert space
$\End(\LLL_{\Lambda,\tau})$ of all linear operators has dimension
$N^2$ and inner product
$\langle X,Y\rangle_{\rm HS}=\tr(X^*Y)$; the $U_l/\sqrt N$ form an
orthonormal basis.

Set $P_vw=v\langle v,w\rangle_Q$, the rank-one orthogonal projector.
The maps $R_jX=U_jXU_j^*$ form a unitary representation of $G$ on
the operator space. Direct multiplication gives
$q_j=\langle P_v,R_jP_v\rangle_{\rm HS}$ and
$R_jU_l=e^{-2\pi i j\cdot Jl/N}U_l$.
For the character $j\mapsto e^{2\pi i j\cdot h/N}$, its orthogonal
projector is $N^{-2}\sum_{j\in G}e^{-2\pi i j\cdot h/N}R_j$
by the character sum on $G$. Its range is spanned by $U_{Jh}$,
since $-J(Jh)=h$. Pairing its value at $P_v$ with $P_v$ gives
\[
 \frac1{N^2}\sum_{j\in G}q_je^{-2\pi i j\cdot h/N}
       =N^{-1}|\tr(U_{Jh}^*P_v)|^2=N^{-1}q_{Jh}.
\]
This also gives the mass identity on taking $h=0$.

Write $L=ND^{-T}\Z^2$ for the period of the weights in reciprocal
coordinates. Its covolume is $N$ and its dual is $L^*=D\Z^2/N$.
Poisson summation on $k_j+L$, for each of the $N^2$ residue classes,
gives
\begin{equation}\label{eq:overlap-Poisson}
 \widehat\mu_v=\sum_{h\in\Z^2}
  \left(N^{-1}\sum_{j\in G}q_je^{-2\pi i j\cdot h/N}\right)
            \delta_{Dh/N}
  =\sum_{h\in\Z^2}q_{Jh}\delta_{Dh/N}.
\end{equation}
Now $JD^{-T}=DJ/N$ and $q_{-j}=q_j$, so this equals $J_*\mu_v$.
The origin mass is $q_0$ on each side. All the distributional
sums converge on Schwartz tests since the weights are bounded.
\end{proof}

For real even $f\in\Sch(\R^2)$, Fourier inversion gives
\begin{equation}\label{eq:overlap-pairing}
 \int_{\R^2} f\,d\mu_v=\int_{\R^2}\widehat f\,d\widehat\mu_v .
\end{equation}
Rank one was used in identifying $q_j$ with
$\langle P_v,R_jP_v\rangle_{\rm HS}$. For a general positive operator
$P$ with $\tr P=1$, Parseval in the same operator basis gives instead
$\sum_{j\in G}|\tr(PU_j)|^2=N\tr(P^2)$.

\subsection{Radial Fourier interpolation}\label{sec:linear-shell}

The node set $\Nodes$ of Section~\ref{sec:certificate} contains
radii absent from $\Eset=\{m^2+mn+n^2:(m,n)\in\Z^2\setminus\{(0,0)\}\}$.
For example,
$40\bmod36=4\in I$. If $5\mid m^2+mn+n^2$, then $5\mid m,n$:
in $\Z/5\Z$ the polynomial $X^2+X+1$ has no root since its
discriminant $-3\equiv2$ is a nonsquare. Hence $25\mid m^2+mn+n^2$,
and $40\notin\Eset$. To control the mass of an overlap measure
near such a node, we interpolate a radial test function and use
Poisson summation on the actual lattice.

\subsubsection{Interpolation columns and the analytic bounds}

For a real profile $V$ on $[0,\infty)$ write
$V^\natural(x)=V(b|x|^2)$ for $x\in\R^2$. If $V^\natural$ is
Schwartz, put
\[
 (\mathcal F_b V)(t)
   =\int_{\R^2}V(b|x|^2)\cos(2\pi x_1\sqrt{t/b})\,d^2x
     \qquad(t\ge0).
\]
Radial symmetry gives $(\mathcal F_b V)^\natural=\widehat{V^\natural}$.
A radial Schwartz function restricts to an even smooth function of
radius along the first coordinate axis. Its even Taylor expansion
at zero gives a smooth profile in the squared radius at $t=0$.
Fourier inversion therefore gives $\mathcal F_b^2 V=V$.

Use $h,\kappa_0,P$ from Section~\ref{sec:certificate}. Set
$H=27/50$, $\mathcal I_f=\{1,3,4,7,9,12,13,16,19,21\}$ and
$\mathcal T=\Nodes\setminus\mathcal I_f$. For $X=\mathcal I_f$ or
$\mathcal T$, use the real coefficient space
\[
 \mathcal X_X=\{(c_n,d_n)_{n\in X}:\ \|(c,d)\|_1
                      :=\textstyle\sum_{n\in X}(|c_n|+|d_n|)<\infty\}.
\]
In particular $\mathcal X_{\mathcal I_f}$ has dimension $20$.
For $u=(c_n,d_n)_{n\in\mathcal I_f}$ and
$w=(e_n,k_n)_{n\in\mathcal T}$ define two linear profile maps by
\begin{align}
 (V_f u)(t)&=e^{-\pi Ht}P(t)\sum_{n\in\mathcal I_f}
 \big[c_n\kappa_0^2\csc^2(\kappa_0(t-n))
          +d_n\kappa_0\cot(\kappa_0(t-n))\big],\notag\\
 (V_T w)(t)&=e^{-\pi ht}P(t)\sum_{n\in\mathcal T}
       \left[\frac{e_n}{(t-n)^2}+\frac{k_n}{t-n}\right].
 \label{eq:interp-ansatz}
\end{align}
Each product with $P$ is interpreted separately by continuity at a
pole. The trigonometric products are smooth periodic functions.
For $j=1,2$ every derivative of $P(t)/(t-n)^j$ is bounded uniformly
in $n\in\Nodes$ and $t\ge0$. For $|t-n|\ge1/2$ this follows by
differentiating the quotient. For $|t-n|<1/2$, use
\[
 P(t)=(t-n)^2\int_0^1(1-v)P''(n+v(t-n))\,dv
\]
and the boundedness of every derivative of $P$. The tail series and
its differentiated series consequently converge uniformly before
multiplication by $e^{-\pi ht}$. Every derivative of the resulting
plane function is bounded by a polynomial in $|x|$ times
$e^{-\pi h b|x|^2}$. Both profile maps thus give Schwartz functions
on the plane.

For $n\in\Nodes$ write
$Q_n=P''(n)/2>0$ and $D_n=P'''(n)/(6Q_n)$, so that
$P(n+t)=Q_n t^2(1+D_nt+O(t^2))$. Take $v_n=H$ on $\mathcal I_f$
and $v_n=h$ on $\mathcal T$. For a smooth profile $\psi$ define its
normalized value and derivative at $n$ by the pair
\begin{equation}\label{eq:interp-target}
 \mathcal J_n\psi=\frac{e^{\pi v_n n}}{Q_n}
  \big(\psi(n),\,\psi'(n)+(\pi v_n-D_n)\psi(n)\big).
\end{equation}
For $X=\mathcal I_f,\mathcal T$ let
$\mathcal J_X\psi=(\mathcal J_n\psi)_{n\in X}$, abbreviated to
$\mathcal J_f,\mathcal J_T$, respectively. A tail array is regarded
as an element of $\mathcal X_{\mathcal T}$ only when it is summable.
Define the block matrices, initially on finitely supported lists, by
\[
\begin{array}{c|cc}
 &\mathcal X_{\mathcal I_f}\text{ as domain}
 &\mathcal X_{\mathcal T}\text{ as domain}\\ \hline
 \text{finite rows}
    &R=-\mathcal J_f\mathcal F_b V_f
    &\mathcal B=-\mathcal J_f\mathcal F_b V_T\\
 \text{tail rows}
    &\mathcal C=-\mathcal J_T\mathcal F_b V_f
    &\mathcal D=-\mathcal J_T\mathcal F_b V_T
\end{array}
\qquad
 \mathcal A=\mathcal J_T V_f.
\]
These definitions specify every matrix entry from \eqref{eq:interp-ansatz}
and \eqref{eq:interp-target}. In particular, at $m\in\mathcal T$
the pair $(\mathcal A u)_m$ is zero unless $m=n+36l$ for
$n\in\mathcal I_f$ and some $l\ge1$. In that case it equals
\[
 e^{-\pi(H-h)m}\big(c_n,d_n-\pi(H-h)c_n\big).
\]
Indeed $\kappa_0^2\csc^2(\kappa_0 t)=t^{-2}+O(1)$ and
$\kappa_0\cot(\kappa_0t)=t^{-1}+O(t)$ at zero. Multiplying by
the expansion of $P$ shows also
$\mathcal J_fV_f=\mathrm{Id}$, $\mathcal J_TV_T=\mathrm{Id}$ and
$\mathcal J_fV_T=0$.

\begin{hypothesis}[Atomic bounds for the interpolation columns]\label{lem:atomic-operators}
For profiles $V_i=V_f u_i+V_Tw_i$ with $i=1,2$, let
$F_1=V_1+\mathcal F_bV_2$, $F_2=V_2+\mathcal F_bV_1$ and
$J_i(t)=e^{\pi ht}F_i(t)$. Assume the following bounds.

\emph{Curvature.} For $a_L=\max_i\|u_i\|_1$ and
$a_T=\max_i\|w_i\|_1$,
\begin{equation}\label{eq:interp-curvature}
 \sup_{t\ge0,\ i=1,2}|J_i''(t)|/2\le1510a_L+26500a_T .
\end{equation}
\emph{Block estimates.} The four Fourier blocks and $\mathcal A$
are bounded for the indicated $\ell^1$ norms, $\mathrm{Id}\pm R$
are invertible on $\mathcal X_{\mathcal I_f}$, and
\begin{gather}
 \|(\mathrm{Id}-R)^{-1}\|\le17,\qquad
 \|(\mathrm{Id}+R)^{-1}\|\le5,\qquad
 \|\mathcal B\|\le335,\notag\\
 \|\mathcal D\|\le\gamma:=23\cdot10^{-9},\qquad
 \|\mathcal C\|+\|\mathcal A\|\le\varepsilon:=3\cdot10^{-10}.
 \label{eq:interp-bounds}
\end{gather}
Here $\|K\|=\sup_{\|x\|_1=1}\|Kx\|_1$ on the stated domain and
codomain.
\end{hypothesis}

The analytic estimates are those for the nonzero pole columns of
\cite[Sections~3.2--3.3 and 5.1--5.2, Lemmas~4.1 and 6.1]{atomic}.
The bounds $335$ and $23\cdot10^{-9}$ retain the corresponding
column-sum estimates before the rounding used in its block
inequality. In what follows the displayed bounds are the only
additional hypotheses on this interpolation system. For a summable
tail, finite truncations converge in all plane Schwartz seminorms
by the estimates following \eqref{eq:interp-ansatz}. Continuity of
the Fourier transform in those seminorms identifies the bounded
extensions of the four blocks with the indicated node values and
derivatives.

\subsubsection{Interpolation of an arbitrary compact radial profile}

Here $C_c^\infty([0,\infty))$ consists of restrictions of smooth
functions on $\R$ which vanish for all sufficiently large positive
arguments. For $\varphi$ in this space set $\Phi=\varphi^\natural$.
\begin{lemma}[Interpolation of values and derivatives]\label{lem:radial-interpolation}
Assume the estimates in Hypothesis~\ref{lem:atomic-operators}. Each real
$\varphi\in C_c^\infty([0,\infty))$ admits two real profiles $F_1,F_2$
with $F_1^\natural,F_2^\natural\in\Sch(\R^2)$ and
$F_2^\natural=\widehat{F_1^\natural}$ such that, for every
$n\in\Nodes$,
\begin{equation}\label{eq:interp-target-jets}
 F_1(n)=\varphi(n),\quad F_1'(n)=\varphi'(n),\qquad
 F_2(n)=F_2'(n)=0 .
\end{equation}
Both $(e^{\pi ht}F_i(t))''$ are bounded on $[0,\infty)$.
\end{lemma}
\begin{proof}
Write $(r_1,s_1)=(\mathcal J_f\varphi,\mathcal J_T\varphi)=:(r,s)$
and $(r_2,s_2)=(0,0)$. All four targets are summable since $\varphi$
has compact support. The diagonal identities for the jet maps and
the definitions of the Fourier blocks give the four equations
equivalent to \eqref{eq:interp-target-jets}:
\begin{align}
 u_1&=Ru_2+\mathcal B w_2+r_1,&
 u_2&=Ru_1+\mathcal B w_1+r_2,\notag\\
 w_1&=\mathcal C u_2+\mathcal D w_2-\mathcal A u_1+s_1,&
 w_2&=\mathcal C u_1+\mathcal D w_1-\mathcal A u_2+s_2 .
 \label{eq:interp-blocks}
\end{align}
For $\sigma\in\{+1,-1\}$ put
$u_\sigma=u_1+\sigma u_2$, $w_\sigma=w_1+\sigma w_2$,
$L_\sigma=(\mathrm{Id}-\sigma R)^{-1}$ and $N_+=17$, $N_-=5$.
The first row yields $u_\sigma=L_\sigma(r+\sigma\mathcal B w_\sigma)$.
Substitution in the second gives
\begin{align*}
 (\mathrm{Id}-K_\sigma)w_\sigma
    &=s+(\sigma\mathcal C-\mathcal A)L_\sigma r,\\
 K_\sigma&=\sigma\mathcal D+
    (\sigma\mathcal C-\mathcal A)L_\sigma\,\sigma\mathcal B .
\end{align*}
By \eqref{eq:interp-bounds},
$\|K_\sigma\|\le q_\sigma:=\gamma+335\varepsilon N_\sigma$.
The values $q_+=1.7315\cdot10^{-6}$ and $q_-=5.255\cdot10^{-7}$
are both less than one. Thus
$(\mathrm{Id}-K_\sigma)^{-1}=\sum_{j=0}^\infty K_\sigma^j$ in
operator norm on $\mathcal X_{\mathcal T}$. Recover $u_1,u_2$ and
$w_1,w_2$ by half-sums and half-differences. The resulting $F_i$
are the profiles in Hypothesis~\ref{lem:atomic-operators}, and
Fourier inversion gives $F_2=\mathcal F_bF_1$.

More explicitly, put $R_\varphi=\|r\|_1$, $S_\varphi=\|s\|_1$ and
\[
 W_\sigma=\frac{S_\varphi+\varepsilon N_\sigma R_\varphi}{1-q_\sigma},
 \qquad U_\sigma=N_\sigma(R_\varphi+335W_\sigma).
\]
The Neumann sum gives $\|w_\sigma\|_1\le W_\sigma$ and
$\|u_\sigma\|_1\le U_\sigma$. By \eqref{eq:interp-curvature},
\begin{equation}\label{eq:interp-Kphi}
 \tfrac12\|J_i''\|_\infty\le K_\varphi
 :=\tfrac{1510}2(U_++U_-)+\tfrac{26500}2(W_++W_-).
\end{equation}
\end{proof}

Take $f$ and $a_0$ from Proposition~\ref{prop:quantitative-certificate}.
For a nonempty $X\subset\R$ denote $\inf_{r\in X}|t-r|$ by $d_X(t)$.
Write
\[
 G_\varphi(t)=e^{\pi ht}\varphi(t),\quad
 A_\varphi=\tfrac12\|G_\varphi''\|_\infty+K_\varphi,\quad
 C_\varphi=A_\varphi/a_0 .
\]
By \eqref{eq:interp-target-jets}, the two profiles $G_\varphi-J_1$
and $J_2$ have zero value and derivative at each $n\in\Nodes$.
Taylor's integral remainder from a nearest positive node gives
$|G_\varphi(t)-J_1(t)|\le A_\varphi d_{\Nodes}(t)^2$ and
$|J_2(t)|\le K_\varphi d_{\Nodes}(t)^2$ for every $t\ge0$, including
$t=0$ (use $n=1$). Multiplying by $e^{-\pi ht}$ and using
\eqref{eq:lower} therefore gives, for all $x\in\R^2$,
\begin{equation}\label{eq:interp-domination}
 |\Phi(x)-F_1^\natural(x)|\le C_\varphi(g_1(x)-f(x)),\qquad
 |F_2^\natural(x)|\le C_\varphi\widehat f(x).
\end{equation}

For a pair given by the qualitative interpolation input (I), the same
argument applies with $K_\varphi=\tfrac12\max_{i=1,2}\|J_i''\|_\infty$.
The block estimates give its value-independent upper bound in
\eqref{eq:interp-Kphi} in terms of the target data.

For $R\ge0$ and $\|\varphi\|_{C^2}=\max_{0\le j\le2}
\sup_{t\ge0}|\varphi^{(j)}(t)|$, the block estimates in Hypothesis~\ref{lem:atomic-operators} give a bound using the support
radius alone:
\begin{equation}\label{eq:radial-test-norm}
 C_\varphi\le C_R\|\varphi\|_{C^2}\qquad
          (\supp\varphi\subset[0,R]).
\end{equation}
To evaluate $C_R$ put
\[
 B_X(R)=\sum_{\substack{n\in X\\n\le R}}
       \frac{e^{\pi v_n n}}{Q_n}(2+|\pi v_n-D_n|),
       \qquad X\in\{\mathcal I_f,\mathcal T\}.
\]
For $j=n\bmod36$, expansion of $P(n+t)$ gives the elementary
formulas
\[
 Q_n=4\kappa_0^2\prod_{a\in I\setminus\{j\}}
                 [2\sin(\kappa_0(n-a))]^2,\qquad
 D_n=2\kappa_0\sum_{a\in I\setminus\{j\}}\cot(\kappa_0(n-a)).
\]
In the formulas for $W_\sigma,U_\sigma$, replace
$(R_\varphi,S_\varphi)$ by $(B_{\mathcal I_f}(R),B_{\mathcal T}(R))$
and call the resulting values $W_\sigma^R,U_\sigma^R$. One may take
\begin{equation}\label{eq:explicit-test-radius}
 C_R=\frac{e^{\pi hR}(1+\pi h)^2+
       1510(U_+^R+U_-^R)+26500(W_+^R+W_-^R)}{2a_0}.
\end{equation}
Indeed \eqref{eq:interp-target} bounds the norm of the $X$-part
of the data by $B_X(R)\|\varphi\|_{C^2}$. The product rule gives
$\|G_\varphi''\|_\infty\le e^{\pi hR}(1+\pi h)^2\|\varphi\|_{C^2}$.
Substitution into \eqref{eq:interp-Kphi} proves the claim.

\subsection{Proof of the Gaussian comparison and radial quadrature}

\begin{proof}[Proof of Theorem~\ref{thm:torus-bound}]
Poisson summation and the contacts on $A,A^*$ give
$f(0)+\ThetaTri-1=\widehat f(0)$. Subtract $f$ from $g_1$ in
\eqref{eq:beta-overlap}, apply \eqref{eq:overlap-pairing}, and
separate the two unit origin atoms. The remaining terms give
\eqref{eq:two-slacks} and are nonnegative by the signs.

If $N=1$, then $G$ consists of the identity, so
\begin{equation}\label{eq:one-flux-theta}
 \beta_Q(u)=\sum_{k\in\Lambda^*} e^{-\pi |k|^2}.
\end{equation}
For $\Lambda=A$ this is $\ThetaTri$. The one-flux state has one
simple zero in each cell. Rotation and extension from a primitive
cell to a compatible supercell preserve both cell-averaged moments.
Finally, the change of period phases under $T_h$ found above is
surjective: given target phases for the basis $d_1,d_2$, solve the
two real linear equations for $d_1\wedge h,d_2\wedge h$ modulo
integers; the coefficient determinant is $\det D\ne0$.
\end{proof}

\begin{proposition}[Linear radial test estimate]\label{prop:radial-test}
Assume the Gaussian and interpolation inputs \textup{(G)} and
\textup{(I)} of Section~\ref{subsec:planar-inputs}. Let $\mu$ be a
positive tempered measure on $\R^2$ whose distributional Fourier
transform $\widehat\mu$ is a positive measure, with
$\mu(\{0\})=\widehat\mu(\{0\})=1$. For
$\delta=\int_{\R^2}g_1\,d\mu-\ThetaTri$ and every real
$\varphi\in C_c^\infty([0,\infty))$ one has
\begin{equation}\label{eq:radial-test}
 \left|\int_{\R^2}\varphi(s(x))\,d\mu(x)
       -\sum_{a\in A}\varphi(s(a))\right|\le C_\varphi\delta .
\end{equation}
The constant $C_\varphi$ above is independent of $\mu$.
\end{proposition}
\begin{proof}
All absolute integrals of Schwartz functions against positive
tempered measures are finite. By Fourier inversion and radial
symmetry, $\int F_1^\natural\,d\mu=\int F_2^\natural\,d\widehat\mu$.
Splitting off the two origin atoms therefore yields
\[
\begin{split}
 \int\Phi\,d\mu={}&\Phi(0)-F_1(0)+F_2(0)\\
 &+\int_{x\ne0}(\Phi-F_1^\natural)\,d\mu
       +\int_{\xi\ne0}F_2^\natural\,d\widehat\mu .
\end{split}
\]
Since $A$ has covolume one, Poisson summation and the positive-node
jets give
\[
 F_1(0)+\sum_{0\ne a\in A}\Phi(a)
    =\sum_{a^*\in A^*}F_2^\natural(a^*)=F_2(0).
\]
The remaining two integrals are bounded in absolute value by
\eqref{eq:interp-domination}. Their majorants sum to $C_\varphi\delta$:
\eqref{eq:two-slacks} uses only the Fourier pairing, Poisson summation
on $A$ and the two unit origin atoms, all of which hold here.
\end{proof}

\begin{theorem}[Uniform linear true-shell stability]\label{thm:linear-shell}
Under the hypotheses of Proposition~\ref{prop:radial-test}, for each
$S>0$ there exists $C_S<\infty$, independent of $\mu$, such that
\begin{equation}\label{eq:linear-shell}
 \int_{0<s(x)\le S}d_{\Eset}(s(x))^2\,d\mu(x)\le C_S\delta .
\end{equation}
The same estimate holds for $\widehat\mu$ with the same deficit
and constant.
\end{theorem}
\begin{proof}
Choose $R>S+1$ with $R\notin\Eset$ and a smooth $0\le\chi\le1$ on
$[0,\infty)$ equal to one on $[0,S]$ and supported in $[0,R)$.
Set $Q_S(t)=\prod_{e\in\Eset,\,e<R}(t-e)^2$. For $t\in[0,S]$,
the quotient $Q_S(t)/d_{\Eset}(t)^2$ extends continuously and
positively over every shell $e$ in the interval, with value
$\prod_{e'\in\Eset,\,e'<R,\,e'\ne e}(e-e')^2$ there. Its
minimum $m_S$ is positive by compactness. The test
$\varphi_S=\chi Q_S/m_S$ dominates $d_{\Eset}^2$ on $[0,S]$ and
vanishes at every positive radius in $\Eset$. Its lattice sum equals
$\varphi_S(0)$, exactly the integral against the origin atom.
Proposition~\ref{prop:radial-test} gives
$\int_{x\ne0}\varphi_S(s(x))\,d\mu\le C_{\varphi_S}\delta$,
which proves \eqref{eq:linear-shell}. Fourier inversion reflects
$\mu$ after two transforms, and $\widehat g_1=g_1$. Hence
$\widehat\mu$ has the same deficit and the same argument applies.
\end{proof}

In particular, if $I_0\subset(0,S]$ and
$\inf_{t\in I_0}d_{\Eset}(t)\ge\eta>0$, then
$\mu(\{x:s(x)\in I_0\})\le C_S\delta/\eta^2$.
For the overlap measure of a pure torus state these bounds are
uniform in the flux, shape and holonomy.

\begin{corollary}[Fixed shell intensities]\label{cor:shell-intensity}
Under the hypotheses of Theorem~\ref{thm:linear-shell}, take
$e\in\Eset$ and a bounded interval $I_0\subset(0,\infty)$ with
$e$ in its interior, no other shell in its closure, and both
endpoints at positive distance from $\Eset$. Put
$r_e=\#\{a\in A:s(a)=e\}$. Then
\begin{equation}\label{eq:shell-intensity}
 \mu\{x:s(x)\in I_0\}=r_e+O_{I_0}(\delta),
\end{equation}
where the implied constant depends only on $I_0$. If
$I_0\subset\{t:d_{\Eset}(t)=|t-e|\}$ then, for sufficiently small
$\delta$,
\begin{equation}\label{eq:shell-rms}
 \left(\frac{\int_{s(x)\in I_0}|s(x)-e|^2\,d\mu(x)}
                 {\mu\{x:s(x)\in I_0\}}\right)^{1/2}
                  =O_{I_0}(\sqrt\delta).
\end{equation}
\end{corollary}
\begin{proof}
Choose $0\le\psi\le1$ smooth with support compactly contained in the
interior of $I_0$ and $\psi=1$ on an open neighborhood of $e$.
Then $\psi(0)=0$ and its lattice sum equals $r_e$, so
\eqref{eq:radial-test} bounds the error in its integral. The part
of $I_0$ where $\psi\ne1$ is at positive distance from $\Eset$,
so its mass is $O_{I_0}(\delta)$ by \eqref{eq:linear-shell}.
This proves \eqref{eq:shell-intensity} for either endpoint convention.
On the stated nearest-shell interval the numerator of
\eqref{eq:shell-rms} is $O_{I_0}(\delta)$ and its denominator tends
to $r_e>0$.
\end{proof}

\section{From the overlap deficit to rigidity and stability}\label{sec:torus-rigidity}

The overlap comparison controls the radii at which mass can
survive at equality. We first recover the entire frequency lattice
from this radial constraint. We then prove fixed-cell coercivity,
transfer the sharp value to large plane regions, and study zero
patterns on growing cells. Sections~\ref{subsec:rig-weyl}
and~\ref{subsec:rig-homothetic} prove the integer-shell theorem.
Sections~\ref{subsec:rig-hessian}--\ref{subsec:explicit-global}
establish the local, spectral and global fixed-cell estimates.
Section~\ref{sec:disks} treats the disk and square-cell limits, and
Section~\ref{subsec:growing-cells} compares local matching with global
obstructions.

For $0\ne u\in\LLL_{\Lambda,\tau}$ let $v=u/\|u\|_{L^2(Q)}$.
For subsequent use, write
\[
 q_u(k)=|\langle v,T_{Jk}v\rangle_Q|^2,\quad
 \mu_u=\sum_{k\in\Lambda^*}q_u(k)\delta_k,\quad
 \delta(u)=\beta_Q(u)-\ThetaTri .
\]
Here $\delta_k$ is unit mass at $k$. Let $\omega=(-1+i\sqrt3)/2$,
$\OO=\Z+\omega\Z$, and write
$\ENorm(z)=z\bar z=r^2-rs+s^2$ for $z=r+s\omega\in\OO$.
The quadratic form $\ENorm$ will determine the directions of the
nonzero overlaps as well as their weights.

\begin{theorem}[Integer-shell rigidity]\label{thm:rig-integer-shell}
Let $u\ne0$ be a pure LLL state on any magnetic torus with period
lattice $\Lambda$ of area $N\in\mathbb N$ and compatible phases.
If
\begin{equation}\label{eq:rig-integer-support}
 \operatorname{supp}\mu_u\setminus\{0\}
 \subset\{k:\btri|k|^2\in\mathbb Z_{>0}\},
\end{equation}
then for some $R\in{\rm SO}(2)$ and $z_0\in\C$,
$\mu_u=\sum_{k\in RA^*}\delta_k$ and $\Lambda\subset RA$.
The state is magnetic-periodic on $RA$, and its zeros are exactly
$z_0+RA$, all simple.
\end{theorem}

\begin{corollary}[Equality classification]\label{cor:rig-equality}
Under \textup{(G)}, a nonzero pure state on an integer-flux torus
satisfies $\beta_Q(u)=\ThetaTri$ if and only if its zeros form a
translate of a rotated area-one triangular lattice.  A fixed period
lattice $\Lambda$ admits equality precisely when $\Lambda\subset RA$
for some rotation $R$; in that case every compatible phase choice
admits equality.
\end{corollary}

If $\delta(u)=0$, then \eqref{eq:two-slacks} implies
$(g_1-f)(k)q_u(k)=0$ at each $k\ne0$. By \eqref{eq:lower},
$q_u(k)>0$ forces $s(k)\in\Nodes\subset\Z_{>0}$. Thus the
analytic certificate gives the hypothesis of
Theorem~\ref{thm:rig-integer-shell}. We prove that this hypothesis
forces the weights to be subgroup indicators, first at prime powers
and then on the original torus.

\subsection{Prime components and an operator-valued support lemma}
\label{subsec:rig-weyl}

Let a period lattice of area $M$ have basis matrix $D_M$ with
$\det D_M=M$. Put $G_M=(\Z/M\Z)^2$. For $j\in G_M$ choose a lift
$\tilde j\in\Z^2$ and set $U_j=T_{J D_M^{-T}\tilde j}$ and
$q_j=|\langle v,U_jv\rangle|^2$ for a unit state $v$ on this cell.
Take $U_0=I$. Changing a lift multiplies its operator by a phase.
Equation~\eqref{eq:weyl} gives
\begin{equation}\label{eq:rig-weyl-relations}
 U_jU_k=e^{2\pi i(j\wedge k)/M}U_kU_j,
 \qquad \operatorname{tr}(U_j^*U_k)=M\mathbf1_{j=k}.
\end{equation}
For vectors $v,w$ put $(|v\rangle\langle w|)x=v\langle w,x\rangle$.
For any operator $P$ its expansion and support are
\[
 P=\frac1M\sum_{j\in G_M}\operatorname{tr}(U_j^*P)U_j,\qquad
 \supp_{\rm Weyl}P=\{j\in G_M:\tr(U_j^*P)\ne0\}.
\]
For $P=|v\rangle\langle v|$ we have $|\tr(U_j^*P)|^2=q_j$.
A subgroup $H\subset G_M$ is isotropic if $j\wedge k=0\bmod M$
for every $j,k\in H$, equivalently if all $U_j$, $j\in H$, commute.

Write $M=\prod_{p\mid M}p^{n_p}$ and denote the $M$-dimensional
magnetic state space on the chosen cell by $\mathcal H_M$.
The Chinese remainder decomposition $G_M\simeq\prod_{p\mid M}G_{p^{n_p}}$
has commuting prime components.  On a component $d=p^n$, the
commutator is $e^{2\pi ic(j\wedge k)/d}$ for a unit $c$ modulo $d$.
Multiply its generators by phases so that their $d$th powers are
the identity. Replacing one generator by a unit power puts them in
the form $\mathsf Z\mathsf X=e^{2\pi i/d}\mathsf X\mathsf Z$.
The shift $\mathsf X$ permutes the eigenspaces of $\mathsf Z$
cyclically. With $K=\ker(\mathsf Z-I)$, the map
$e_t\otimes b\mapsto\mathsf X^t b$ identifies $\C^d\otimes K$
unitarily with the state space. Here $(e_t)_{t\in\Z/d\Z}$ is the
coordinate basis, $\mathsf X e_t=e_{t+1}$ and
$\mathsf Z e_t=e^{2\pi it/d}e_t$ on the first factor. An operator
commuting with both generators preserves every clock eigenspace
and acts there by copies of its restriction to $K$. Hence all other
prime components act on the second factor.
Iteration gives
\begin{equation}\label{eq:rig-crt-hilbert}
 \mathcal H_M\simeq\bigotimes_{p\mid M}\mathbb C^{p^{n_p}}.
\end{equation}
The dimensions multiply to $M$ by Proposition~\ref{prop:dimension},
so there is no residual multiplicity.  No odd-flux or half-phase
convention is needed for this decomposition.

For the component $d$, use coordinates $(X,Y)\in(\Z/d\Z)^2$ and
$W_{X,Y}=\mathsf X^X\mathsf Z^Y$. For an operator $P$ on
$\C^d\otimes K$ define its local Weyl coefficients by
\[
 B_{X,Y}=\sum_{t\bmod d}e^{-2\pi iYt/d}
   (\langle e_{t+X}|\otimes I_K)P(|e_t\rangle\otimes I_K)
       \in\End(K).
\]
Taking the trace against a remaining Weyl operator $V^*$ gives
$\tr(V^*B_{X,Y})=\tr((W_{X,Y}\otimes V)^*P)$.
Consequently all global coefficients with this local label vanish
if and only if $B_{X,Y}=0$.

\begin{lemma}[Hyperbolic support]\label{lem:rig-hyperbolic}
Let $d=p^n$ with $p$ an odd prime, let $K$ be a finite-dimensional
complex Hilbert space, and let $v=\sum_{s\bmod d}e_s\otimes v_s$
be a unit vector in $\mathbb C^d\otimes K$. If the coefficients
$B_{X,Y}$ of $|v\rangle\langle v|$ vanish whenever
$XY\ne0\bmod d$, there are $0\le r\le n$,
$a\in\{0,\ldots,p^r-1\}$, $c\in\Z/p^{n-r}\Z$ and a unit
$b\in K$ such that
\begin{equation}\label{eq:rig-comb-character}
 \begin{aligned}
 v_{a+p^rt}&=p^{-(n-r)/2}e^{2\pi ict/p^{n-r}}b,
       &&t\in\mathbb Z/p^{n-r}\mathbb Z,\\
 v_s&=0,&&s\not\equiv a\pmod {p^r},
 \end{aligned}
\end{equation}
Thus $v=f\otimes b$, and the first factor has overlap
\begin{equation}\label{eq:rig-Hr}
 q_{X,Y}=\mathbf1_{H_r}(X,Y),
 \qquad H_r=\{p^r\mid X,\ p^{n-r}\mid Y\}.
\end{equation}
\end{lemma}

\begin{proof}
For $P=|v\rangle\langle v|$, the summand in $B_{X,Y}$ is the
Fourier phase times $F_X(t)=|v_{t+X}\rangle\langle v_t|$.
For a nonzero residue $X\bmod p^n$ let $v_p(X)$ be the greatest
$j<n$ for which $p^j$ divides a lift of $X$. For $X\ne0$, the hypothesis
restricts those frequencies to multiples of $p^{n-v_p(X)}$; hence
\begin{equation}\label{eq:rig-periodic-outer}
 F_X(t+p^{v_p(X)})=F_X(t).
\end{equation}
If some unit $X$ has $F_X\not\equiv0$, this sequence is a constant
nonzero rank-one operator.  All $v_t$ are nonzero and lie in its
one-dimensional range.  Writing $v_t=z_tb$ gives
$z_{t+X}\overline{z_t}=c_0\ne0$.  The shift by $X$ is one odd cycle;
successive moduli with a fixed product must therefore be equal.
Thus $z_{t+X}/z_t$ is constant, and $z_t$ is a character.  This is
\eqref{eq:rig-comb-character} with $r=0$.

Otherwise every unit shift has $F_X=0$.  Since the outer product of
two nonzero vectors is nonzero, the nonzero $v_t$ all occupy one
residue class $a$ modulo $p$.  Put $v_{a+pt}=w_t$.  For $X=pX'$,
the original Fourier coefficient is the smaller Fourier coefficient
at $Y\bmod p^{n-1}$ times the nonzero factor
$e^{-2\pi iYa/p^n}$.
Its allowed frequencies therefore obey exactly
$X'Y=0\pmod {p^{n-1}}$.  Induction, beginning with $n=0$, proves
\eqref{eq:rig-comb-character}.  A finite Fourier sum of that vector
gives \eqref{eq:rig-Hr}.
\end{proof}

We will also use the following consequence of
\eqref{eq:rig-weyl-relations}.  If a subgroup $H\subset G_d$ is
isotropic, its Weyl operators commute.  Choose a common eigenvector
with eigenvalues $\tau_j$, $j\in H$.  The operators
$V_j=\overline{\tau_j}U_j$ form an ordinary representation, because
the eigenvalues cancel its cocycle. For each homomorphism
$\chi:H\to\{z\in\C:|z|=1\}$ the operator
$|H|^{-1}\sum_{j\in H}\overline{\chi(j)}V_j$ is its character
projection. Its trace is $d/|H|$ by \eqref{eq:rig-weyl-relations}.
Thus the algebra spanned by these operators acts as
scalars on $|H|$ joint eigenspaces, each of dimension $d/|H|$.
If a global rank-one projection has local support in $H$, it has form
\begin{equation}\label{eq:rig-commuting-blocks}
 P=\bigoplus_\chi(I_{d/|H|}\otimes B_\chi).
\end{equation}
Each $B_\chi$ is an orthogonal projection on $K$, since $P=P^*=P^2$.
Its contribution to $\rank P$ is $(d/|H|)\rank B_\chi$.
Rank one is impossible when $|H|<d$. When $|H|=d$, only one block can
be nonzero, so the local state is a joint eigenvector and factors
from $K$; its overlap is $\mathbf1_H$.

\subsection{The norm cone and an arbitrary period lattice}
\label{subsec:rig-homothetic}

First suppose $\Lambda=\sqrt M A$ after applying a rotation, with
$A=\ell\OO$ and $\ell=(2/\sqrt3)^{1/2}$. Set $c_A=i\ell$, so
$A^*=c_A\OO$ and $\btri|c_A|^2=1$. For $z\in\OO$ put
$k_z=c_Az/\sqrt M$. The map $z\mapsto k_z$ identifies
$\OO/M\OO$ with $\Lambda^*/M\Lambda^*$. Write $q_z=q_u(k_z)$.
Since $\btri|k_z|^2=\ENorm(z)/M$, the integer-shell assumption gives
\begin{equation}\label{eq:rig-norm-cone}
 q_z>0\ \Longrightarrow\ \ENorm(z)=0\pmod M,
 \qquad z\in\OO/M\OO.
\end{equation}
This condition passes to every prime component, retaining the others
as the auxiliary space. An ideal $I\ne0$ in $\OO$ is an additive
sublattice with $\omega I\subset I$. Its index $[\OO:I]$ is the
number of additive cosets. For integers $m\ne0$ use
$v_p(m)=\max\{j:p^j\mid m\}$, with $v_p(0)=+\infty$.
The following computations distinguish the three prime cases
(cf.~\cite[Sections 2.3--2.4]{garrett}).

\paragraph{Inert primes, including two.}
For $p\equiv2\pmod3$ the equation $r^2-rs+s^2=0\bmod p$
has only the zero solution. Indeed $s=0$ forces $r=0$, while
$s\ne0$ would give $x=-r/s$ with $x^2+x+1=0$ in $\mathbb F_p$.
Then $x^3=1$ and $x\ne1$, impossible since $3\nmid (p-1)$.
Removing common powers of $p$ gives
\[
 v_p\ENorm(r+s\omega)=2\min(v_p(r),v_p(s)).
\]
For $d=p^n$, the entire allowed set is consequently
\[
 H=p^{\lceil n/2\rceil}\OO/p^n\OO,
 \qquad |H|=p^{2\lfloor n/2\rfloor}.
\]
It is isotropic because its coordinate determinants are divisible
by $p^n$.  If $n$ is odd, \eqref{eq:rig-commuting-blocks} has local
multiplicity $p$ and cannot contain a rank-one projection.  If $n$
is even, it gives a product factor with overlap $\mathbf1_H$.

\paragraph{The prime three.}
Put $\varpi=1-\omega$. We have $\varpi^2=-3\omega$,
$\ENorm(\varpi)=3$, and $\OO/\varpi\OO\simeq\mathbb F_3$ via
$r+s\omega\mapsto r+s\bmod3$. Since
$\ENorm(r+s\omega)\equiv(r+s)^2\bmod3$, divisibility of the norm
by $3$ is equivalent to divisibility of $z$ by $\varpi$.
Dividing $z$ by $\varpi$ divides its norm by $3$, hence
$3^n\mid\ENorm(z)$ is equivalent to $\varpi^n\mid z$.
The allowed subgroup $H=\varpi^n\OO/3^n\OO$ has order $3^n=d$.
It is isotropic: the ideal $\varpi^n\OO$ has index $3^n$,
so determinants of its elements
are divisible by $3^n$.  Formula~\eqref{eq:rig-commuting-blocks}
again gives a pure product factor and overlap $\mathbf1_H$, for
both odd and even $n$.

\paragraph{Split primes.}
For $p\equiv1\bmod3$, the cyclic group $\mathbb F_p^\times$ has
two elements of order three. These are simple roots of
$P(t)=t^2+t+1$. A root $y\bmod p^j$ lifts to $y+cp^j$ with the
unique $c\bmod p$ solving $P(y)/p^j+cP'(y)=0\bmod p$.
Let $\xi,\xi'$ be the two lifts modulo $p^n$. Evaluation gives
\[
 r+s\omega\longmapsto (X,Y)=(r+s\xi,r+s\xi'),\qquad
 \ENorm(r+s\omega)\equiv XY\bmod p^n .
\]
The map is a ring isomorphism $\OO/p^n\OO\to(\Z/p^n\Z)^2$:
its determinant $\xi'-\xi$ is a unit and both coordinates respect
multiplication. The alternating Weyl
pairing becomes the standard pairing times a unit; rescaling one
coordinate removes that unit and changes neither $XY=0$ nor either
coordinate's valuation.  Lemma~\ref{lem:rig-hyperbolic} applies with
the full auxiliary space. Its support is the ideal
$p^r(\Z/p^n\Z)\times p^{n-r}(\Z/p^n\Z)$ for some $0\le r\le n$.
It has $p^n$ elements, and the $n+1$ ideals obtained in this way
are distinct.

For each prime the vector lies in a single line in the corresponding
factor tensored with all the other factors. Intersecting these
subspaces gives a single tensor-product line, so its overlap weights
are the product of the local indicators. Let $I$ be the inverse
image in $\OO$ of the product of their support ideals under the
Chinese remainder map. Then $|I/M\OO|=M$ and $[\OO:I]=M$.
In fact every ideal in $\OO$ is principal: rounding the two
coordinates of any complex number in the real basis $(1,\omega)$
gives squared rounding error at most $3/4$. Applied to a quotient,
this gives Euclidean division with a remainder of smaller norm.
Take $I=\alpha\OO$. Multiplication by $\alpha$ has real determinant
$|\alpha|^2$, so $\ENorm(\alpha)=[\OO:I]=M$. Thus
\begin{equation}\label{eq:rig-ideal-support}
 q=\mathbf1_{I/M\OO},\qquad [\OO:I]=M,
 \qquad I\overline I=M\OO,
\end{equation}
and lifting every residue class gives
\begin{equation}\label{eq:rig-rotated-comb}
 \mu_u=\sum_{z\in I}\delta_{c_Az/\sqrt M}
      =\sum_{k\in(\alpha/\sqrt M)A^*}\delta_k.
\end{equation}
Since $|\alpha|=\sqrt M$, this is a rotated triangular comb.
Conversely, with $R$ multiplication by $\alpha/\sqrt M$, we have
$R^{-1}\sqrt M A=\bar\alpha A\subset A$, giving a compatible
one-flux lattice $RA$. If all inert-prime exponents are even, any
product of the allowed ideals gives such an $\alpha$. An odd
inert-prime exponent was excluded by the rank calculation above.
For $M=m^2$ the number of directions modulo sixfold symmetry is
$\prod_{p^e\parallel m,\ p\equiv1\ (3)}(2e+1)$, where
$p^e\parallel m$ means $v_p(m)=e$. Indeed, all other prime
components have a unique support ideal, and two generators of the
same ideal differ by a unit in $\{\pm1,\pm\omega,\pm\omega^2\}$.

\paragraph{Reduction of an arbitrary cell.}
\label{subsec:rig-arbitrary-cell}
For general $\Lambda$, take $k=J\lambda\in N\Lambda^*$,
$\lambda\in\Lambda$. Since $Jk=-\lambda$,
$T_{Jk}v=\tau_{-\lambda}v$ and $q_u(k)=1$. Consequently
$\btri|\lambda|^2\in\mathbb Z$ for every $\lambda\in\Lambda$.
Choose a positive basis $\lambda_1,\lambda_2$, and define
\[
 a=\btri|\lambda_1|^2\in\mathbb Z_{>0},\qquad
 B_0=2\btri\operatorname{Re}(\overline{\lambda_1}\lambda_2)
       \in\mathbb Z.
\]
The second number equals $s(\lambda_1+\lambda_2)-s(\lambda_1)-s(\lambda_2)$.
Since $\operatorname{Im}(\bar\lambda_1\lambda_2)=N$, the period
ratio $\nu=\lambda_2/\lambda_1$ satisfies
\[
 \nu=(B_0+i\sqrt3N)/(2a),
 \qquad 2N\omega=-(N+B_0)+2a\nu .
\]
Thus the triangular lattice $L_1=\lambda_1\OO$, of area $a$,
satisfies
\begin{equation}\label{eq:rig-common-supercell}
 \Lambda'=2N L_1\subset\Lambda,
 \qquad \operatorname{covol}\Lambda'=4aN^2\in\mathbb N.
\end{equation}
The state inherits phases on this larger cell, which is a rotation
of a homothetic triangular cell.

To compare cells, put $l=[\Lambda:\Lambda']$ and
$\rho_k^\Lambda=|Q|^{-1}\int_Q |u(z)|^2 e^{-2\pi i k\cdot z}\,d^2z$.
For $k\in(\Lambda')^*$ the enlarged-cell coefficient is
\[
 \rho_k^{\Lambda'}=
 \left(l^{-1}\sum_{\lambda\in\Lambda/\Lambda'}
       e^{-2\pi i k\cdot\lambda}\right)
 |Q|^{-1}\int_Q |u(z)|^2 e^{-2\pi i k\cdot z}\,d^2z .
\]
The factor in parentheses is $\mathbf1_{\Lambda^*}(k)$.
By Proposition~\ref{prop:form-factor}, $q_u(k)$ on either cell
is $e^{\pi|k|^2}|\rho_k/\rho_0|^2$. The enlarged cell therefore
has exactly the same overlap measure, and \eqref{eq:rig-rotated-comb}
applies there.

The resulting $RA^*$ is contained in $\Lambda^*$, whence
$\Lambda\subset RA$.  Every overlap on $RA^*$ has modulus one;
equality in Cauchy--Schwarz gives $T_{Jk}u=\eta_ku$ there.
Since $JRA^*=-RA$, the state is magnetic-periodic on $RA$.
Propositions~\ref{prop:dimension} and~\ref{prop:zero-count} give one
simple zero per cell.  This proves Theorem~\ref{thm:rig-integer-shell}.

To finish Corollary~\ref{cor:rig-equality}, the one-flux test state in
Theorem~\ref{thm:torus-bound} has the same ratio on every finite-index
period sublattice, and magnetic translation realizes any prescribed
phase pair.  Conversely, a triangular zero set is preserved by every
period, so $\Lambda\subset RA$.  It contains $N$ distinct points
per $\Lambda$ cell, and Proposition~\ref{prop:zero-count} makes all
of them simple.  Divide the state's entire factor by that of a
one-flux state with the same zeros. The quotient has removable
singularities at each zero. Its modulus is the ratio of the two
physical moduli and hence $\Lambda$-periodic. Liouville's theorem
makes the bounded entire quotient constant, proving the ratio
is $\ThetaTri$.

\subsection{Tangential rigidity and fixed-cell coercivity}
\label{subsec:rig-hessian}

At a unit vector $v$, the real tangent space of the projective state
space is represented by $v^\perp=\{w:\langle v,w\rangle_Q=0\}$,
with real inner product $\operatorname{Re}\langle w_1,w_2\rangle_Q$.
Abbreviate $\|\cdot\|_Q=\|\cdot\|_{L^2(Q)}$. For $w\in v^\perp$
and real $t$ define
\[
 v(t)=\frac{v+tw}{\sqrt{1+t^2\|w\|_Q^2}},\qquad
 \dot P=\left.\frac{d}{dt}|v(t)\rangle\langle v(t)|\right|_{t=0}
       =|w\rangle\langle v|+|v\rangle\langle w|.
\]
We first compute the kernel of this linearization under the norm-cone
constraint. The spectrum at a triangular ray will be computed below.

\begin{lemma}[Tangential hyperbolic rigidity]\label{lem:rig-tangent-hyperbolic}
Let $v=f\otimes b$ be a state in \eqref{eq:rig-comb-character} and
$w\in\mathbb C^{p^n}\otimes K$.  If
$\dot P=|w\rangle\langle v|+|v\rangle\langle w|$ has
operator-valued Weyl support in $XY=0\pmod {p^n}$, then
$w=f\otimes b'$ for some $b'\in K$.
\end{lemma}

The proof is given in Appendix~\ref{app:proof-rig-tangent-hyperbolic}.

For allowed inert and ramified components the local algebra is
maximal commutative.  Write $v=e_0\otimes b$ in its eigenbasis and
$w=\sum_i e_i\otimes w_i$.  Membership of $\dot P$ in that algebra
tensored with $\operatorname{End}(K)$ forces its $(i,0)$ block
$|w_i\rangle\langle b|$ to vanish for $i\ne0$.  Thus
$w=e_0\otimes b'$ in these cases too.  Applying these facts to every
prime component proves
\begin{equation}\label{eq:rig-tangent-consequence}
 v\text{ satisfies \eqref{eq:rig-ideal-support}},\quad
 \operatorname{supp}_{\rm Weyl}\dot P\subset\{\ENorm=0\pmod M\}
 \quad\Longrightarrow\quad w\in\mathbb Cv.
\end{equation}
A horizontal projective tangent, $\langle v,w\rangle=0$, must then
be zero.

\begin{proposition}[Positive projective Hessian]\label{prop:rig-hessian}
Assume \textup{(G)}. If $\delta(v)=0$ and $\|v\|_Q=1$, then, with the torus and phases
fixed, every $0\ne w\in v^\perp$ satisfies
\[
 {\rm Hess}_{[v]}\beta_Q(w,w)
   =\left.\frac{d^2}{dt^2}\beta_Q(v(t))\right|_{t=0}>0 .
\]
\end{proposition}

\begin{proof}
First take a homothetic cell.  At an equality state $v$, choose a
horizontal tangent $w$ and any label outside the norm cone.  Its
frequency representative $k_j$ satisfies $(g_1-f)(k_j)=c_j>0$ by Proposition~\ref{prop:quantitative-certificate}.
The decomposition \eqref{eq:two-slacks} retains the single-term bound
\begin{equation}\label{eq:rig-one-term-hessian}
 \delta(v')\ge c_j|\langle v',U_jv'\rangle|^2
\end{equation}
for every unit $v'$.  The amplitude vanishes at $v$.  Along
$v(t)=(v+tw)/\|v+tw\|$, a zero Hessian value would give
$\delta(v(t))=o(t^2)$, forcing every forbidden amplitude's first
derivative to vanish.  Thus $\dot P$ has support in the norm cone,
and \eqref{eq:rig-tangent-consequence} gives $w=0$.  The Hessian at
a minimum is nonnegative, so it is positive definite.  No infinite
alias sum has been differentiated.

For a general cell use \eqref{eq:rig-common-supercell}.  Inclusion
into the larger-cell LLL space, followed by division by the square
root of the number of small cells, is a linear isometry.  It preserves
$\beta$ for every state, so it preserves the restricted projective
Hessian. Positivity on the homothetic cell implies positivity on the
original cell.
\end{proof}

Indeed $T_\lambda T_hv=e^{2\pi i\lambda\wedge h}\tau_\lambda T_hv$.
A translation stays in the same space precisely for
$h\in J\Lambda^*$, a discrete lattice.

\begin{theorem}[Fixed-cell square-root stability]\label{thm:rig-fixed-stability}
Assume \textup{(G)}. Let $\Lambda\subset RA$ for some rotation and fix its phases $\tau$.
For unit states $v,w$ set
\[
 d([v],[w])=\min_{\theta\in\R}\|v-e^{i\theta}w\|_Q
        =\sqrt{2-2|\langle v,w\rangle_Q|},\qquad
 \mathcal Z_{\Lambda,\tau}=\{[v]\in\mathbb P(\LLL_{\Lambda,\tau}):\delta(v)=0\}.
\]
The set $\mathcal Z_{\Lambda,\tau}$ is finite and nonempty.
Write $d([u],\mathcal Z_{\Lambda,\tau})
=\min_{[v]\in\mathcal Z_{\Lambda,\tau}}d([u],[v])$ and
$d_\Lambda(z,y)=\min_{\lambda\in\Lambda}|z-y+\lambda|$.
There are $c_\Lambda,C_\Lambda,\varepsilon_\Lambda>0$,
independent of the compatible phases, such that
\begin{equation}\label{eq:rig-quadratic-state}
 \delta(v)\ge c_\Lambda d([v],\mathcal Z_{\Lambda,\tau})^2
\end{equation}
for every unit state.  If $\delta(v)\le\varepsilon_\Lambda$, its
$N$ zeros admit a matching to those of an equality state with
\begin{equation}\label{eq:rig-square-root-zeros}
 \max_{1\le j\le N} d_\Lambda(z_j,z_j^\triangle)
       \le C_\Lambda\sqrt{\delta(v)}.
\end{equation}
The constants may depend on the cell and flux.
\end{theorem}

\begin{proof}
Fix the phases.  The equality set is closed in the compact space
$\mathbb{CP}^{N-1}$.  Proposition~\ref{prop:rig-hessian} makes each
of its points isolated, hence the set is finite, and gives a quadratic
lower bound near each point.  Take the minimum of these finitely many
constants.  On the remaining compact set the deficit has a positive
minimum and the distance is bounded, which extends the estimate to
\eqref{eq:rig-quadratic-state} globally.

Choose unit representatives of the finitely many equality rays and
disjoint coordinate disks about their simple zeros.  On these fixed
disks finite dimensionality bounds the supremum of a difference of
holomorphic LLL factors by $C_0$ times the Hilbert norm difference.
Simplicity and finiteness give $\alpha_0,r_0>0$ such that each equality
factor obeys $|F_0(z)|\ge\alpha_0|z-z_0|$ for $|z-z_0|\le r_0$.
For a state at distance $\epsilon$ from the nearest equality ray,
choose its phase and take circles of radius $2C_0\epsilon/\alpha_0$.
For small $\epsilon$ these lie in the chosen disks; on each circle
$|F_0|\ge2C_0\epsilon$ and $|F-F_0|\le C_0\epsilon$.
Rouch\'e's theorem gives one zero in each circle.  They account for
all $N$ zeros by Proposition~\ref{prop:zero-count}, and their radii
give \eqref{eq:rig-square-root-zeros} using
\eqref{eq:rig-quadratic-state}.  The case $\epsilon=0$ is immediate.

Finally, magnetic translation is a unitary map between phase spaces
whose characters differ by $\lambda\mapsto e^{2\pi i(\lambda\wedge h)}$.
The two lattice generators realize any phase pair.  Translation
preserves $\beta$, projective distance, equality sets, and distances
between matched zeros.  Transporting the constants from one reference
phase choice makes them phase independent; no uniform estimate of
different holomorphic trivializations is needed.
\end{proof}

For an incompatible period lattice, Corollary~\ref{cor:rig-equality}
and compactness give $\min_{\|u\|_Q=1}\delta(u)>0$.

\subsection{The Bloch spectrum and the response of the zeros}\label{subsec:bloch-spectrum}

Fix a one-flux triangular ray $[v]$ extended to the chosen cell, $\|v\|_Q=1$, and rotate the coordinates so its
primitive lattice of zero-set periods is $A$. The displacement group
preserving the fixed holonomy is $\Gamma=J\Lambda^*$. Since
$A=JA^*\subset \Gamma$, the quotient $G=\Gamma/A$ has
$|G|=\covol(A)/\covol(\Gamma)=N$ elements. For each $t\in G$ use
a lift in $\mathcal V_A=\{x:|x|\le|x-a|\text{ for all }a\in A\}$,
the closed Voronoi cell of $A$ at the origin. Write this lift as $t$
and set $r_t=\min_{a\in A}|t-a|=|t|$. Define
\begin{align}
 S(t)&=\sum_{a\in A}g_1(a+t)
      =\sum_{a\in A}g_1(a)\cos(2\pi a\wedge t),\notag\\
 C(t)&=\sum_{a\in A} g_1(a+t)e^{2\pi i a\wedge t},&
 L_\pm(t)&=4S(t)-2\ThetaTri\ \pm\ 2|C(t)|.
 \label{eq:cell-symbol}
\end{align}
The second expression for $S$ follows from Poisson summation and $JA^*=A$.
For $a_0\in A$, reindexing gives $S(t+a_0)=S(t)$ and
$C(t+a_0)=e^{-2\pi i a_0\wedge t}C(t)$, using $a\wedge a_0\in\Z$.

\begin{theorem}[Fixed-holonomy dispersion]\label{thm:cell-dispersion}
Suppose $N\ge2$ and put
$\rho=\lambda_1(\Lambda^*)=\min_{0\ne k\in\Lambda^*}|k|$.
The spectrum of
one half of the real projective Hessian at $[v]$ consists of both
$L_-(t)$ and $L_+(t)$ for each $0\ne t\in G$, with repetitions.
Its smallest eigenvalue $h_v$ satisfies
\begin{equation}\label{eq:cell-hessian-order}
 h_v\ge \rho^4/100,\qquad
 h_v=\bigl(\kappa_\triangle+O(\rho^2)\bigr)\rho^4,\qquad
 \kappa_\triangle=\pi^4\sum_{a\in A}|a|^4g_1(a)-\pi^2\ThetaTri .
\end{equation}
The error as $\rho\to0$ is uniform in the cell and the boundary phases.
Let $P_A=\sum_{a\in A}e^{-\pi|a|^2/2}$. In the chart
$u=(v+s w)/\sqrt{1+s^2}$, $w\perp v$, $\|w\|_{L^2(Q)}=1$,
\begin{equation}\label{eq:cell-chart}
 0\le s\le s_0:=\min\left\{1,\frac{\rho^4}{200(4P_A\sqrt N+\ThetaTri)}\right\}
 \quad\Longrightarrow\quad
 \delta(u)\ge\frac{\rho^4}{800}\,d([u],[v])^2 .
\end{equation}
The optimal limiting coefficient in this chart is $h_v$.
It has order $N^{-2}$ on families admitting a basis $D$ with
$\|D\|_{\rm op}\|D^{-1}\|_{\rm op}$ uniformly bounded, and order
$N^{-4}$ on $\Lambda=\Z N a_1+\Z a_2$, where $a_1,a_2$ are shortest
primitive generators of $A$ meeting at angle $\pi/3$.
\end{theorem}

\begin{proof}
For $a\in A$, write $T_a v=\chi_a v$. By \eqref{eq:torus-weyl-law},
$v_t=T_t v$ has the same eigenvalues multiplied by
$e^{2\pi i a\wedge t}$. If the characters for $t,t'$ coincide,
$a\wedge(t-t')\in\Z$ for all $a\in A$, hence $t-t'\in JA^*=A$.
The $N$ vectors $v_t$ therefore form an orthonormal
basis. For $w\perp v$ define the real quadratic form
\[
 H(w)=\frac12\left.\frac{d^2}{ds^2}
       \beta_Q\!\left(\frac{v+s w}{\sqrt{1+s^2\|w\|_Q^2}}\right)
       \right|_{s=0}.
\]
In \eqref{eq:beta-overlap} put $x=Jk\in\Gamma$ and
$w=\sum_{t\ne0}c_t v_t$, $c_t=\langle v_t,w\rangle_Q$.
For $x=a\in A$, the unperturbed overlap is $\chi_a$, its linear
variation vanishes, and its normalized squared modulus contributes
\[
 2\sum_{t\ne0}|c_t|^2\sum_{a\in A}g_1(a)
              \bigl(\cos(2\pi a\wedge t)-1\bigr)
\]
to $H(w)$. Outside $A$ the unperturbed
overlap vanishes. At $x=a+t$ its linear term, divided by $\chi_a$, is
$e^{-i\pi t\wedge a}\overline{c_t}+e^{i\pi t\wedge a}c_{-t}$,
where $c_{\pm t}=\langle T_{\pm t}v,w\rangle_Q$ use the indicated lifts.
For distinct cosets $\pm t$, summing its squared modulus over both
cosets yields
$2S(t)(|c_t|^2+|c_{-t}|^2)+4\operatorname{Re}(C'c_tc_{-t})$,
where $|C'|=|C(t)|$. A phase change diagonalizes this real block,
with each branch of \eqref{eq:cell-symbol} occurring twice. If $2t\in A$
there is just one coset and $c_{-t}$ is a phase times $c_t$. The
corresponding contribution is $2S(t)|c_t|^2+
2\operatorname{Re}(C''c_t^2)$, with $|C''|=|C(t)|$, giving each branch
once. The Gaussian sums converge absolutely. This accounts for all
$2N-2$ real tangent dimensions.

Write $M_j=\sum_a |a|^j g_1(a)$. Differentiation of the Gaussian
theta identity $\sum_a e^{-\pi y|a|^2}=y^{-1}\sum_a e^{-\pi|a|^2/y}$
at $y=1$ gives $M_2=\ThetaTri/(2\pi)$. Sixfold symmetry gives
the second and fourth angular moments $1/2$ and $3/8$, so
\[
 S(t)=\ThetaTri-\pi^2M_2 r_t^2+\tfrac14\pi^4 M_4 r_t^4+O(r_t^6).
\]
In $e^{\pi r_t^2}C(t)=\sum_a g_1(a)
\exp[-2\pi(a\cdot t-i a\wedge t)]$ all positive degrees less than six
vanish by rotation. Hence $L_-(t)=\kappa_\triangle r_t^4+O(r_t^6)$ uniformly
in direction. The uniform estimate
\begin{equation}\label{eq:cell-symbol-gap}
 L_-(t)\ge r_t^4/100
\end{equation}
on the full Voronoi cell is proved in Appendix~\ref{app:cell-certificate}.
Since $N\ge2$, a shortest nonzero vector of $\Gamma$ has length
$\rho\le\ell/\sqrt3<\ell$ (take any nonzero coset in the Voronoi
cell), and represents a nonzero coset. Evaluating at this vector gives
the asserted asymptotic upper bound. By \eqref{eq:cell-symbol-gap},
each minimizing label then has $r_t=O(\rho)$, so the same uniform Taylor
expansion and $r_t\ge\rho$ give the lower bound. If $D$ is a basis
with bounded condition number, both its singular values are
comparable to $\sqrt N$ since their product is $N$.
As $\Lambda^*=D^{-T}\Z^2$, this gives $\rho\asymp N^{-1/2}$.
In the stated one-row cell,
$\Gamma=\Z a_1+\Z a_2/N$ and $\rho=\ell/N$, since any vector off
$\R a_2$ has distance at least $\sqrt3\,\ell/2$ to that line.

For the folded kernel $K_Q$ of Proposition~\ref{prop:projector},
$K_Q(z,z)\le\sum_{\lambda\in\Lambda}e^{-\pi|\lambda|^2/2}\le P_A$.
Reproduction gives $|w(z)|\le K_Q(z,z)^{1/2}\|w\|_Q$. Thus $\|w\|_\infty\le
\sqrt{P_A}$ and, using the primitive cell for $\sqrt N v$,
$\|v\|_\infty\le\sqrt{P_A/N}$. Expansion of the quartic numerator gives
\[
 (1+s^2)^2\delta(u)=s^2 H(w)+s^3 E_3+s^4\bigl(\beta_Q(w)-\ThetaTri\bigr),
\]
where $E_3=4N\int_Q |w|^2\operatorname{Re}(\bar v w)$ and
$|E_3|\le4N\|v\|_\infty\|w\|_\infty\|w\|_Q^2\le4P_A\sqrt N$.
Since $H(w)\ge\rho^4/100$, the choice $s\le s_0$ makes
$s|E_3|+s^2\ThetaTri\le H(w)/2$. Thus, on \eqref{eq:cell-chart},
$\delta(u)\ge s^2 H(w)/8$. Since $d([u],[v])^2=2-2/\sqrt{1+s^2}
=s^2+O(s^4)\le s^2$, we get both the chart estimate and optimality
at the tangent level. At $N=1$ projective space consists of one point.
\end{proof}

\begin{corollary}[Local displacement of simple zeros]\label{cor:cell-zero-response}
Suppose $N\ge2$. Denote the zeros of $u,v$ on $\C/\Lambda$,
listed with multiplicity, by $z_j(u),z_j(v)$, $1\le j\le N$.
With $\mathfrak S_N$ the permutations of these indices, define
\[
 D_{\max}(u,v)=\min_{\sigma\in\mathfrak S_N}
  \max_{1\le j\le N}d_\Lambda(z_j(u),z_{\sigma(j)}(v)),\qquad
 C_v=\limsup_{\substack{[u]\to[v]\\ [u]\ne[v]}}
        \frac{D_{\max}(u,v)}{\sqrt{\delta(u)}}.
\]
There are constants $b_1,b_2,r_*>0$ depending only on the primitive
triangular state such that
\begin{equation}\label{eq:cell-zero-sums}
 b_1\sum_{0<r_t<r_*}r_t^{-2}\le C_v^2
 \le b_2\sum_{t\ne0}r_t^{-2}.
\end{equation}
Thus $C_v\asymp\sqrt{N\log N}$ on $mA$, $N=m^2$, and
$C_v\asymp N$ on the one-row cells of Theorem~\ref{thm:cell-dispersion}.
Throughout, the comparison ray belongs to the same fixed holonomy.
\end{corollary}
\begin{proof}
Let $U=\sqrt N v$, with unit norm on a primitive cell. For a zero
$z_j=z_j(v)$ define $F_j(z)=e^{\pi|z|^2/2}(T_{-z_j}U)(z)$ and
$d_0=|F_j'(0)|$. The zero is simple, so $d_0>0$, and $T_aU$ is
a constant phase times $U$ for every $a\in A$, so $d_0$ is
independent of $j$. The implicit function theorem continues each zero smoothly
on its own disjoint disk. The first displacement along $v+s w$ has
modulus $\sqrt N\,|w(z_j)|/d_0$. At fixed cell the remainder is uniform
over unit tangents. Hence
\[
 C_v^2=\frac{N}{d_0^2}\max_j\sup_{0\ne w\perp v}\frac{|w(z_j)|^2}{H(w)} .
\]
The disks give the unique short matching. Distinct triangular rays of
the same holonomy have distinct zero sets (the quotient of entire factors
with identical zeros is periodic and constant), and there are only
finitely many. Thus minimizing over those rays gives the same limit.
If $L$ is a Lipschitz constant for $|U|$, then $\sqrt N\,|v_t(z_j)|
=|U(z_j-t)|\le Lr_t$. By \eqref{eq:cell-symbol-gap},
$H(w)\ge\sum_{t\ne0}r_t^4|c_t|^2/100$, and Cauchy--Schwarz yields
the upper bound with $b_2=100L^2/d_0^2$.

Choose $r_*<\ell/3$ so that $|U(z_j-t)|\ge d_0r_t/2$ and
$L_-(t)\le2\kappa_\triangle r_t^4$ there. For every pair $\{t,-t\}$ in this
range the labels are distinct. Its soft eigenspace admits an orthonormal
real basis with coordinates $(1,-\zeta)/\sqrt2,(i,i\zeta)/\sqrt2$
for some $|\zeta|=1$. The squared moduli of their evaluations at $z_j$
sum to $|v_t(z_j)|^2+|v_{-t}(z_j)|^2$. The squared operator norm of
evaluation from the real $H$-norm to $\C$ is at least half its squared
Hilbert--Schmidt norm on these soft modes, since the image has real
dimension at most two. Summing gives $b_1=1/(16\kappa_\triangle)$.
For $\Lambda=mA$ the displacement grid is $\Gamma=A/m$.
For a compatible primitive orientation $A'$ its Voronoi cell contains
$B_{\ell/2}$ and lies in $B_{\ell/\sqrt3}$, regardless of rotation.
The $j$th hexagonal ring of the grid $A/m$ has $6j$ vectors of
length between $\sqrt3\,\ell j/(2m)$ and $\ell j/m$.
The lower sum in \eqref{eq:cell-zero-sums} contains whole rings
up to $c m$, and the upper sum is bounded by the sum over rings up
to $C m$, with fixed $0<c<C$. Since
$\sum_{j\le m}(6j)(m/j)^2\asymp m^2\log m$, both bounds give the
stated order. For the one-row cell,
the labels have radii $\ell |j|/N$, $|j|\le N/2$, counted once modulo
$N$. The other parallel rows are at distance $\sqrt3\,\ell/2$.
Here both bounds have order $N^2$.
\end{proof}

\subsection{An explicit global constant on every compatible cell}\label{subsec:explicit-global}

The chart in \eqref{eq:cell-chart} shrinks with the cell. To extend a
quantitative estimate to all states we control their Weyl coefficients
outside the integer norm cone. The next lemma quantifies the
split-prime argument of Lemma~\ref{lem:rig-hyperbolic}.

\begin{lemma}[Quantitative support on a prime-power component]\label{lem:cell-quant-comb}
Let $d=p^k$ for an odd prime $p$, and let
$v=\sum_{t\in\Z/d\Z}e_t\otimes v_t$ be a unit vector in
$\C^d\otimes K$. For $F_X(t)=|v_{t+X}\rangle\langle v_t|$, let
$\widehat F_X(Y)=d^{-1}\sum_{t\bmod d}F_X(t)e^{-2\pi iYt/d}$.
Let $(\Pi_X F_X)(t)=
\sum_{XY=0\bmod d}\widehat F_X(Y)e^{2\pi iYt/d}$.
With $\|B\|_{\rm HS}^2=\tr(B^*B)$, put
\[
 E_d(v)=\sum_{X,t}\|F_X(t)-(\Pi_X F_X)(t)\|_{\rm HS}^2 .
\]
Among the scalar unit combs $f$ of \eqref{eq:rig-comb-character}
there is one for which
\[
 1-\|(\langle f|\otimes I)v\|^2\le 2^{16}d^4 E_d(v).
\]
\end{lemma}
\begin{proof}
Induct on $k$, starting with the trivial group. Write $E=E_d(v)$.
The claim is immediate for $d^4E\ge2^{-16}$, so assume
$\sqrt E<1/(256d^2)$. Let $P_a=\sum_{t\equiv a\bmod p}\|v_t\|^2$,
$\epsilon=1-\max_aP_a$, and
\[
 m=\sum_{p\nmid X,t}\|F_X(t)\|_{\rm HS}^2
 =1-\sum_aP_a^2\ge\epsilon.
\]
For units $X$ the projection is the constant
$B_X=d^{-1}\sum_t F_X(t)$, and the total variance of these strips
is at most $E$.

First suppose $m\le1/12$, and choose a most massive class $a$.
For every unit $X$ the fraction of $t$ for which both ends $t,t+X$
lie outside $a$ is $\gamma=(p-2)/p\ge1/3$. On this subset of strips
the total squared norm of the $F_X(t)$ is at most $\epsilon^2$,
by summing the ordered products $\|v_t\|^2\|v_{t+X}\|^2$. The
triangle inequality yields
$\gamma\sum_{p\nmid X}d\|B_X\|_{\rm HS}^2\le(\sqrt E+\epsilon)^2$.
Adding back the variance gives $m\le7E+6m^2$ and hence $\epsilon\le14E$.
Put $w_j=v_{a+pj}/\sqrt{1-\epsilon}$. For $X=pX'$, $\Pi_X$ averages
over translations by multiples of $\gcd(X,d)$, preserves the class
$a$, and restricts there to the smaller projection $\Pi_{X'}$.
Thus $E_{d/p}(w)\le E/(1-\epsilon)^2$. A smaller comb extends by
zero to a comb in the original group. Its loss in the original space
is at most $14E+2^{16}(d/p)^4E/(1-\epsilon)\le2^{16}d^4 E$.

If $m>1/12$, some unit $X$ satisfies
$\sum_t\|F_X(t)\|_{\rm HS}^2\ge1/(12d)$. Put $B=B_X$.
Then $d\|B\|_{\rm HS}^2\ge1/(12d)-E\ge1/(16d)$, and
$\|F_X(t)-B\|_{\rm HS}\le\sqrt E$ gives $\|F_X(t)\|_{\rm HS}\ge1/(5d)$
for every $t$. Let $P$ be the projection onto the range of $F_X(0)$,
spanned by a unit $b'$. We have $\|(I-P)F_X(t)\|_{\rm HS}\le2\sqrt E$.
Dividing by the norm of this rank-one outer product gives
$\|(I-P)v_t\|\le10d\sqrt E\,\|v_t\|$ for every $t$.
Set $z_t=\langle b',v_t\rangle$ and $c=\langle b',Bb'\rangle$. Then
\[
 |z_{t+X}\bar z_t-c|\le\sqrt E,\qquad
 |z_{t+X}\bar z_t|\ge[1-(10d\sqrt E)^2]/(5d)\ge1/(6d),
 \qquad |c|\ge1/(7d).
\]
With $\sigma=7d\sqrt E$, $d\sigma<7/256$, the logarithmic modulus
and principal argument of $z_{t+X}\bar z_t/c$ are each bounded by
$2\sigma$ in absolute value. Consequently
$b_t=\log|z_t|-\tfrac12\log|c|$ satisfies
$|b_{t+X}+b_t|\le2\sigma$. Alternating this recurrence around the
single odd cycle gives $|b_t|\le d\sigma$.
The sum of all lifted phase increments is a multiple of $2\pi$.
Hence some $d$th root of unity $\zeta$ has angular distance at most
$2\sigma$ from $c/|c|$, and each increment has angular distance
at most $4\sigma$ from $\zeta$. The sequence
$y_{jX}=\sqrt{|c|}(z_0/|z_0|)\zeta^j$ is a scalar multiple of
a character. Summing phase errors along the cycle gives
$|y_t-z_t|\le |z_t|(e^{d\sigma}-1+4d\sigma)\le6d\sigma |z_t|$.
The squared distance from $v$ to the character line tensored with
$K$ is bounded by its squared distance to $\sum_t y_t e_t\otimes b'$,
at most $(100d^2+1764d^4)E\le2^{16}d^4E$. This completes the induction.
\end{proof}

\begin{theorem}[Global stability with an explicit constant]\label{thm:cell-global-explicit}
Assume \textup{(G)}. After rotation suppose $\Lambda\subset A$ has index $N\ge2$. Put
$n=\min\{j\in\N:jA\subset\Lambda\}$, the exponent of $A/\Lambda$,
and $M=n^2$. For every choice of
boundary phases and every $L^2(Q)$ unit state $u$,
\begin{equation}\label{eq:cell-global-explicit}
 \delta(u)\ge c_g d([u],\mathcal Z_{\Lambda,\tau})^2,\qquad
 c_g=\frac{a_0 e^{-\pi hM/3}}{2^{18}M^5}.
\end{equation}
Here $a_0,h$ are the constants of Proposition~\ref{prop:quantitative-certificate}.
One may use $M=N$ for $\Lambda=mA$ and $M\le N^2$ in general.
\end{theorem}
\begin{proof}
Since $nA\subset\Lambda$, extension to the larger cell $nA$ with
rescaling by $\sqrt{N/M}$ is an isometry. It preserves $\beta$ and
the overlap measure as in the proof of Theorem~\ref{thm:rig-integer-shell}.
On this larger cell label the Weyl operators by $z\in\OO/M\OO$ and let
\[
 \mathcal F_M=\{z\in\OO/M\OO:\ENorm(z)\not\equiv0\bmod M\},
 \qquad \eta=M^{-1}\sum_{z\in\mathcal F_M}q_z .
\]
Use the prime factors in \eqref{eq:rig-crt-hilbert}. For $d=p^k\parallel M$,
the squared Hilbert--Schmidt error of projecting $|u\rangle\langle u|$
onto the allowed local Weyl labels, retaining all other components,
is at most $\eta$. Indeed the normalized Weyl operators $U_z/\sqrt M$
are orthonormal, and violation of the local norm condition implies
violation of the global condition. For a split prime the local error
equals $E_d(u)$ of Lemma~\ref{lem:cell-quant-comb}: in the coordinates
of \eqref{eq:rig-norm-cone} giving $XY=0$, each matrix strip of
$|u\rangle\langle u|$ is precisely the operator-valued $F_X(t)$.
The lemma supplies a local ray projection $P_p$ with loss
$\langle u,(I-P_p)u\rangle\le2^{16}d^4\eta$.

For the other primes the allowed subgroup is maximal isotropic,
since every inert prime has even exponent in $M=n^2$. In its joint
eigenbasis write $u=\sum_i e_i\otimes b_i$. The Weyl projection keeps
exactly the diagonal blocks, so its squared error is $1-\sum_i\|b_i\|^4$.
Projecting onto the most massive $e_i$ gives loss at most this error.
The chosen projections on distinct tensor factors commute and
$I-\prod P_p\le\sum(I-P_p)$. Their product is a single ray $[Z]$ with
\[
 1-|\langle u,Z\rangle|^2\le2^{16}M^4\eta,
\]
using $\sum_{p^k\parallel M}(p^k)^4\le M^4$. Its overlaps are the
products of the subgroup indicators \eqref{eq:rig-Hr} and their
inert or ramified counterparts. Thus \eqref{eq:rig-ideal-support}
and \eqref{eq:rig-rotated-comb} give a one-flux triangular ray.

If $2^{16}M^4\eta<1/2$, then $|\langle u,Z\rangle|^2>1/2$.
For each $\lambda\in\Lambda$, $T_\lambda$ acts on the large cell and
$u$ is its eigenvector. If $T_\lambda$ lay outside the stabilizer of
$[Z]$, the subgroup-indicator overlap would make $Z,T_\lambda Z$
orthogonal, although both have squared overlap $>1/2$ with $u$.
Thus $Z$ is an eigenvector of each original period, and its nonzero
overlap with $u$ forces their eigenvalues to coincide. Descend $Z$
to the prescribed holonomy. Here $d^2\le2(1-|\langle u,Z\rangle|^2)$.
In the complementary case use $d^2\le2$, since the original cell
admits a triangular ray with these phases. In both cases
\[
 d([u],\mathcal Z_{\Lambda,\tau})^2\le2^{18}M^4\eta .
\]
The frequencies representing a label $z\in\mathcal F_M$ form a coset
$c_A z/n+nA^*$. The covering radius of $nA^*$ is
$n\ell/\sqrt3$. Choosing a shortest representative $k$ gives
$s(k)\le b n^2\ell^2/3=M/3$. Since
$s(k)=\ENorm(z)/M$ is nonintegral, $\dist(s(k),\Nodes)\ge1/M$.
In the first integral of \eqref{eq:two-slacks} keep one such nonzero
representative per forbidden label. The real-side margin gives
$\delta(u)\ge a_0e^{-\pi hM/3}M^{-2}\sum_{z\in\mathcal F_M} q_z
=a_0 e^{-\pi hM/3}\eta/M$ as required.
\end{proof}

If $N$ has no prime divisor congruent to $1\bmod3$, the two margins
of Proposition~\ref{prop:quantitative-certificate} give the stronger
choice $c_g=a_0N(1+N^{-1/2})n^{-4}e^{-\pi h n^2/3}$. Indeed on
$n^{-1}A^*$ the integer radii $s(k)\in\Z$ occur exactly on $A^*$:
the inert and ramified valuations above imply
$n^2\mid\ENorm(z)$ precisely when $z\in n\OO$. The Smith invariants
of $A/\Lambda$ are $N/n,n$: in a suitable integer basis of $A$
the two generators of $\Lambda$ have coordinates $(N/n,0)$ and
$(0,n)$. Taking duals gives
$n A^*\subset N\Lambda^*\subset A^*\subset\Lambda^*\subset n^{-1}A^*$. In the original Weyl group
$\Lambda^*/N\Lambda^*$, the subgroup $A^*/N\Lambda^*$ is maximal
isotropic of size $N$. Each joint eigenvector spans a triangular ray since its magnetic
translations by $A$ preserve that line.
If $e_i$ are these unit eigenvectors, put $p_i=|\langle e_i,u\rangle|^2$
and $p_*=\max_i p_i$. Writing $H=A^*/N\Lambda^*$, Parseval on
the diagonal algebra gives $\sum_{k\in H}q_k=N\sum_i p_i^2$.
Subtracting from \eqref{eq:qconstraints} shows that the sum of
$q_k$ outside $H$ equals $N(1-\sum_i p_i^2)$.
It is at least $\tfrac N2(1+\sqrt{p_*})\,2(1-\sqrt{p_*})$.
The last factor bounds the squared distance to the equality set from
above, and $p_*\ge1/N$. Each outside label has a representative with
$s(k)\le n^2/3$ and $\dist(s(k),\Nodes)\ge1/n^2$. In
\eqref{eq:two-slacks} both integrals retain these weights, since
the two measures are quarter-turns of each other and the bounds are
radial. This proves the claimed choice. The optimal global order for
all states on homothetic cells remains open.

\paragraph{A deficit threshold for matching zeros.}
To make the small-deficit condition explicit, put $r_0=\ell/10$,
$y_0=\sqrt3/2$, $q_0=e^{-\pi y_0}$ and
\[
 d_*=\frac3\ell\left(\frac{\sqrt2}{\ell}\right)^{1/2}
       q_0^{1/4}e^{-\pi r_0^2}.
\]
We claim that any triangular state $U$ of norm one per primitive
cell, with a zero at the origin, satisfies $|U(z)|\ge d_*|z|$ for
$|z|\le r_0$. For $\nu=\tfrac12+i y_0$, define
\[
 F(w)=2\sum_{k=0}^\infty(-1)^k e^{i\pi\nu(k+1/2)^2}\sin((2k+1)w),
 \quad
 U_*(z)=\left(\frac{\sqrt2}{\ell}\right)^{1/2}
 e^{-\pi |z|^2/2+\pi z^2/2} F(\pi z/\ell).
\]
This series converges locally normally. From the exponential form
of the sine, index translation gives
$F(w+\pi)=-F(w)$ and $F(w+\pi\nu)=-e^{-i\pi\nu-2iw}F(w)$.
Thus $U_*$ is magnetic-periodic on $A$ and vanishes at the origin.
To check its normalization, write $z=x+iy$. Integrating
$e^{-2\pi y^2}|F(\pi z/\ell)|^2$ across a horizontal
interval of length $\ell$ leaves
$\ell\sum_{k\in\Z}e^{-2\pi(y+(k+1/2)/\ell)^2}$, since
$y_0=1/\ell^2$. Integrating over $0\le y<1/\ell$ gives
$\ell/\sqrt2$. Consequently $\|U_*\|_{L^2(Q_A)}=1$, where
$Q_A$ is one primitive cell. By the zero count and the bounded
entire quotient argument used in Corollary~\ref{cor:rig-equality},
every $U$ with these zeros and normalization has the same modulus
as $U_*$, up to rotation.

For $|z|\le r_0$ put $w=\pi z/\ell$. The identity
$|\sin(x+iy)|^2=\sin^2x+\sinh^2y$ gives $|\sin w|\ge2|z|/\ell$.
Using $|\sin(kw)|\le k|w|e^{k|\operatorname{Im}w|}$, the tail
of $F$ divided by $4q_0^{1/4}|z|/\ell$ is bounded by
\[
 \frac{\pi}{2}\sum_{k\ge1}(2k+1)q_0^{k(k+1)}e^{(2k+1)\pi/10}
 \le\frac{9\pi}{4}\frac{x}{(1-x)^2}<\tfrac14,
 \qquad x=(3/20)^2.
\]
Here $q_0<1/10$, $e^{\pi/10}<3/2$, and $k(k+1)\ge 2k$.
The absolute value of the leading term of $F$ is at least
$4q_0^{1/4}|z|/\ell$, while the Gaussian prefactor in $U_*$
has exponential modulus $e^{-\pi(\operatorname{Im}z)^2}$.
This proves the claimed lower bound (at $z=0$ it is immediate).
Write $L_0=e^{\pi/2}\sqrt{P_A}$, and define
\[
 C_{\rm z}=\frac{40\sqrt8\,L_0}{d_*}
   \max_{A'}\left(\sum_{t\in\Gamma/A',\,t\ne0}r_t^{-2}\right)^{1/2},
 \qquad
 \varepsilon_{\rm z}=\min\left\{
 c_g\left(2-\frac2{\sqrt{1+s_0^2}}\right),
 \frac{\min(r_0,\rho)^2}{C_{\rm z}^2}\right\}.
\]
The maximum runs over compatible primitive triangular orientations
$A'$, and $r_t$ is measured relative to $A'$. This is a finite set,
since a fixed nonzero vector of $\Lambda$ can be represented by only
finitely many vectors of that length in the primitive lattice. If
$\delta(u)\le\varepsilon_{\rm z}$, the maximum zero displacement to
some equality ray is at most $C_{\rm z}\sqrt{\delta(u)}$.
Indeed \eqref{eq:cell-global-explicit} places a nearest ray within
the chart \eqref{eq:cell-chart}, where $s\sqrt{H(w)}\le\sqrt{8\delta}$.
The bound $\|U\|_\infty\le\sqrt{P_A}$ and Cauchy's derivative estimate
in a unit disk centered in magnetic gauge give the Lipschitz constant
$L_0$ for $|U|$. At distance $r\le\rho$ from a simple zero $z_j$,
$\sqrt N\,|v_t(z)|\le L_0(r+r_t)\le2L_0 r_t$. Cauchy--Schwarz and
\eqref{eq:cell-symbol-gap} give
\[
 \sqrt N\,s|w(z)|\le20 L_0s\sqrt{H(w)}
              \left(\sum_{t\ne0}r_t^{-2}\right)^{1/2}.
\]
On the circle $r=C_{\rm z}\sqrt{\delta}>0$ this is at most $d_*r/2$,
while $\sqrt N |v(z)|\ge d_*r$. Rouch\'e's theorem gives one zero
per disk; the equality case follows directly. Thus the two orders in
Corollary~\ref{cor:cell-zero-response} are available under an explicit,
cell-dependent deficit threshold.

\subsection{Disk limits and the thermodynamic Abrikosov energy}\label{sec:disks}

For $z\in\C$ put $W(z)=(|z|^2-1)^2$. If $0<|\Omega|<\infty$ and
$u\in L^4(\Omega)$ has $\int_\Omega|u|^2>0$, write
$M_j=\langle|u|^j\rangle_\Omega$ for $j=2,4$. Minimizing
$t^4M_4-2t^2M_2+1$ in $t\ge0$ gives
\begin{equation}\label{eq:amplitude}
 \min_{t\ge0}\langle W(tu)\rangle_\Omega
 =1-\frac{M_2^2}{M_4}=1-\frac1{\beta_\Omega(u)},\qquad
 t_{\min}^2=M_2/M_4 .
\end{equation}
For each radius $R>0$ and each entire function $F$ write
$u_F(z)=e^{-\pi|z|^2/2}F(z)$ and set
\[
 b_R^*=\inf_{\substack{F\ {\rm entire}\\F\not\equiv0}}\beta_{B_R}(u_F),
 \qquad d_R^*=\inf_{F\ {\rm entire}}\langle W(u_F)\rangle_{B_R},
 \qquad d_\triangle=1-\ThetaTri^{-1}.
\]
The zero function is allowed in the second infimum. Its discrepancy is
one, strictly larger than the optimized discrepancy for any nonzero
candidate by \eqref{eq:amplitude}. Since entire functions are closed
under rescaling, the same identity on $B_R$ and on a torus gives
\begin{equation}\label{eq:dbidentity}
 d_R^*=1-(b_R^*)^{-1},\qquad
 \int_Q W(p)\ge |Q|d_\triangle \quad(p\in\LLL_{\Lambda,\tau}).
\end{equation}
The torus inequality uses the Gaussian input \textup{(G)} through
Theorem~\ref{thm:torus-bound}. The first equality is algebraic.

\begin{theorem}[Perimeter order on disks]\label{thm:disk}
Under \textup{(G)} there are absolute constants $c,C>0$ and $R_0\ge1$
such that, for every real $R\ge R_0$,
\begin{equation}\label{eq:diskrate}
 \frac cR\le d_\triangle-d_R^*\le\frac CR,\qquad
 \frac cR\le\ThetaTri-b_R^*\le\frac CR .
\end{equation}
The lower bounds for these two differences hold independently of
\textup{(G)}. At each $R>0$, replacing the entire factors by
polynomials of arbitrary degree gives the same infima. The same is
true if one allows all factors holomorphic on $B_R$ with
$u_F\in L^4(B_R)$. With a single factor chosen for all radii one has
\[
 \inf_{\substack{F\ {\rm entire}\\F\not\equiv0}}
    \liminf_{R\to\infty}\beta_{B_R}(u_F)=\ThetaTri,
 \qquad \lim_{R\to\infty}\beta_{B_R}(u_P)=+\infty
            \quad(0\ne P\in\C[z]).
\]
\end{theorem}
\begin{proof}
Let $Q_A=(a_1,a_2)[-\tfrac12,\tfrac12)^2$ and take a one-flux
field $v_\triangle$ on $A$ of mean square one. Its fourth moment on
$Q_A$ is $\ThetaTri$ by \eqref{eq:one-flux-theta}. Thus
$u_\triangle=v_\triangle/\sqrt{\ThetaTri}$ has
$\langle W(u_\triangle)\rangle_{Q_A}=d_\triangle$. Its modulus is
bounded and $A$-periodic, and $|T_a u_\triangle(z)|=|u_\triangle(z-a)|$.
Integrating first in $a$ gives
\begin{equation}\label{eq:translate-average}
 \int_{Q_A}\langle W(T_a u_\triangle)\rangle_\Omega\,d^2a
 =\frac1{|\Omega|}\int_\Omega\!\int_{Q_A} W(u_\triangle(z-a))\,d^2a\,d^2z
 =d_\triangle .
\end{equation}
In particular $0\le d_R^*\le d_\triangle$ for every $R>0$.

\emph{Comparison with a torus.}
Fix $R\ge1$ and an entire-field competitor $u=u_F$. The distance
from the center of $Q_A$ to its nearest edge is the inradius
$r_{\rm in}=\tfrac12|a_1\wedge a_2|/|a_1|=1/(2\ell)$. Set
$m=\lceil3R/r_{\rm in}\rceil$, $\Lambda=mA$, $Q=mQ_A$. Then
$\dist(B_R,\partial Q)\ge2R$. On $Q$ define $w=u$ on $B_R$ and
$w=u_\triangle$ outside $B_R$. Extend $w$ over $\C$ with the
$\Lambda$-holonomy inherited from $u_\triangle$. The periodic lift
of the distance from the interface in the torus is
\[
 \rho(x)=\min_{\lambda\in\Lambda}\bigl||x-\lambda|-R\bigr|.
\]
For $0<\sigma\le1$ put $\eta=e^{-\sigma\rho}$,
$v=(1-\eta)w$, $p=\Pi_Qv$ and $e=p-v$, where $\Pi_Q$ is the
orthogonal projection in the prescribed cell norm. The circular
traces of $v$ on both sides vanish. Piecewise differentiation therefore
gives its weak first derivatives without a boundary term. In
particular $v\in W^{1,4}(Q)$ with magnetic boundary conditions, and
$|\DD v|=|w\,\partial_{\bar z}\eta|\le\sigma\eta|w|$ a.e.,
since $\rho$ is $1$-Lipschitz.

With $H(x)=e^{-\pi|x|^2/2}/(\pi|x|)$ for $x\ne0$, the kernel formula in
Lemma~\ref{lem:projection-error} gives $|e|\le H*|\DD v|$ on the
periodic extensions of the moduli. Approximation by smooth sections
in $W^{1,4}$ justifies the formula for $v$. Since
$\eta(y)/\eta(x)\le e^{\sigma|y-x|}$, Young's inequality gives
\begin{equation}\label{eq:disk-mass}
 \|\eta^{-3/4}e\|_{L^4(Q)}
 \le \sigma K_0\|\eta^{1/4}w\|_{L^4(Q)},\qquad
 K_0=\int_{\R^2}H(h)e^{3|h|/4}\,d^2h<\infty.
\end{equation}
Indeed $\eta(x)^{-3/4}\eta(y)\le
e^{3|x-y|/4}\eta(y)^{1/4}$, and the integral over $Q$ of
$\sum_{\lambda\in\Lambda}H(x+\lambda)e^{3|x+\lambda|/4}$ is $K_0$.
Let $B=\int_Q\eta(1+|w|^4)$. Equation~\eqref{eq:disk-mass}
bounds the $L^4(\eta\,d^2x)$ norm of $e/\eta$ by $\sigma K_0B^{1/4}$.
Expanding the two powers in $W$ and using $|v|\le|w|$ gives
$|W(v+e)-W(v)|\le8\sum_{j=1}^4(1+|w|)^{4-j}|e|^j$. Using $\eta^j\le\eta$
and H\"older's inequality for $\eta\,d^2x$ therefore gives
\begin{equation}\label{eq:discrepancy-error}
 \left|\int_Q W(p)-\int_Q W(v)\right|\le C_1\sigma B
\end{equation}
with $C_1=8\sum_{j=1}^4 8^{1-j/4}K_0^j$, since
$\int_Q\eta(1+|w|)^4\le8B$ and $\sigma^j\le\sigma$.
On the other hand, with $t=|w|^2$,
\begin{equation}\label{eq:one-sided-cutoff}
 W(v)-W(w)\le\eta(-t^2+4t)\le\eta(8-t^2/2).
\end{equation}
Here $1-(1-\eta)^4\ge\eta$ and $1-(1-\eta)^2\le2\eta$.
Fix $\sigma=\min\{1,1/(4C_1)\}$. Adding the last
two estimates absorbs the weighted fourth moment of $w$, even for
competitors whose mass concentrates at the circle. Thus
\begin{equation}\label{eq:disk-master}
 |Q|d_\triangle\le\int_Q W(p)\le\int_Q W(w)+9\int_Q\eta .
\end{equation}
The first inequality is the torus bound in \eqref{eq:dbidentity}.
The torus weight is bounded by the sum of the plane weights for all
periodic copies of the circle. Unfolding gives
$\int_Q\eta\le 2\pi\int_0^\infty s e^{-\sigma|s-R|}\,ds\le C(R+1)$.
Let $D_A=\operatorname{diam}(Q_A)$. Every translate $a+Q_A$,
$a\in A$, meeting the circle lies in the annulus
$(R-D_A)_+\le|x|\le R+D_A$, of area $O(R+1)$, where $t_+=\max(t,0)$.
Every complete primitive cell contributes exactly $d_\triangle$, so
$\int_{B_R}W(u_\triangle)=\pi R^2d_\triangle+O(R+1)$.
Subtracting the actual integral of $W(u_\triangle)$ on $Q\setminus B_R$
from \eqref{eq:disk-master} proves $d_R^*\ge d_\triangle-C/R$.

\emph{A boundary variation.}
Set $g=(|u_\triangle|^2-1)u_\triangle$, $u_a=T_au_\triangle$,
and $g_a=T_ag$. The bounded continuous function $g$ is nonzero in
a punctured neighborhood of a simple zero of $u_\triangle$. Let $P$ be the plane LLL projection of Proposition~\ref{prop:projector}.
For $h\in L^2(\C)$ or bounded $h$ it is given by
$Ph(z)=\int_\C K(z,w)h(w)\,d^2w$, with $K$ as in \eqref{eq:kernel}.
The identity $PT_a=T_aP$ follows either by the translation law for
$K$ or by change of variable $w\mapsto w+a$ in this integral.

Put $v_{a,R}=P(\mathbf1_{B_R}g_a)$.
Here $\mathbf1_{B_R}g_a\in L^2(\C)$, so orthogonality and
$\int_\C|K(z,w)|\,d^2w=2$ give
\[
 \operatorname{Re}\int_{B_R}\overline{g_a}v_{a,R}
 =\|v_{a,R}\|_{L^2(\C)}^2,\qquad
 \|v_{a,R}\|_\infty\le 2\|g\|_\infty .
\]
For $0\le t\le1$ and $v=v_{a,R}$, expansion gives
$W(u_a-tv)\le W(u_a)-4t\operatorname{Re}(\overline{g_a}v)
 +C_2t^2|v|^2$ with
$C_2=2(\|u_\triangle\|_\infty^2+1)
 +(2\|u_\triangle\|_\infty+2\|g\|_\infty)^2$.
Choosing $t=\min(1,2/C_2)>0$, we obtain an entire LLL competitor
whose integrated discrepancy on the disk decreases by at least
$2t\|v_{a,R}\|_{L^2(\C)}^2$.

To bound this gain, fix a unit vector $\nu$ and put
$H_\nu=\{w:\nu\cdot w<0\}$. We claim that
\[
 I(\nu):=\int_{Q_A}\int_{-1}^1
     |P(\mathbf1_{H_\nu}g_a)(s\nu)|^2\,ds\,d^2a>0.
\]
For these bounded half-plane inputs $P$ denotes its absolutely
convergent kernel integral. Removing the Gaussian factor from the
output gives an entire function by local domination of all kernel
derivatives. For $\lambda\in A$, $T_\lambda g=\tau_\lambda g$ with
$|\tau_\lambda|=1$ by the holonomy of $u_\triangle$. The composition
law of magnetic translations gives $g_{a+\lambda}$ as a scalar of
modulus one times $g_a$. If $I(\nu)=0$, continuity in $(a,s)$ and this
periodicity of the modulus imply vanishing for every $a\in\C$ and
$|s|<1$. The identity theorem then gives vanishing at every output
point. Magnetic translation covariance shows that the kernel integral
of $g$ cut off on any translate of $H_\nu$ vanishes identically.
Rotate both arguments of $K$ by the same angle, preserving the
kernel, so the translated half-planes are $\{\Re w<\xi\}$, $\xi\in\R$.
Write $g$ for the rotated input. For each real output $x$,
differentiate the zero half-plane integral with respect to $\xi$.
On the boundary $w=\xi+iy$ the kernel is
$e^{-\pi(x-\xi)^2/2}e^{-\pi y^2/2}e^{-i\pi xy}$, so
\[
 \int_\R e^{-i\pi xy}e^{-\pi y^2/2}g(\xi+iy)\,dy=0
 \quad(x,\xi\in\R).
\]
The derivative follows from continuity and Gaussian domination.
Injectivity of the one-dimensional Fourier transform and continuity
force $g=0$, proving the claim.

Write $\nu=(\cos\theta,\sin\theta)$. In the annulus $R-1<|z|<R+1$,
translate each point $(R+s)\nu$ by $-R\nu$. Covariance of $P$ and
invariance of the cell average under a shift of the parameter $a$ give
\[
 \int_{Q_A}|v_{a,R}((R+s)\nu)|^2\,d^2a
 =\int_{Q_A}|P(\mathbf1_{B_R(-R\nu)}g_a)(s\nu)|^2\,d^2a .
\]
The translated disk has equation $2R\nu\cdot w+|w|^2<0$, so its
indicator converges almost everywhere to $\mathbf1_{H_\nu}$. For
$|s|\le1$ the Gaussian kernel supplies an integrable majorant in $w$,
uniformly in $(s,\nu,a)$, namely $\|g\|_\infty
 e^{-\pi(|w|-1)_+^2/2}$, and the projected values are bounded by
$2\|g\|_\infty$. Dominated convergence with polar Jacobian $R+s$
therefore yields
\[
 \liminf_{R\to\infty}\frac1R\int_{Q_A}\|v_{a,R}\|_{L^2(\C)}^2\,d^2a
 \ge\int_0^{2\pi} I(\nu)\,d\theta=:J_0>0.
\]
The integral is measurable by the same kernel domination. By
\eqref{eq:translate-average}, the average initial discrepancy integral
is $\pi R^2 d_\triangle$. For every sufficiently large $R$ the mean
gain is at least $tJ_0 R$, and some translated, corrected state
attains that gain relative to $\pi R^2d_\triangle$. This proves
$d_R^*\le d_\triangle-tJ_0/(\pi R)$ using only the triangular trial
state and the Fock kernel.

The derivative of $x\mapsto(1-x)^{-1}$ on $[0,d_\triangle]$ lies
between $1$ and $\ThetaTri^2$. The quotient estimate now follows from
\eqref{eq:dbidentity}. Taylor polynomials approximate each entire
factor uniformly on each fixed closed disk, so both moments converge
and the second moment of a nonzero target stays positive. This proves
the polynomial assertion. If $F$ is only holomorphic in $B_R$
and $u_F\in L^4(B_R)$, then $F\in L^4(B_R)$ because the weight on
the disk is bounded below. For $0<r<1$ set $F_r(z)=F(rz)$.
It is holomorphic on $B_{R/r}$, and $F_r\to F$ in $L^4(B_R)$ as
$r\uparrow1$ by continuity of dilations of the zero extension in
$L^4(\R^2)$ (first approximate it by continuous compactly supported
functions). Approximation of each $F_r$ by its Taylor polynomials
now gives the same two infima for disk-holomorphic factors.

The uniform lower bound applies to each fixed entire state. For a
fixed triangular state, the second and fourth disk averages differ
from the cell averages by $O(R^{-1})$, by the same boundary cell
count. Its ratio therefore tends to $\ThetaTri$. For a fixed nonzero
polynomial $P_0$, both plane integrals
$I_j=\int_\C|e^{-\pi|z|^2/2}P_0|^j$ are finite and positive for $j=2,4$,
so its disk ratio is asymptotic to $\pi R^2 I_4/I_2^2$.
\end{proof}

\subsubsection{The thermodynamic energy and zero packing}
Set $Q_L=[-L/2,L/2)^2$, with $L>0$ and $L^2\in\N$.
For any compatible holonomy $\tau_L$ on $L\Z^2$ define
\[
 e_{\rm Ab}(L)=\inf_{u\in\LLL_{L\Z^2,\tau_L}}
       \int_{Q_L}\left(\tfrac12|u|^4-|u|^2\right).
\]
The choice of $\tau_L$ may depend on $L$ and is suppressed in the notation.
Amplitude optimization, or $\tfrac12|u|^4-|u|^2=\tfrac12W(u)-\tfrac12$,
gives $e_{\rm Ab}(L)/L^2=-[2\inf_{u\ne0}\beta_{Q_L}(u)]^{-1}$.

\begin{corollary}[Quantized squares]\label{cor:eab}
Assume \textup{(G)}. There is an absolute $C>0$ such that, for all
$L>0$ with $L^2\in\N$ and all compatible $\tau_L$,
\[
 0\le\frac{e_{\rm Ab}(L)}{L^2}+\frac1{2\ThetaTri}\le \frac{C}{L}.
\]
The right-hand side can be replaced by $C L^{-4}$ when $L^2=2pq$,
where $p,q$ are positive integers with $p^2-3q^2=1$. In particular
$E_{\rm Ab}:=\lim_{L\to\infty}e_{\rm Ab}(L)/L^2=-1/(2\ThetaTri)$.
\end{corollary}
\begin{proof}
The lower bound is Theorem~\ref{thm:torus-bound}. For the upper bound,
choose by \eqref{eq:translate-average} a triangular translate $u$ with
$\int_{Q_L}W(u)\le L^2d_\triangle$. Extend its restriction to $Q_L$
by the prescribed magnetic phases to a bounded measurable section
$w$, and put $p_L=\Pi_{Q_L}w$. In the ball about $z\in Q_L$ of radius
$s=\dist(z,\partial Q_L)$ one has $w=u$. Reproduction of the bounded
plane state $u$, the folded kernel of Proposition~\ref{prop:projector},
and $|w|,|u|\le M=\|u_\triangle\|_\infty$ give
\[
 |p_L(z)-u(z)|
 \le 2M\int_{|h|\ge s}e^{-\pi|h|^2/2}\,d^2h=4Me^{-\pi s^2/2}.
\]
Also $|p_L|\le2M$. On this bounded range $W$ is Lipschitz, and the
inner parallel squares at distance $s$ have perimeter $4(L-2s)$ for
$0<s<L/2$. Integration gives $\int_{Q_L}W(p_L)\le L^2d_\triangle+CL$.
The energy identity then proves the uniform bound.

For the subsequence, put $a=\ell$, so $a_1=(a,0)$ and
$2a_2-a_1=(0,\sqrt3\,a)$. The rectangle with sides $pa,q\sqrt3\,a$ has
area $2pq=L^2$. Its image under
$S_\xi=\operatorname{diag}(e^\xi,e^{-\xi})$, $e^\xi=L/(pa)$, is the
square of side $L$, so $L\Z^2\subset S_\xi A$. Take a one-flux state of
the unit-area lattice $S_\xi A$ and translate to the specified square
holonomy as in the proof of Theorem~\ref{thm:torus-bound}. By
\eqref{eq:one-flux-theta} and $(S_\xi A)^*=J(S_\xi A)$ its ratio on
the square is $\sum_{v\in A}e^{-\pi|S_\xi v|^2}$. This sum has bounded second derivative
in $\xi$ for $|\xi|\le1$, by summable Gaussian majorants. The first
derivative at zero vanishes because the sum of $v_1^2-v_2^2$ is zero
on every sixfold orbit. Thus the ratio is $\ThetaTri+O(\xi^2)$.
Since $e^{2\xi}=\sqrt3\,q/p$ and $p-\sqrt3\,q=(p+\sqrt3\,q)^{-1}$,
we have $|\xi|=O(q^{-2})=O(L^{-2})$. Amplitude optimization gives the
claimed energy estimate. The positive powers of $2+\sqrt3$ give
infinitely many such pairs $(p,q)$.
\end{proof}

The change $x=\sqrt{2\pi}\,z$ converts the magnetic field $2\pi$ to
field $1$ with vector potential $A_0(x)=(-x_2,x_1)/2$. In particular
if $v(x)=u(x/\sqrt{2\pi})$, its second and fourth moments normalized
by the corresponding area are unchanged, and a cell of area $N$
becomes a cell of area $2\pi N$. Thus \eqref{eq:dbidentity} gives
the same thermodynamic constant in the field-one convention
of \cite[equations (1.5)--(1.6) in the arXiv version]{kachmar}.
For $0<\mathfrak b<1$ put $K_L=(-L/2,L/2)^2$ and define
\[
 G_L(\mathfrak b)=L^{-2}\inf_{v\in H^1_0(K_L;\C)}
 \int_{K_L}\left(\mathfrak b|(\nabla-iA_0)v|^2-|v|^2+
                                      \tfrac12|v|^4\right)\,d^2x ,
\]
where $H^1_0(K_L;\C)$ is the closure of $C_c^\infty(K_L;\C)$ in
the Sobolev $H^1$ norm. For this physical application the additional
input from \cite[equations (1.7)--(1.9) in the arXiv version]{kachmar} is
\[
 g_{\rm bulk}(\mathfrak b):=\lim_{L\to\infty}G_L(\mathfrak b)
 \ \text{exists},\qquad
 \lim_{\mathfrak b\uparrow1}\frac{g_{\rm bulk}(\mathfrak b)}
                                   {(1-\mathfrak b)^2}=E_{\rm Ab}.
\]
Substitution of Corollary~\ref{cor:eab} then gives
\begin{equation}\label{eq:bulk-consequence}
 g_{\rm bulk}(\mathfrak b)
 =-\frac{(1-\mathfrak b)^2}{2\ThetaTri}
   +o((1-\mathfrak b)^2)\qquad(\mathfrak b\uparrow1).
\end{equation}

Hedenmalm's exponent-two planar discrepancy
\cite[Definition 7.1.1 and equation (7.1.2)]{hedenmalm} is
\[
 \rho_2(\C)=\liminf_{r\to\infty}\inf_{P\in\C[z]}
 \frac1{\pi r^2}\int_{|w|<r}
       \bigl(e^{-|w|^2}|P(w)|^2-1\bigr)^2\,d^2w.
\]
Set $R=r/\sqrt\pi$ and $Q(z)=P(\sqrt\pi z)$. Then
$d^2w/(\pi r^2)=d^2z/(\pi R^2)$ and
$e^{-|w|^2}|P(w)|^2=|u_Q(z)|^2$. The polynomial map $P\mapsto Q$
is bijective for every radius. The inner infimum is therefore $d_R^*$
by Theorem~\ref{thm:disk}, which gives $\rho_2(\C)=1-\ThetaTri^{-1}$.

\begin{remark}[Finite defects in a plane minimizer]\label{rem:finite-defects}
Let $F_\triangle$ be the entire factor of a one-flux triangular
state. Fix finitely many distinct zeros $p_1,\dots,p_s$ of
$F_\triangle$ and any $p_1',\dots,p_s'\in\C$. After cancellation,
\[
 F(z)=F_\triangle(z)\prod_{j=1}^s\frac{z-p'_j}{z-p_j}
\]
is entire. Outside a fixed disk containing these sites the rational
factor is $1+O(|z|^{-1})$. Because $|u_{F_\triangle}|$ is bounded,
the $j$th moments of $|u_F|$ and $|u_{F_\triangle}|$ on $B_R$ differ
by $O(R)$ for $j=2,4$, using
$\int_{1<|z|<R}|z|^{-1}\,d^2z=O(R)$ and boundedness on the fixed
interior disk. The corresponding means differ by $O(R^{-1})$, so
$\beta_{B_R}(u_F)\to\ThetaTri$ for every such finite perturbation.
\end{remark}

\subsubsection{The quartic coefficient and a rotating-gas comparison}

Fix a magnetic field $B_0>0$ and put $r_B=\sqrt{2\pi/B_0}$.
For $B_0L^2/(2\pi)\in\N$ set $L'=L/r_B$. Given any compatible
holonomy $\tau$ on $L'\Z^2$, define the field-$B_0$ space on $K_L$ by
\[
 \mathcal H_{B_0,L,\tau}
 =\{u:\C\to\C:\ y\mapsto u(r_By)\text{ belongs to }
                  \LLL_{L'\Z^2,\tau}\}.
\]
In particular $u(x)=e^{-B_0|x|^2/4}F(x)$ with $F$ entire.
For a fixed mean density $\rho>0$, write
\[
 e^{\rm LLL}_{B_0}(\rho)=\lim_{\substack{L\to\infty\\B_0L^2/(2\pi)\in\N}}
 \frac1{L^2}\inf_{\substack{u\in\mathcal H_{B_0,L,\tau}\\
                  \int_{K_L}|u|^2=\rho L^2}}\int_{K_L}|u|^4 .
\]
The limit exists uniformly in the choice of $\tau$ and satisfies
\begin{equation}\label{eq:quartic-density-coefficient}
 e^{\rm LLL}_{B_0}(\rho)=\rho^2\ThetaTri .
\end{equation}
Indeed $v(y)=\rho^{-1/2}u(r_By)$ has mean square one on $K_{L'}$,
and the rescaled energy equals
$\rho^2(L')^{-2}\int_{K_{L'}}|v|^4=\rho^2\beta_{K_{L'}}(v)$.
Amplitude scaling realizes every nonzero ray with this mean square, and
the square-cell limit follows from Corollary~\ref{cor:eab}.

Related thermodynamic coefficients arise in the rapidly rotating
trapped-gas problem studied by Nguyen--Rougerie
\cite{nguyenrougerie,nguyenrougerieerratum}. In that setting a spatial
envelope and a low-density limit enter in addition to the homogeneous
coefficient in \eqref{eq:quartic-density-coefficient}.

\subsection{Phase variations and zero matching on growing tori}\label{subsec:growing-cells}

\subsubsection{Phase variations on triangular supercells}\label{sec:phase}

Let $m\ge2$ be an integer, $N=m^2$, and $D_m=m(a_1,a_2)$, where the
two columns are the primitive generators of $A$ in Section~\ref{sec:conventions}.
Throughout this part, $\Lambda_m=D_m\Z^2=mA$ and $Q_m=D_m[0,1)^2$.
Write $\Z_n=\Z/n\Z$ for $n\ge1$. We use the reference boundary phases
$T_{ma_1}u=T_{ma_2}u=u$. For another pair of phases $\tau_1,\tau_2$,
choose $h\in\R^2$ with
$e^{2\pi i ma_j\wedge h}=\tau_j$, $j=1,2$. Such $h$ exists because
$h\mapsto(ma_1\wedge h,ma_2\wedge h)$ is an invertible real linear map.
Then $u\mapsto T_hu$ transports the fields and the basis below to the
prescribed space, preserving all cell norms and translating the zeros by $h$.

\paragraph{Magnetic translations and phase sequences}

Define the clock $Z=T_{-a_2/m}$, the shift $X=T_{a_1/m}$, and
$\zeta=e^{2\pi i/N}$. The Weyl law gives $ZX=\zeta XZ$ and $X^N=Z^N=I$
on the reference space. There is a cell-orthonormal basis
$(e_j)_{j\in\Z_N}$ with
\[
   Ze_j=\zeta^j e_j,\qquad Xe_j=e_{j+1}.
\]
Indeed, $X$ cycles all $N$ eigenvalues of $Z$, each of multiplicity
one by Proposition~\ref{prop:dimension}; take $Ze_0=e_0$ and $e_j=X^je_0$.
For $c=(c_j)_{j\in\Z_N}$, write $u_c=\sum_jc_je_j$, and impose
$\sum_j|c_j|^2=1$. For each $(p,s)\in\Z^2$, set
$k_{p,s}=D_m^{-T}(p,s)^T$. The identification of the two integer
indices with physical translations is
\[
  Jk_{p,s}=(p a_2-s a_1)/m,\qquad
  T_{Jk_{p,s}}=e^{i\vartheta_{p,s}} Z^{-p}X^{-s}
\]
for a real phase $\vartheta_{p,s}$ by \eqref{eq:torus-weyl-law}.
Consequently, if
\[
 A_c(p,s)=\sum_{j\in\Z_N}c_j\overline{c_{j-s}}\,e^{-2\pi i pj/N},
 \qquad q_{p,s}(c)=|\langle u_c,T_{Jk_{p,s}}u_c\rangle_{Q_m}|^2 ,
\]
then $q_{p,s}(c)=|A_c(p,s)|^2$. In fact
$\langle u_c,Z^{-p}X^{-s}u_c\rangle
=\sum_j\overline{c_j}c_{j+s}\zeta^{-pj}
=\zeta^{ps}A_c(p,s)$.

For a sequence $f:\Z_m\to\C$ with $|f_t|=1$ define $c(f)$ by
\[
 c(f)_{mt}=m^{-1/2}f_t\quad(t\in\Z_m),\qquad
 c(f)_j=0\quad(j\notin m\Z_N).
\]
The field $u_{c(1)}$ is a one-flux triangular state: it is fixed by
$X^m=T_{a_1}$ and $Z^m=T_{-a_2}$, and its restriction to a primitive
cell belongs to the one-dimensional space of Proposition~\ref{prop:dimension}.
For any sequence $g$ on $\Z_m$ we use
\[
 \widehat g(p)=\frac1m\sum_{t\in\Z_m}g_t e^{-2\pi i pt/m},\qquad
 g_t=\sum_{p\in\Z_m}\widehat g(p)e^{2\pi i pt/m},\qquad
 \|g\|_{2,m}^2=m^{-1}\sum_{t\in\Z_m}|g_t|^2.
\]
The amplitude $A_{c(f)}(p,s)$ vanishes unless $m\mid s$.
For $s=mr$, let $F_r(t)=f_t\overline{f_{t-r}}$. Then
$A_{c(f)}(p,mr)=\widehat F_r(p\bmod m)$ and $\sum_p|\widehat F_r(p)|^2=1$.
The inverse Gram matrix of $(a_1,a_2)$ gives
\[
 |k_{u,mr}|^2=b^{-1}\bigl[(u/m)^2-(u/m)r+r^2\bigr].
\]
In \eqref{eq:beta-overlap} group $u=p+mh$ for each $p\in\Z_m$
and $h\in\Z$. With $\kappa=\pi/b$ this yields
\begin{equation}\label{eq:phaseenergy}
 \begin{aligned}
 \beta_{Q_m}(u_{c(f)})&=\sum_{r\in\Z}\sum_{p\in\Z_m}
          W_r(p/m)|\widehat F_r(p)|^2,\\
 W_r(x)&=e^{-3\kappa r^2/4}\sum_{h\in\Z}e^{-\kappa(h+x-r/2)^2}.
 \end{aligned}
\end{equation}
The periodicity of $W_r$ makes the expression independent of the
representative of $p$. The choice $f_t=1$ gives $\sum_r W_r(0)=\ThetaTri$.

Put
\[
 h_t=f_t\overline{f_{t-1}},\qquad S(f)=m^{-1}\sum_{t\in\Z_m}|h_{t+1}-h_t|^2,
\]
\[
 P=\sqrt{\pi/\kappa},\quad q=e^{-\pi\sqrt3/2},\quad
 U_*=\sum_{n=2}^{\infty}n^2q^{n^2}.
\]
\begin{proposition}[Energy of a phase sequence]\label{prop:phase-comparison}
For every $m\ge2$ and every $f:\Z_m\to\C$ of unit modulus,
\[
 Pq^2 S(f)\le\delta(u_{c(f)})\le 2P(q+U_*)^2 S(f).
\]
In particular $\delta(u_{c(f)})=0$ precisely when
$f_t=\xi e^{2\pi i kt/m}$ for $|\xi|=1$ and $k\in\Z_m$.
\end{proposition}
\begin{proof}
Define $S_r=\|F_r(\cdot+1)-F_r\|_{2,m}^2$. Parseval and
$|F_r(t+1)-F_r(t)|=|h_{t+1}-h_{t+1-r}|$ give
\[
 S_r=2\sum_p(1-\cos(2\pi p/m))|\widehat F_r(p)|^2
 \le r^2 S(f),\qquad S_{-1}=S_1=S(f).
\]
The inequality follows by telescoping $|r|$ consecutive increments in
the sequence norm. Poisson summation in \eqref{eq:phaseenergy} gives
\[
 W_r(x)=Pq^{r^2}
 \left(1+2\sum_{n\ge1}q^{n^2}(-1)^{nr}\cos(2\pi nx)\right).
\]
Subtract $W_r(0)$ from the $r$th term of \eqref{eq:phaseenergy}. By
$1-\cos(nv)\le n^2(1-\cos v)$ its absolute contribution is at most
$Pq^{r^2}(q+U_*)S_r$. Summing this estimate gives the upper bound.
For $r=\pm1$ the term $n=1$ has positive sign in the difference;
each of these two indices contributes at least $Pq(q-U_*)S(f)$.
The absolute contribution of all $|r|\ge2$ is at most $2P(q+U_*)U_*S(f)$.
Now $q<1/10$, and $n^2\ge n+2$ for $n\ge2$ gives
$U_*\le q^3(1+q)/(1-q)^3<q/50$. Substitution proves the lower
bound. Finally $S(f)=0$ means $h_t$ is constant, and $\prod_t h_t=1$.
\end{proof}

For the chosen holonomy $\tau$ define the triangular comparison set by
\[
 \mathcal Z_\triangle=\bigl\{[w]:0\ne w\in\LLL_{mA,\tau},\
     \exists R\in SO(2),\ mA\subset RA,\ 
     T_a w\in\C w\ \text{for every }a\in RA\bigr\}.
\]
Each member is a one-flux state on the corresponding primitive lattice.
For a cell-unit state $u$ the projective distance to this set is
\[
 d_\triangle^{\rm ph}(u)=
 \inf_{\substack{[w]\in\mathcal Z_\triangle\\\|w\|_{L^2(Q_m)}=1}}
 \bigl(2-2|\langle u,w\rangle_{Q_m}|\bigr)^{1/2}.
\]

\begin{corollary}[Global stability on the phase family]\label{cor:phase-global}
Let $c_{\rm ph}(m)$ be the largest $\gamma$ such that
$\delta(u_{c(f)})\ge\gamma\,d_\triangle^{\rm ph}(u_{c(f)})^2$ for every
$f:\Z_m\to\C$ of unit modulus. Then
\[
 4Pq^2(1+m^{-1/2})\sin^4(\pi/m)
 \le c_{\rm ph}(m)\le 32P(q+U_*)^2\sin^4(\pi/m).
\]
Consequently $c_{\rm ph}(m)\asymp N^{-2}$ with absolute constants.
\end{corollary}
\begin{proof}
Let $p_j=|\widehat f(j)|^2$ and $\bar h=m^{-1}\sum_th_t$.
Parseval gives $\sum_jp_j=1$ and $\bar h=\sum_jp_je^{2\pi i j/m}$.
The multipliers $e^{2\pi ij/m}-1$ of the difference operator give
$S(f)\ge4\sin^2(\pi/m)(1-|\bar h|^2)$. Moreover
\[
 1-|\bar h|^2
 =\sum_{j,k}p_jp_k(1-\cos(2\pi(j-k)/m))
 \ge2\sin^2(\pi/m)\bigl(1-\textstyle\sum_jp_j^2\bigr).
\]
Write $p_*=\max_j p_j\ge1/m$. The character sequences correspond to
$Z^j u_{c(1)}$, so $d_\triangle^{\rm ph}(u_{c(f)})^2\le2(1-\sqrt{p_*})$.
Use $\sum_jp_j^2\le p_*$ and factor
$1-p_*=(1+\sqrt{p_*})(1-\sqrt{p_*})$ in the preceding bounds.
Proposition~\ref{prop:phase-comparison} gives the claimed lower bound.

For the upper bound take $g_t=\cos(2\pi t/m)$ and
$f_t=e^{iyg_t}$, $y\in\R$. The set $\mathcal Z_\triangle$ is finite.
Indeed $R^{-1}(ma_1)$ must belong to the finite intersection of $A$
with the circle of radius $m\ell$. For each such $R$, the commuting
translations by the two generators of $RA$ have only finitely many
joint eigenspaces in $\LLL_{mA,\tau}$, each one-dimensional by the
one-flux dimension formula. Thus $[u_{c(1)}]$ is the nearest
comparison for all sufficiently small $|y|$ at fixed $m$. Since
$\sum_tg_t=0$ and $\sigma_m^2=m^{-1}\sum_tg_t^2>0$,
\[
 \begin{aligned}
 d_\triangle^{\rm ph}(u_{c(f)})^2
 &=2-2\left|m^{-1}\sum_t e^{iyg_t}\right|
   =y^2\sigma_m^2+O_m(|y|^3),\\
 S(f)&=16 y^2\sin^4(\pi/m)\sigma_m^2+O_m(|y|^3).
 \end{aligned}
\]
The second line uses $g_{t+1}-2g_t+g_{t-1}=-4\sin^2(\pi/m)g_t$.
Apply the upper energy bound and let $y\to0$ for each $m$.
\end{proof}

\begin{proposition}[A global phase obstruction]\label{prop:obstruction}
For $m=2^k$, $k\to\infty$, there are cell-unit states $u_m$ in
any prescribed holonomies on $mA$ with
$0<\delta(u_m)=O(N^{-2})$ and $\liminf_{k\to\infty}d_\triangle^{\rm ph}(u_m)>0$.
\end{proposition}
\begin{proof}
For a real $C^2$ function $\phi$ of period one let $f_t=e^{i\phi(t/m)}$.
Twice applying the fundamental theorem of calculus gives
$|h_{t+1}-h_t|\le |\phi((t+1)/m)-2\phi(t/m)+\phi((t-1)/m)|
\le\|\phi''\|_\infty/m^2$. Hence
\begin{equation}\label{eq:phasebound}
 0\le\delta(u_{c(f)})\le 2P(q+U_*)^2\|\phi''\|_\infty^2/m^4.
\end{equation}
For any $[w]\in\mathcal Z_\triangle$, \eqref{eq:beta-overlap} and
the one-flux translations give overlap one on $(RA)^*$ and zero
off it: an element off this reciprocal lattice has nontrivial
commutator with some primitive translation. By \eqref{eq:qconstraints}
there are $N$ supported
labels in $\Z_N^2$ all have
$b|k_{p,s}|^2=(p^2-ps+s^2)/m^2\in\Z$.
The form $p^2-ps+s^2$ is even only when both $p,s$ are even.
Repeatedly dividing by four gives $m\mid p,s$ for $m=2^k$,
so the subgroup of support is exactly $m\Z_N^2$ (of order $N$).
Every triangular ray is therefore a simultaneous eigenline of $Z^m,X^m$.
These eigenlines have normalized coordinates
\[
 b_{a,b}(j)=
 \begin{cases}
 m^{-1/2}e^{2\pi i bt/m},& j=a+mt,\quad t\in\Z_m,\\
 0,&j\not\equiv a\bmod m,
 \end{cases}
 \qquad 0\le a,b<m .
\]
Conversely each is obtained by applying $X^a Z^b$ to $u_{c(1)}$.
Fix $0<y<\pi/4$ and set $\phi(x)=y\cos(2\pi x)$, $u_m=u_{c(f)}$.
Only the $a=0$ lines have nonzero overlap; their squared overlaps are
$|\widehat f(b)|^2$. Since $\operatorname{Re}\widehat f(0)\ge\cos y>1/\sqrt2$,
Parseval makes the maximum unique at $b=0$. Riemann summation gives
\[
 \lim_{k\to\infty}d_\triangle^{\rm ph}(u_m)^2=
 2-2\left|\int_0^1 e^{iy\cos(2\pi x)}\,dx\right|>0.
\]
The integrand is continuous, of modulus one, and nonconstant. For
large $k$ these states thus lie off the character lines and have
positive deficit by Proposition~\ref{prop:phase-comparison}.
\end{proof}

\paragraph{Matching zeros in a fixed window}

For a nonzero LLL field $u=e^{-\pi|z|^2/2}F$, write
$Z(u)=\{z\in\C:F(z)=0\}$, a multiset with holomorphic
multiplicities. Given $L>0$, $0<\varepsilon<\ell/10$ and a center $x$,
put $B_L(x)=\{z:|z-x|<L\}$. Call this window \emph{good} if there are
$t\in\C$ and finite submultisets $Z',Y'$ with
\[
 \begin{split}
 Z(u)\cap B_L(x)&\subset Z'\subset Z(u)\cap B_{L+\varepsilon}(x),\\
 (t+A)\cap B_L(x)&\subset Y'\subset(t+A)\cap B_{L+\varepsilon}(x)
 \end{split}
\]
and a bijection $\sigma:Z'\to Y'$ satisfying $|z-\sigma(z)|\le\varepsilon$
for every $z\in Z'$. The translation $t$ is chosen afresh for each
window. The complementary centers are called bad. This property is
$mA$-periodic in $x$, even for $L$ exceeding the diameter of $Q_m$,
because the sets in the definition are taken in the plane.
For a periodic event $E$ in the centers define
\[
 \mathbb P_{\rm lat}(E)=\frac1N\sum_{x\in A/mA}\mathbf1_E(x),
 \qquad
 \mathbb P_{\rm area}(E)=\frac1N\int_{Q_m}\mathbf1_E(x)\,d^2x .
\]
The good-center set is measurable. Indeed, restrict $x$ to $Q_m$
and $t$ to a primitive cell of $A$. Only finitely many zero lifts
and lattice indices can meet the buffered windows. For each of their
finitely many partial matchings, membership and distance constraints
are polynomial inequalities in the real coordinates of $x,t$.
Projection onto $x$ preserves semialgebraicity.
For a cell-unit $u=u_c$, the data along the clock axis and the resulting
scalar errors are
\begin{equation}\label{eq:window-overlap}
 \begin{split}
 q_{k,0}(c)&=\left|\sum_{j\in\Z_N}|c_j|^2e^{-2\pi i kj/N}\right|^2,\qquad
 B_m=\frac1m\sum_{k\in\Z_m}q_{mk,0}(c),\\
 E_m&=1-B_m+\frac1m\sum_{k\in\Z_N}q_{k,0}(c)-B_m .
 \end{split}
\end{equation}

\begin{theorem}[Local zero matching]\label{thm:phase-windows}
For every $L>0$ there is a $C_L<\infty$ such that for either of the two
probabilities, every $m\ge2$, every holonomy, and every cell-unit state $u$,
\[
  \mathbb P(\mathrm{bad})\le
   \min\left\{1,\,C_L\frac{\delta_+(u)+E_m}{\varepsilon^2}\right\},
   \qquad \delta_+(u)=\max\{\delta(u),0\}.
\]
In particular $E_m=0$ on the phase family. If $\delta(u)\ge0$ and
$E_m\le K\delta(u)$ with $K\ge0$, then
$\mathbb P(\mathrm{bad})\le C_L(1+K)\delta(u)/\varepsilon^2$.
\end{theorem}
\begin{proof}
Write $\|V\|_{2,\rm av}^2=N^{-1}\int_{Q_m}|V|^2$ and
$\langle V,W\rangle_{\rm av}=N^{-1}\int_{Q_m}\overline V W$.
First take $V=\sqrt N\,u_{c(f)}$, and $u_0=\sqrt N\,u_{c(1)}$.
Both have mean square one on $Q_m$. The field $u_0$ has the same
normalization on the primitive cell and satisfies $T_{a_i}u_0=u_0$,
$i=1,2$. Define, for $v\in\R$, $z\in\C$ and $n\in\Z$,
\[
 G(v,z)=(T_{-v a_2}u_0)(z),\qquad
 g_n(z)=\int_0^1G(v,z)e^{-2\pi i nv}\,dv .
\]
Since $T_{-a_2}u_0=u_0$ and collinear translations have zero wedge
product, $G$ has period one in $v$. For $\lambda=r a_1+s a_2\in A$
write $T_{-\lambda}u_0=\eta_\lambda u_0$ with $|\eta_\lambda|=1$,
and set $V_\lambda=\overline{\eta_\lambda}T_{-\lambda}V$. A character
$f_t=e^{2\pi i bt/m}$ gives $V=Z^b u_0=G(b/m,\cdot)$. The commutator
$(-\lambda)\wedge(-ba_2/m)=br/m$ therefore gives, for general $f$,
\[
 V_\lambda(z)=\sum_{b\in\Z_m}\widehat f(b)e^{2\pi i br/m}G(b/m,z)
              =\sum_{n\in\Z}g_n(z) f_{r+n}.
\]
The last identity follows by expanding $G$ in its Fourier series.
For $R>0$ and $B_R=B_R(0)$, four integrations by parts give
\[
 \sup_{B_R}|g_n|\le C(1+R)^4(1+|n|)^{-4}.
\]
Indeed decompose $z=z'+d$ with $d\in A$ and $z'$ in a bounded
primitive cell. The period law for $T_{-v a_2}u_0$ expresses
$G(v,z)$ as $G(v,z')$ times a phase whose $v$-dependent part is
$e^{2\pi i v(d\wedge a_2)}$ (up to a $v$-independent scalar).
Thus each of the first four $v$-derivatives costs at most a factor
$C(1+|d|)$, and derivatives at $z'$ are bounded by smoothness on
the compact primitive cell. In particular $\|V\|_\infty\le C$ by
using the expansion on one primitive cell at each $\lambda$.

Choose $v_r\in\R/\Z$ with $e^{2\pi i v_r}=h_r$. The local
one-flux reference is $V_\lambda^0(z)=f_rG(v_r,z)$. In the product
for $f_{r+n}/f_r$ replace its successive factors by $h_r$ (or their
conjugates for $n<0$). Telescoping and the difference estimate
$\|h_{\cdot+j}-h_\cdot\|_{2,m}\le |j|\sqrt{S(f)}$ bound the error by
$\| f_{\cdot+n}-f_\cdot h_\cdot^n\|_{2,m}\le(1+|n|)^2\sqrt{S(f)}$.
Since $\sum_n(1+|n|)^{-2}<\infty$, Minkowski's inequality yields
\begin{equation}\label{eq:phase-local-field}
 \left(\frac1N\sum_{\lambda\in A/mA}
       \sup_{z\in B_R}|V_\lambda(z)-V_\lambda^0(z)|^2\right)^{1/2}
 \le C(1+R)^4\sqrt{S(f)} .
\end{equation}
For any translated sampling grid $x+\lambda$, reduce $x$ modulo $A$.
The windows centered there lie in windows about $\lambda$ enlarged
by at most one primitive-cell diameter. This also gives area sampling
by integration in $x$, and it permits a common magnetic translation
when the holonomy or the occupied row of the coefficient vector changes.

For general $u_c$ set $p_j=|c_j|^2$ and
$P_b=\sum_{j\equiv b\bmod m}p_j$. Finite Parseval gives
\[
 B_m=\sum_{b\in\Z_m}P_b^2,\qquad
 \frac1m\sum_{k\in\Z_N}q_{k,0}(c)-B_m
      =m\sum_{j\in\Z_N}(p_j-P_{j\bmod m}/m)^2 .
\]
Both contributions to $E_m$ are nonnegative and vanish on $c(f)$.
If $E_m\ge1/2$, increasing $C_L$ gives the theorem from
$\varepsilon<\ell/10$. Otherwise take a row $b$ of largest mass
$P=P_b\ge B_m>1/2$. Define a cell-unit state $v$ on this row with
moduli $1/\sqrt m$ and the phases of $c_j$, arbitrary when $c_j=0$.
This row is the image of the zero row under $X^b$.
The bound
$(\sqrt{p_j}-\sqrt{P/m})^2\le(m/P)(p_j-P/m)^2$ on the row,
the squared change $(1-\sqrt P)^2\le1-P$ from flattening the common
amplitude to $1/\sqrt m$, and the off-row mass $1-P$ give
\[
 \|u_c-v\|_{L^2(Q_m)}^2\le4E_m+3(1-P)\le7E_m .
\]

Write $U=\sqrt N\,u_c$, $V=\sqrt N\,v$,
$d_0=\|U-V\|_{2,\rm av}$ and $\Psi(z)=(|z|^2-\ThetaTri)z$. We claim
\begin{equation}\label{eq:phase-projected-gradient}
 \|\Pi_{Q_m}\Psi(V)\|_{2,\rm av}\le C\sqrt{\delta(v)} .
\end{equation}
Indeed, for each one-flux reference $T=V_\lambda^0$,
the plane Fock kernel sends $\Psi(T)$ to zero. Folding onto the
primitive cell gives the projection on $\C T$ and
$\int_{Q_A}\overline{T}\Psi(T)=\ThetaTri-\ThetaTri=0$,
where $Q_A=(a_1,a_2)[0,1)^2$. In centered coordinates subtract this zero
projection from the Fock integral for $V_\lambda$. The map $\Psi$ is
Lipschitz on the common bounded range of those fields. For output in
$Q_A$, split the input plane into annuli $k\le|w|<k+1$, $k\ge0$.
Their areas are $O(1+k)$. The kernel has modulus at most
$e^{-\pi(k-\operatorname{diam}Q_A)_+^2/2}$ there, where
$x_+=\max\{x,0\}$. Equation~\eqref{eq:phase-local-field} and
Minkowski bound the root mean square of the output suprema over all
primitive cells by
$C\sqrt{S(f)}\sum_{k\ge0}(1+k)^5e^{-\pi(k-\operatorname{diam}Q_A)_+^2/2}$,
with $f$ the phases of the occupied row after translation.
This controls the desired $L^2$ norm, and
Proposition~\ref{prop:phase-comparison} proves \eqref{eq:phase-projected-gradient}.

Convexity of $|z|^4$, orthogonality of $\Pi_{Q_m}$, and the identity
$\operatorname{Re}\langle V,U-V\rangle_{\rm av}=-d_0^2/2$ imply
\[
 \delta(u_c)\ge\delta(v)-4C\sqrt{\delta(v)}\,d_0-2\ThetaTri d_0^2,
 \qquad \delta(v)\le2\delta_+(u_c)+C'd_0^2.
\]
For the field $Z_0=U-V$, the submean inequality for the holomorphic
factor in the magnetic gauge at $z$ gives
$|Z_0(z)|^2\le (e^\pi/\pi)\int_{B_1(z)}|Z_0|^2$. Thus the mean of
the squared supremum of $Z_0$ on a fixed buffered window is at most
$C_Ld_0^2$, by the bounded overlap of disks about $A$ for lattice
sampling and by Fubini for area sampling. In a common centered gauge,
the mean squared supremum of $U$ minus its chosen one-flux reference
on $B_{L+3\ell/10}$ is therefore at most
$C_L(\delta_+(u_c)+E_m)$ by \eqref{eq:phase-local-field}.

By simplicity of the primitive zero and compactness of $Q_A$ there is
$c_0>0$ such that every reference $T$ satisfies
$|T(z)|\ge c_0\varepsilon$ whenever
$\dist(z,Z(T))\ge\varepsilon$ and $0<\varepsilon<\ell/10$.
When the field error on the buffered window is smaller than this bound,
Rouch\'e's theorem applied to the entire factors pairs each reference
site within $\varepsilon$ of the window with exactly one zero in its
$\varepsilon$-disk. The disks are disjoint and there are no additional
zeros in the window. Retaining the pairs having at least one endpoint
in $B_L$ gives the required submultisets. The mean squared supremum
bound and Chebyshev's inequality prove the probability estimate.
\end{proof}

\subsubsection{Global zero matching on growing tori}\label{sec:two-grain}

Let $\Lambda$ have covolume $N$ and admit a primitive triangular lattice
$RA\supset\Lambda$, $R\in SO(2)$. For a nonzero magnetic-periodic
state $u$, let $Z_Q(u)=Z(u)/\Lambda$ be the multiset of its
$N$ zeros in $\mathbb T_\Lambda=\C/\Lambda$
(Proposition~\ref{prop:zero-count}). For $t\in\C$ put
$Y_{R,t}=(t+RA)/\Lambda$, and use the torus distance
$d_\Lambda([x],[y])=\min_{\lambda\in\Lambda}|x-y+\lambda|$.
For enumerations $Z_Q(u)=\{z_i\}_{i=1}^N$ and
$Y_{R,t}=\{y_i(R,t)\}_{i=1}^N$, define
\[
 d_2(Z_Q(u),\Lambda)^2=
 \inf_{\substack{R\in SO(2),\,\Lambda\subset RA\\t\in\C}}
 \min_{\sigma\in\mathfrak S_N}\frac1N\sum_{i=1}^N
 d_\Lambda(z_i,y_{\sigma(i)}(R,t))^2 ,
\]
where $\mathfrak S_N$ is the permutation group of $\{1,\ldots,N\}$.
Thus the comparison allows all translations of each compatible
orientation. The spatial distances are in the same units as $a_1,a_2$.
For $\xi\in\Lambda^*$ define $\chi_\xi([z])=e^{2\pi i\xi\cdot z}$ and
$M_\xi(Z)=N^{-1}\sum_{z\in Z}\chi_\xi(z)$, including multiplicities.
For any two $N$-point multisets and any matching $\sigma$,
\begin{equation}\label{eq:grain-character-test}
 |M_\xi(Z)-M_\xi(Y)|
 \le 2\pi|\xi|
   \left(\frac1N\sum_{i=1}^Nd_\Lambda(z_i,y_{\sigma(i)})^2\right)^{1/2}.
\end{equation}
This follows from the Lipschitz constant $2\pi|\xi|$ of $\chi_\xi$
on the torus and Cauchy--Schwarz. For $\xi\in(RA)^*$ the character
is constant on $Y_{R,t}$ with modulus one.

\paragraph{Two compatible orientations}

In complex coordinates $A=\ell\Z[\omega]$, where
$\omega=e^{2\pi i/3}$ and $\ell=|a_1|$. For integers $j\ge3$ set
\[
 \alpha_j=j+\omega,\qquad R_jz=\frac{\alpha_j}{\overline{\alpha_j}}z,
 \qquad \Gamma_j=\alpha_j A,\qquad
 \theta_j=\min_{k\in\Z}|2\arg\alpha_j-k\pi/3|.
\]
The angle $\theta_j$ is the distance between the two orientations
modulo the sixfold symmetry of the triangular lattice. We have
\begin{equation}\label{eq:two-grain-common-period}
 \Gamma_j\subset A,\qquad \Gamma_j=R_j(\overline{\alpha_j}A)\subset R_j A,
 \qquad \covol\Gamma_j=|\alpha_j|^2=j^2-j+1.
\end{equation}
For $j\ge4$, $0<2\arg\alpha_j<\pi/6$, so $\theta_j=2\arg\alpha_j$
and $|\alpha_j|\sin(\theta_j/2)=\sqrt3/2$. For $j=3$ the multiplier
of $R_3$ is $(11+5i\sqrt3)/14$, which is distinct from every sixth
root of unity. In particular
\begin{equation}\label{eq:two-grain-angle-gap}
   \theta_3>0,\qquad \inf_{j\ge3}|\alpha_j|\theta_j>0 .
\end{equation}
Let $m\ge2$ be even, and put
\[
 \Lambda_{j,m}=m\Gamma_j,\quad
 \gamma_i=\alpha_j a_i\ (i=1,2),\qquad L=m|\alpha_j|,\quad N=L^2,
\]
\[
 Q_{j,m}=\{s\gamma_1+t\gamma_2:0\le s,t<m\}.
\]
Write $\lambda_*=\min_{\xi\in A^*\setminus\{0\}}|\xi|=\ell$.

\begin{theorem}[No uniform global single-crystal modulus]\label{thm:two-grain-rms}
Assume \textup{(G)}. There are $C,m_0>0$ such that for every even $m\ge m_0$ and every
holonomy on $\Lambda_{3,m}$ there is a single LLL field $u_m$ with
\[
  0<\beta_{Q_{3,m}}(u_m)-\ThetaTri\le C/m,\qquad
  d_2(Z_Q(u_m),\Lambda_{3,m})\ge (8\pi\lambda_*)^{-1},\qquad N=7m^2.
\]
Consequently there is no function $\varpi:[0,\infty)\to[0,\infty)$
with $\lim_{t\downarrow0}\varpi(t)=0$ satisfying $d_2\le\varpi(\delta)$
on every compatible cell.
Proposition~\ref{prop:uniform-shear} below also proves this failure of a uniform modulus independently of \textup{(G)}.
The same is true for the largest matched displacement, since it
dominates the root mean square for every matching.
\end{theorem}

\begin{proposition}[Small-angle grains]\label{prop:small-angle}
There are $C,m_0>0$ independent of $j$ such that for every $j\ge4$,
every even $m\ge m_0$, and every holonomy on $\Lambda_{j,m}$ there is
a single LLL field with grains modeled on $A$ and $R_j A$ satisfying
\[
  |\beta_{Q_{j,m}}(u)-\ThetaTri|\le C\ell_{\rm wall}/N,\qquad
  d_2(Z_Q(u),\Lambda_{j,m})\ge(8\pi\lambda_*)^{-1},\qquad
  \ell_{\rm wall}=2\ell L .
\]
Here $\ell_{\rm wall}$ is the total length of the two interfaces on
the torus. The angles tend to zero as $j\to\infty$, with
$L\sin(\theta_j/2)=\sqrt3\,m/2$.
\end{proposition}

\begin{proof}[Proof of Theorem~\ref{thm:two-grain-rms} and Proposition~\ref{prop:small-angle}]
Use all $j\ge3$ simultaneously and abbreviate
$\Lambda=\Lambda_{j,m}$, $Q=Q_{j,m}$. Start from a one-flux field
$v_1$ on $A$ with mean squared modulus one. Rotation gives a field
$v_2$ on $R_j A$, with the same mean squared modulus, mean fourth
power $\ThetaTri$, and the same supremum $M=\sup_\C|v_1|$.
After a magnetic translation of $v_2$, both fields have the same
phases on $\Gamma_j$: on each $\gamma_i$ their ratio of phases can
be prescribed through $e^{2\pi i\gamma_i\wedge h}$, $i=1,2$.
The linear map determining $h$ is invertible by
$\gamma_1\wedge\gamma_2=|\alpha_j|^2>0$.

Let $P_1,P_2$ be the half-open halves of $Q$ given by
$s\in[0,m/2)$ and $s\in[m/2,m)$, respectively. On the periodic lift
let $W$ be the union of the lines $s\in(m/2)\Z$. Its image on the
torus consists of two segments of length $m|\gamma_2|=\ell L$ with
endpoints identified. Extend the field $w=v_g$ on $P_g$, $g=1,2$,
to the plane by the common holonomy. Define the single projected state
\begin{equation}\label{eq:two-grain-projection}
 u=\Pi_Qw,\qquad
 u(z)=\int_{\C}K(z,y)w(y)\,d^2 y .
\end{equation}
The folded projection in Proposition~\ref{prop:projector} applies
to this bounded measurable input, including its jump on the two
interfaces. Absolute convergence and $|K(z,y)|=e^{-\pi|z-y|^2/2}$
give
\begin{equation}\label{eq:two-grain-uniform-bound}
 \|w\|_\infty\le M,\qquad \|u\|_\infty\le2M.
\end{equation}
For $z$ in grain $g$ set $r=\dist(z,W)$. Since $w=v_g$ throughout
$B_r(z)$, reproducing $v_g$ gives
\begin{equation}\label{eq:two-grain-Gaussian-error}
 |u(z)-v_g(z)|\le2M\!\int_{|y-z|\ge r}e^{-\pi|y-z|^2/2}\,d^2 y
                 =4M e^{-\pi r^2/2}.
\end{equation}
The parallel lines in $W$ have spacing $L/(2\ell)$ (their separation
is the area of a half-cell divided by its edge length).
The coarea integral on either side of each of the two interface
curves is bounded by $\ell L\int_0^\infty e^{-\pi t^2/2}\,dt$. Hence
\begin{equation}\label{eq:two-grain-global-error}
 \int_Q |u-w|\le16M\ell L\int_0^\infty e^{-\pi t^2/2}\,dt .
\end{equation}
Each $P_g$ consists of $m^2/2$ complete $\Gamma_j$ cells, with second
and fourth moments $N/2$ and $N\ThetaTri/2$ for its one-flux field.
On $[0,2M]$, the functions $t^2,t^4$ are Lipschitz. Therefore
\begin{equation}\label{eq:two-grain-moments}
  \int_Q|u|^2=N+O(L),\qquad \int_Q|u|^4=N\ThetaTri+O(L),
\end{equation}
where the constants are independent of $j,m$. Thus $u\ne0$ for
sufficiently large $m$ uniformly in $j$, and
\begin{equation}\label{eq:two-grain-energy}
 |\beta_Q(u)-\ThetaTri|\le C/L=C'\ell_{\rm wall}/N.
\end{equation}
Translating $u$ magnetically realizes any prescribed pair of phases on
$\Lambda$ by the same two-generator argument. This simultaneously
translates both grains and leaves the optimized distance $d_2$ unchanged.

To locate the zeros, fix $0<\eta<\ell/10$. Let
$A_1=A$, $A_2=R_jA$, and let $D_g=(t_g+A_g)\cap P_g$, where
$t_g+A_g$ is the zero set of $v_g$. Half-open cells give $|D_g|=N/2$.
For each $x\in D_g$ the minimum of $|v_g|$ on $|z-x|=\eta$ is
a number $b_\eta>0$ independent of $x,j,m$: all these circles
are related to one circle about a fixed simple zero by
rotations and magnetic translations. Choose $w_\eta>\eta$ with
$4M e^{-\pi(w_\eta-\eta)^2/2}<b_\eta$.
For $\dist(x,\partial P_g)>w_\eta$, \eqref{eq:two-grain-Gaussian-error}
and Rouch\'e's theorem for the entire factors give exactly one zero
of $u$, counted with multiplicity, in $B_\eta(x)$.
For each grain the sites lost along its edges are bounded by the
area of their $(w_\eta+\ell/3)$-strip divided by $\pi(\ell/3)^2$,
using the disjoint disks of radius $\ell/3$ about the lattice sites.
Its perimeter is $O(L)$ uniformly in $j$. Thus the certified disks
are mutually disjoint on the torus and each grain supplies at least
\begin{equation}\label{eq:two-grain-core-count}
     N/2-C_\eta L
\end{equation}
matched zeros. The total zero count leaves at most $2C_\eta L$
other actual zeros.

Fix any compatible target $RA$ and a shortest vector $\xi$ of $(RA)^*$.
Shortest reciprocal directions form one angle class modulo $\pi/3$
for each triangular lattice. Since the classes for $A_1^*,A_2^*$
have distance $\theta_j$, one grain $g$ has angular distance at
least $\theta_j/2$ from the class of $\xi$. Write $V$ for a matrix
whose columns $v_a,v_b$ are shortest primitive generators of $A_g$.
All shortest reciprocal vectors have radius $\ell$, and the next
radius is $\sqrt3\,\ell$, as follows from the integral norm
$p^2+pq+q^2$ on $A$ and $A^*=JA$. The chord estimate on the
shortest shell and the radial gap off it yield
$\dist(\xi,A_g^*)\ge c_0\theta_j$ with an absolute $c_0>0$.
Rounding $V^T\xi$ to the nearest integer vector bounds this distance by
$\|V^{-T}\|\dist(V^T\xi,\Z^2)$. The inequality
$|e^{2\pi i t}-1|\ge4\dist(t,\Z)$ now gives
\begin{equation}\label{eq:two-grain-target-vectors}
 \max_{v\in\{v_a,v_b\}}|1-e^{2\pi i\xi\cdot v}|
 \ge\frac{4c_0}{\sqrt2\,\|V^{-T}\|}\theta_j .
\end{equation}
All such matrices $V$ may be taken as rotations of $(a_1,a_2)$.
Choose a maximizing $v$. The symmetric difference
$D_g\mathbin{\triangle}(D_g+v)$ lies within fixed-width edge strips
and has $O(L)$ sites by the same disk count. Thus
\[
 |1-e^{2\pi i\xi\cdot v}|\,
 \left|\sum_{x\in D_g}\chi_\xi(x)\right|\le C L,
 \qquad
 \frac1N\left|\sum_{x\in D_g}\chi_\xi(x)\right|
 \le \frac{C'}{L\theta_j}\le\frac{C''}{m}
\]
by \eqref{eq:two-grain-angle-gap}. The other grain contributes
at most $1/2$ in absolute value. Moving a certified zero by at most
$\eta$ changes its character value by at most $2\pi\ell\eta$;
the two unmatched lists together cost $O_\eta(L/N)$. Therefore
$|M_\xi(Z_Q(u))|\le 1/2+C''/m+2\pi\ell\eta+C_\eta'/L$.
First fix $\eta$ and then increase $m_0$ so that the right side
is at most $3/4$ uniformly in $j\ge3$. Since $|M_\xi(Y_{R,t})|=1$,
equation~\eqref{eq:grain-character-test} yields
\begin{equation}\label{eq:two-grain-RMS-lower}
        d_2(Z_Q(u),\Lambda)\ge (8\pi\lambda_*)^{-1}.
\end{equation}
This proves the small-angle assertion for $j\ge4$. At $j=3$ we
have $N=7m^2$. Theorem~\ref{thm:torus-bound} and
Corollary~\ref{cor:rig-equality} give strict positivity of the
deficit, since the last inequality excludes every equality zero set.
\end{proof}

\paragraph{Uniform shear on the same supercells}

\begin{proposition}[Uniform shear]\label{prop:uniform-shear}
For every integer $m\ge2$ and every holonomy on $\Lambda_{3,m}$,
there is a pure LLL state $u_m$ with
\[
  \beta_{Q_{3,m}}(u_m)-\ThetaTri=k m^{-2}+O(m^{-3}),\qquad
  d_2(Z_Q(u_m),\Lambda_{3,m})\ge(2\pi\lambda_*)^{-1},
\]
where $k>0$ and the implied constant are independent of the holonomy.
\end{proposition}
\begin{proof}
In the primitive coordinates $a_1=(\ell,0)$, $a_2=(\ell/2,1/\ell)$,
define $S_t(x,y)=(x+\ell^2ty,y)$ for $t\in\R$, and
$L_m=S_{1/m}A=\Z a_1+\Z(a_2+a_1/m)$. This is an area-one lattice
containing $mA$ since $ma_2=m(a_2+a_1/m)-a_1$. In particular
$\Lambda_{3,m}\subset L_m$. Take a one-flux field on $L_m$ and
translate it to the prescribed supercell holonomy. Its zeros are
$s+L_m$ for some $s\in\C$. Equation~\eqref{eq:one-flux-theta}
and $(S_tA)^*=J(S_tA)$ give $\beta_{Q_{3,m}}(u_m)=B(1/m)$ with
\[
 B(t)=\sum_{v\in A}e^{-\pi|S_t v|^2}.
\]
For $|t|\le1/2$ the least singular value of $S_t$ has a uniform
positive lower bound, so third-order differentiation is dominated
by summable Gaussian moments. Sixfold symmetry gives $B'(0)=0$.
Writing $v=(v_x,v_y)$, the means of $v_y^2,v_x^2v_y^2$ over each
sixfold orbit are $|v|^2/2,|v|^4/8$. Hence
\[
 k=\tfrac12 B''(0)=\frac{\pi\ell^4}{2}
 \sum_{v\in A\setminus\{0\}}|v|^2e^{-\pi|v|^2}
                           \left(\frac{\pi|v|^2}{2}-1\right)>0.
\]
The sign follows term by term from $|v|^2\ge\ell^2>2/\pi$.
Taylor's theorem now gives the expansion since $B(0)=\ThetaTri$.

For $m\ge2$ the squared length of $a_2+a_1/m$ divided by $\ell^2$
equals $1+1/m+1/m^2\notin\Z$, whereas the normalized squared
lengths of $RA$ are integers. Thus $L_m\ne RA$ for any rotation $R$.
For any compatible $RA$, some shortest vector $\xi$ of $(RA)^*$
lies outside $L_m^*$. Otherwise both vectors of a shortest-vector
basis lie in $L_m^*$ and covolume one forces equality.
Then $\xi\in\Lambda_{3,m}^*$ and $\chi_\xi$ is a nontrivial character
on the finite group $L_m/\Lambda_{3,m}$, so $M_\xi(Z_Q(u_m))=0$.
Apply \eqref{eq:grain-character-test} and $|M_\xi(Y_{R,t})|=1$
to every matching to obtain the bound.
\end{proof}

\section{Proofs of the main results}\label{sec:main-proofs}

We now assemble the formal versions of the results in Section~1.
The Gaussian comparison supplies the variational bound. The
rigidity, dispersion and localization results give the consequences
for torus states and the disk infimum.

\begin{theorem}[Sharp values on tori and disks]\label{thm:overview}
Under (G), every $0\ne u\in\LLL_{\Lambda,\tau}$ satisfies
$\beta_Q(u)\ge\ThetaTri$. For some absolute $c,C,R_0>0$ one has
\[
 cR^{-1}\le\ThetaTri-b_R^*\le CR^{-1}\qquad (R\ge R_0).
\]
At each radius one may take the infimum over polynomials of all degrees.
The thermodynamic energy satisfies $E_{\rm Ab}=-1/(2\ThetaTri)$.
The finite-square energy per unit area has error $O(L^{-1})$ at
every quantized side length $L$, and error $O(L^{-4})$ along the
subsequence $L^2=2pq$ with $p^2-3q^2=1$.
\end{theorem}
\begin{proof}
The torus bound is Theorem~\ref{thm:torus-bound}. In the disk
problem, Theorem~\ref{thm:disk} bounds the discrepancy infimum above
and below to perimeter order. The amplitude identity
\eqref{eq:dbidentity} transfers the bounds to $b_R^*$, and Taylor
approximation supplies the polynomial version. The square-cell
energy assertion follows from Corollary~\ref{cor:eab}.
\end{proof}
The minimizing sequences on different disks may use different entire
functions.

\begin{theorem}[Equality and fixed-cell stability]\label{thm:intro-rigidity}
Assume (G). Then $\delta(u)=0$ if and only if
$Z(u)=t+R_\theta A$ with all zeros simple, for some $t\in\C$ and
$\theta\in\R$ such that $\Lambda\subset R_\theta A$.
On each compatible cell the equality set is finite and nonempty.
There are $C_\Lambda,\varepsilon_\Lambda>0$, independent of
$\tau$, such that for all unit $u$
\[
 d([u],\mathcal Z_{\Lambda,\tau})\le C_\Lambda\sqrt{\delta(u)} .
\]
If $\delta(u)\le\varepsilon_\Lambda$, one can choose an equality
state $v$ and number the $N$ points of $Z_Q(u)$ and $Z_Q(v)$ as
$z_j$ and $w_j$ so that
$\max_{1\le j\le N}d_\Lambda(z_j,w_j)\le C_\Lambda\sqrt{\delta(u)}$.
\end{theorem}
\begin{proof}
The two nonnegative integrals in \eqref{eq:two-slacks}, together
with the quantitative remainder \eqref{eq:lower}, give the
integer-shell condition \eqref{eq:rig-integer-support} at equality.
Theorem~\ref{thm:rig-integer-shell} and
Corollary~\ref{cor:rig-equality} give the classification, including
attainment for every compatible holonomy.
Theorem~\ref{thm:rig-fixed-stability} gives the projective and
zero-matching estimates on the fixed cell.
\end{proof}

\begin{theorem}[The sharp local stability scale]\label{thm:intro-dispersion}
Let $v$ be a triangular unit state on a compatible cell of flux
$N\ge2$. Within its fixed holonomy, the least quadratic coefficient
for perturbations of $[v]$ is
\[
 \inf_{\substack{w\in\LLL_{\Lambda,\tau},\ \langle v,w\rangle_Q=0\\\|w\|_{L^2(Q)}=1}}
 \lim_{t\to0}\frac{\beta_Q(v+tw)-\ThetaTri}{t^2}
 =(\kappa_\triangle+O(\rho_\Lambda^2))\rho_\Lambda^4,\qquad
 \kappa_\triangle=\pi^4\sum_{a\in A}|a|^4 g_1(a)-\pi^2\ThetaTri .
\]
Here $t\in\R$ and the error is uniform as $\rho_\Lambda\to0$.
For cells admitting a basis $D$ with bounded
$\|D\|_{\rm op}\|D^{-1}\|_{\rm op}$, this coefficient has order
$N^{-2}$, with constants depending on that bound. For the one-row
cell $\Lambda=\Z N a_1+\Z a_2$ it has order $N^{-4}$, where $a_1,a_2$
are shortest primitive generators of $A$ meeting at angle $\pi/3$.
The operator norm here is induced by the Euclidean norm.
\end{theorem}
\begin{proof}
The quadratic coefficient is the least eigenvalue of one half
of the real projective Hessian. Theorem~\ref{thm:cell-dispersion}
computes this eigenvalue and its uniform fourth-order expansion.
The same theorem gives the two stated reciprocal-length regimes.
\end{proof}

Theorem~\ref{thm:cell-dispersion} computes the full projective Hessian
spectrum. Corollary~\ref{cor:cell-zero-response} gives the corresponding
local zero-displacement coefficient. Under (G),
Theorem~\ref{thm:cell-global-explicit} gives an explicit coefficient
valid at all distances on a fixed compatible cell.

\begin{theorem}[Uniform radial stability]\label{thm:intro-radial}
Assume (G) and (I). Let $\mu,\widehat\mu$ be positive tempered
measures with $\mu(\{0\})=\widehat\mu(\{0\})=1$, and set
$\delta=\int_{\R^2}g_1\,d\mu-\ThetaTri$. Then $\delta\ge0$, and
for each real $\varphi\in C_c^\infty([0,\infty))$ there is a
constant $C_\varphi$ independent of $\mu$ with
\[
 \left|\int_{\R^2}\varphi(s(x))\,d\mu(x)
              -\sum_{a\in A}\varphi(s(a))\right|\le C_\varphi\delta .
\]
For each $S>0$ there is a constant $C_S$ independent of $\mu$ with
\begin{equation}\label{eq:intro-shell}
 \int_{0<s(x)\le S}\dist(s(x),\Eset)^2\,d\mu(x)\le C_S\delta .
\end{equation}
The assertions apply to $\mu_u$ for every unit torus state $u$.
\end{theorem}
\begin{proof}
The positivity and the two unit origin masses give $\delta\ge0$
by the Gaussian comparison. Proposition~\ref{prop:radial-test}
gives the test estimate, and Theorem~\ref{thm:linear-shell}
uses a test vanishing on the genuine triangular shells to obtain
\eqref{eq:intro-shell}. Proposition~\ref{prop:selfdual} verifies the
measure hypotheses for $\mu_u$.
\end{proof}

The preceding estimate concerns the magnetic translation overlaps of
the field. Sections~\ref{sec:phase} and~\ref{sec:two-grain} examine
what the energy excess says about the field and its zeros on growing
cells. A slowly varying phase gives states with deficit $O(N^{-2})$
whose projective distance from every triangular ray stays positive.
A uniformly sheared one-flux lattice gives a positive root-mean-square
zero-matching distance at deficit of order $N^{-1}$. The two-grain
construction gives the same global obstruction with distinct
orientations, including commensurate pairs whose angle tends to zero.

A local result survives these obstructions. On the homothetic cell
$mA$, Theorem~\ref{thm:phase-windows} bounds the proportion of bad
fixed-radius windows at tolerance $\varepsilon$ by
$C_L(\delta_++E_m)/\varepsilon^2$, where $L$ is the window radius,
$\delta_+=\max(\delta,0)$, and $E_m$ is a quantity computed from
overlaps on one clock axis. Here a good window admits a matching
to a translated triangular lattice, with an $\varepsilon$ buffer
at the window boundary. The term $E_m$ vanishes for the equal-modulus
one-row family. This supplies local zero control on that family
by the energy deficit alone.

\section{Finite-size effects and vortex order}\label{sec:scope}

Two effects contribute to measurements on a finite sample. A boundary
can change the minimizing field, and the observation window can change
the measured moments even when the field is held fixed. We quantify
both effects on a disk, then examine how the period cell, the
interaction and a straight optical wall select or deform the crystal.

\subsection{Relaxation at a disk boundary and circular observation windows}

Let $Q_A$ be a primitive cell of $A$, and let $v$ be a one-flux
triangular field with $\int_{Q_A}|v|^2=1$. Set
$u=v/\sqrt{\ThetaTri}$, $g=(|u|^2-1)u$, and let $P$ be the plane
projection in Proposition~\ref{prop:projector}. The mean squared norm
of the boundary variation used in Theorem~\ref{thm:disk} is
\[
 E_R=\int_{Q_A}\|P(\mathbf1_{B_R}T_ag)\|_{L^2(\C)}^2\,d^2a .
\]

\begin{proposition}[Size of the disk boundary variation]\label{prop:disk-response}
For $k=(k_1,k_2)\in A^*$ write $k_{\C}=k_1+ik_2$. For $n\ge1$ set
\[
 \alpha_n=\frac{(i\sqrt\pi)^n}{\ThetaTri^{3/2}\sqrt{n!}}
             \sum_{k\in A^*}k_{\C}^{\,n}e^{-\pi|k|^2},
 \qquad
 S=\sum_{n\ge1}\frac{\binom{2n}{n}}{4^n(2n-1)}|\alpha_n|^2 .
\]
For every $R>0$,
\[
 |E_R-RS|\le\frac{\|g\|_{L^2(Q_A)}^2}{\sqrt2\,\pi R},
 \qquad 0.001024389074\le S\le0.001024389075 .
\]
The unrestricted disk infimum satisfies
\[
 \liminf_{R\to\infty}R(\ThetaTri-b_R^*)\ge0.000254381473 .
\]
These estimates use only the one-flux field and the LLL projection.
The existence and value of the limit for the unrestricted infimum
remain open.
\end{proposition}

\begin{proof}
The cell projection of $g$ vanishes since its range is $\C v$ and
$\int_{Q_A}\bar v g=0$ by \eqref{eq:one-flux-theta}. Folding the kernel
in \eqref{eq:kernel} gives $Pg=0$ on the plane. Define
$U(h)f(z)=e^{i\pi\operatorname{Im}(z\bar h)}f(z+h)$, a unitary
operator on the fixed magnetic cell, and
$c(h)=e^{-\pi|h|^2/2}\operatorname{Re}\langle g,U(h)g\rangle_{Q_A}$,
where the inner product conjugates the first argument.
Writing the squared projection norm as an inner product against $P$
and averaging its kernel in $a$ yields
\[
 E_R=\int_{\C}c(h)|B_R\cap(B_R-h)|\,d^2h,\qquad \int_{\C}c(h)\,d^2h=0 .
\]
Indeed, for kernel arguments $z,z+h$, translation by $a$ leaves
the cell-periodic product $\overline{g(z-a)}\,U(h)g(z-a)$.
The second identity follows from $Pg=0$. The covariogram has radial
derivative $-\sqrt{(4R^2-r^2)_+}$, where $x_+=\max(x,0)$.
Integration gives $0\le |B_R\cap(B_R-h)|-\pi R^2+2Rr\le r^3/(6R)$
for $r=|h|$. As $|c(h)|\le e^{-\pi r^2/2}\|g\|_{L^2(Q_A)}^2$,
the claimed error follows with $S=-2\int_{\C}|h|c(h)\,d^2h$.

To evaluate this moment, let
$D=\partial_{\bar z}+\pi z/2$, $D^*=-\partial_z+\pi\bar z/2$,
and $v_n=(\pi^n n!)^{-1/2}(D^*)^n v$ for $n\ge0$.
Cell integration by parts, $Dv=0$ and $[D,D^*]=\pi$ give
orthonormality. Write $\rho_k=\int_{Q_A}|v(z)|^2e^{-2\pi i k\cdot z}\,d^2z$.
The one-flux form factor gives $|\rho_k|=e^{-\pi|k|^2/2}$. The
$v_n$ coefficient of $e^{2\pi i k\cdot z}v$ is
$(i\sqrt\pi k_{\C})^n\overline{\rho_k}/\sqrt{n!}$ by integration by parts.
The squared moduli sum to one. Expanding $|v|^2$ in Fourier series
therefore gives $g=\sum_{n\ge1}\alpha_n v_n$. Sixfold symmetry kills
all terms with $6\nmid n$.

Taylor expansion of the entire factor of $v$ gives
$U(h)v=e^{-\pi|h|^2/2}\sum_{j\ge0}(-\sqrt\pi h)^jv_j/\sqrt{j!}$.
Using $U(h)D^*=(D^*+\pi\bar h)U(h)$, angular averaging eliminates
off-diagonal entries, and the $n$th diagonal entry is
$e^{-\pi|h|^2/2}L_n(\pi|h|^2)$, where
$L_n(x)=\sum_{j=0}^n\binom nj(-x)^j/j!$. Unitarity bounds each
diagonal entry by one, so the moment can be integrated term by term.
The substitution $x=\pi |h|^2$ and integration of the finite
polynomial give
\[
 -\frac2{\sqrt\pi}\int_0^\infty x^{1/2}e^{-x}L_n(x)\,dx
 =\frac{\binom{2n}{n}}{4^n(2n-1)}\qquad(n\ge1).
\]

For the variational bound put $\Theta_s=\sum_{k\in A^*}e^{-\pi s|k|^2}$,
$M^2=(\Theta_{1/2}-3e^{-\pi\ell^2/2})/\ThetaTri$, and
$G=\max\{2/(3\sqrt3),M(M^2-1)\}$. The three pairs of shortest
frequencies have phases of the form $x,y,x-y+\pi$ by the magnetic
translation product law for generators of determinant one. Their
contribution to $|v|^2$ is at most $3e^{-\pi\ell^2/2}$ since
$\cos x+\cos y-\cos(x-y)\le3/2$. Bounding the other frequencies
absolutely gives $\|u\|_\infty\le M$ and $\|g\|_\infty\le G$.
For $V=P(\mathbf1_{B_R}T_ag)$ one has $\|V\|_\infty\le2G$.
Expanding $W(T_au-tV)$ as in Theorem~\ref{thm:disk}, the mean
integrated gain over the disk is at least $F(t)E_R$ for $t\ge0$ with
\[
 F(t)=4t-(6M^2-2)t^2-8MGt^3-4G^2t^4 .
\]
Indeed the linear term integrates to $-4t\|V\|_2^2$ and the
quadratic and higher terms are bounded using
$|\operatorname{Re}(\overline{T_au}V)|\le M|V|$.
Equations~\eqref{eq:translate-average} and \eqref{eq:dbidentity}
give $b_R^*\le\ThetaTri/(1+\ThetaTri F(t)E_R/(\pi R^2))$
whenever $F(t)>0$. Taking the limit inferior yields
$\liminf_{R\to\infty}R(\ThetaTri-b_R^*)\ge\ThetaTri^2F(t)S/\pi$.

Here are reproducible bounds for the numerical constants. Take
$t=270959766755/10^{12}$ and write lattice points, up to rotation, as
$\ell(p+q e^{i\pi/3})$. Retain
$j=\max(|p|,|q|,|p+q|)\le14$ and $n=6,12,\ldots,120$.
For $x=\pi|k|^2$,
$x^{n/2}e^{-x}/\sqrt{n!}\le(3/4)^{n/2}e^{-x/3}$ by maximizing
$x^{n/2}e^{-2x/3}$. The $j$th shell has $6j$ sites and
$|k|\ge\sqrt3\,\ell j/2$, so $e^{-x/3}\le2^{-j^2}$ and
$\Theta_{1/3}\le13$. The omitted shells contribute less than
$10^{-60}$ to each normalized coefficient and each theta sum used
above. The levels $n>120$ contribute at most $676(3/4)^{121}$ to $S$.
Interval evaluation on the grid $2^{-1024}\Z$ gives
\begin{align*}
 0.580173042549 &\le F(t)\le0.580173042550,\\
 0.000254381473 &\le\ThetaTri^2F(t)S/\pi\le0.000254381474 .
\end{align*}
The $n=6$ summand alone lies in $[0.001021240552,0.001021240553]$,
accounting for more than $99.6\%$ of $S$. These enclosures follow by
using $e^{i\pi/3}=\eta$,
$\eta^2=\eta-1$ to evaluate the integer powers exactly and weighting by
$\xi^{p^2+pq+q^2}$, $\xi=e^{-2\pi/\sqrt3}$. Round each arithmetic endpoint
outwards. For $\pi$ use $16\arctan(1/5)-4\arctan(1/239)$ with 256
terms and the first omitted term as error. Enclose each square root
by its two bounding grid points. For $\xi$, use the degree-200 Taylor
polynomial at $-\pi/(4\sqrt3)$ with one grid unit of error, then take
the eighth power.
\end{proof}

The other side of the disk estimate has an explicit, coarser constant
under \textup{(G)}. For the $\sigma$ chosen in the proof of
Theorem~\ref{thm:disk}, averaging \eqref{eq:disk-master} over translations
of its exterior triangular field replaces the exterior discrepancy by
$(|Q|-\pi R^2)d_\triangle$. The integrated cutoff weight is at most
$2\pi\int_0^\infty r e^{-\sigma|r-R|}\,dr
=2\pi(2R/\sigma+e^{-\sigma R}/\sigma^2)$. Thus \eqref{eq:dbidentity}
gives, for $R\ge1$,
\[
 R(\ThetaTri-b_R^*)\le\ThetaTri^2
       \left(\frac{36}{\sigma}+\frac{18e^{-\sigma R}}{\sigma^2 R}\right).
\]

\paragraph{The coefficient for a fixed trial direction.}
Write $u_a=T_a u$, $g_a=T_a g$ and $V_{a,R}=P(\mathbf1_{B_R}g_a)$.
For $\nu=(\cos\theta,\sin\theta)$ put
$H_\nu=\{w:w\cdot\nu<0\}$ and $V_{a,\nu}=P(\mathbf1_{H_\nu}g_a)$.
For real $t$ define
\[
 \mathcal D(t)=\int_0^{2\pi}\!\int_{Q_A}\!\int_{-\infty}^0
 \big[W(u_a(s\nu))-W(u_a(s\nu)-tV_{a,\nu}(s\nu))\big]
 \,ds\,d^2a\,d\theta .
\]
For every fixed $t$ the mean discrepancy gain of the trial family satisfies
\[
 \lim_{R\to\infty}\frac1R\int_{Q_A}\!\int_{B_R}
 [W(u_a)-W(u_a-tV_{a,R})]\,d^2z\,d^2a=\mathcal D(t).
\]
Indeed, set $z=(R+s)\nu$. Magnetic translation to the boundary point
replaces $B_R$ by $B_R-R\nu$ and shifts $a$ modulo $A$ in the cell
average. The translated indicator tends to $\mathbf1_{H_\nu}$ off
the boundary line. For $-R\le s<0$, $Pg_a=0$ lets us integrate the
kernel over the disk exterior, at distance at least $|s|$.
For $s\ge0$ the source disk itself is at that distance. Thus
$|V_{a,R}((R+s)\nu)|\le2\|g\|_\infty e^{-\pi s^2/2}$ throughout.
Kernel convergence and this majorant give dominated convergence for
each coefficient, since the area element divided by $R$ is
$(1+s/R)\,ds\,d\theta$ and the discrepancy gain is integrated only for
$s<0$. In particular the unnormalized angular measure corresponds to
division by radius. The linear coefficient at finite $R$ is $4E_R/R$
by orthogonality of $P$, so $\mathcal D'(0)=4S>0$. The leading
coefficient is minus the integral of $|V_{a,\nu}(s\nu)|^4$ over the
same domain and is strictly negative since the linear coefficient is
nonzero. Hence the quartic has a positive maximum. Taking its maximizing
$t$ and using \eqref{eq:translate-average} and \eqref{eq:dbidentity} gives
\[
 \liminf_{R\to\infty}R(\ThetaTri-b_R^*)\ge
 \frac{\ThetaTri^2}{\pi}\max_{t\in\R}\mathcal D(t).
\]

\paragraph{A circular window on a fixed crystal.}
One can also move the observation window while keeping the
triangular field $v$ fixed. Let $h_j=|v|^j$ for $j=2,4$, with
$\widehat h_j(k)=\int_{Q_A}h_j(z)e^{-2\pi i k\cdot z}\,d^2z$.
Put $H_k=\widehat h_4(k)-2\ThetaTri\widehat h_2(k)$. Uniformly in
the center $a$, as $R\to\infty$,
\begin{align*}
 \beta_{B_R(a)}(v)-\ThetaTri
 &=\frac1{\pi^2R^{3/2}}\sum_{k\in A^*\setminus\{0\}}
   \frac{H_k e^{2\pi i k\cdot a}}{|k|^{3/2}}
     \cos(2\pi R|k|-3\pi/4)+O(R^{-5/2}),\\
 \int_{Q_A}\beta_{B_R(a)}(v)\,d^2a&=\ThetaTri+O(R^{-3}).
\end{align*}
Indeed, normalized disk averaging multiplies each nonzero Fourier
mode by $2J_1(s)/s$, where $s=2\pi R|k|$ and $J_1$ is the Bessel
function of the first kind of order one. Its expansion
$J_1(s)=\sqrt{2/(\pi s)}\cos(s-3\pi/4)+O(s^{-3/2})$ can be summed
against the rapidly decreasing coefficients. Both moment errors are
$O(R^{-3/2})$. Their linear terms in the ratio integrate to zero in
$a$, leaving a quadratic error of order $R^{-3}$. Translation changes
the boundary phases and rotation preserves the disk, so both estimates
are uniform in the one-flux holonomy and orientation.

\subsection{Triangular orientations and square supercells}

On a compatible cell the shape and the flux determine how many
orientations can occur at equality. After a rotation take
$\Lambda\subset A=\ell\OO$, with $\OO=\Z[e^{2\pi i/3}]$. Let $d\OO$
be the ideal generated by $\ell^{-1}\Lambda$, and put $n=d\bar d$.
For a rational prime $p$, write $v_p(n)$ for its exponent in $n$.

\begin{proposition}\label{prop:orientation-count}
The number of triangular orientations modulo rotations by $\pi/3$ is
\[
 H(\Lambda)=\prod_{\substack{p\mid n\\p\equiv1\ ({\rm mod}\,3)}}(v_p(n)+1).
\]
There are exactly $N H(\Lambda)$ triangular rays for each fixed
holonomy. Under \textup{(G)} these exhaust the minimizers. In particular
the two flux-$49$ cells $7A$ and $\Z(49a_1)+\Z a_2$ admit respectively
$147$ and $49$ triangular rays.
\end{proposition}
\begin{proof}
For $|\eta|=1$, the condition $\Lambda\subset\eta A$ is equivalent to
$\bar\eta d\in\OO$. The possible lattices thus correspond to elements
of norm $n$ modulo the six units. The Eisenstein integers are Euclidean
for the norm. The prime $3$ ramifies, primes $p\equiv2\bmod3$ are inert,
and primes $p\equiv1\bmod3$ split into conjugate factors. For $p\ne3$
this follows by factoring $X^2+X+1$ over $\mathbb F_p$.
Only a split prime gives a choice, with $v_p(n)+1$ possible
distributions of its exponent. This is the norm count underlying
similar-sublattice enumeration~\cite{bsz}. On each such lattice $L$,
translating a primitive state realizes the required $\Lambda$ phases.
All extensions of these phases to $L$ differ by characters of
$L/\Lambda$, a group of order $N$. Each extension gives one ray by
Proposition~\ref{prop:dimension}, and distinct extensions have different
translation eigenvalues. The period group of its zero set recovers
$L$. Corollary~\ref{cor:rig-equality} gives exhaustion under (G).
In the examples the generated ideals are $7\OO$ and $\OO$.
\end{proof}

A square supercell exhibits a different arithmetic effect. For
$\Lambda=\sqrt N\,\Z^2$ let $b_\square^{\rm Br}(N)$ denote the minimum
of $\Theta(L)=\sum_{a\in L}g_1(a)$ over covolume-one lattices
$L\supset\Lambda$. This is the minimum among one-flux Bravais states since
$L^*=JL$ and any supercell holonomy can be imposed by translation.
Only finitely many lattices occur, since $\Lambda\subset L\subset
N^{-1}\Lambda$.
\begin{proposition}\label{prop:commensurate-square}
Within this class,
\[
 \liminf_{N\to\infty}N^2\bigl(b_\square^{\rm Br}(N)-\ThetaTri\bigr)
   =\frac{\kappa_\triangle}{12\pi^2},\qquad
 \limsup_{N\to\infty}N^2\bigl(b_\square^{\rm Br}(N)-\ThetaTri\bigr)=+\infty .
\]
\end{proposition}
\begin{proof}
For $L=SA$ use a determinant-one map minimizing $t=\log\|S\|_{\rm op}$.
Such a map exists since bounded images of a basis lie in a finite
subset of $L$. Its singular values are $e^{\pm t}$. Uniformly in
the strain axes,
\[
 \Theta(L)-\ThetaTri=(\kappa_\triangle/\pi^2)t^2+O(t^3).
\]
Indeed write $S=R\exp(tH)$ with $H$ symmetric traceless and $H^2=I$.
Over each sixfold orbit the averages of $a^THa$ and $(a^THa)^2$
are $0$ and $|a|^4/2$. Expansion of the Gaussian gives the displayed
coefficient by the moment identity in the proof of
Theorem~\ref{thm:cell-dispersion}. Gaussian decay bounds the third
derivatives uniformly. Along any sequence with vanishing excess,
$t\to0$. Indeed, bounded theta sums bound the shortest lattice length below
by summing over its multiples. Reduced bases are then compact up to
rotation, and every limiting lattice is triangular by
Montgomery's strict minimum~\cite{montgomery}.

Write the preimages of the two square generators as $\ell z,\ell w$
with $z,w\in\OO$. Set $T=|z|^2+|w|^2$ and
$D=(|z|^2-|w|^2)^2+(2\operatorname{Re}(\bar zw))^2$.
The determinant gives $2\operatorname{Im}(\bar zw)=\sqrt3N$, so
$D=T^2-3N^2$ is an integer, and it is positive since $\sqrt3$ is
irrational. The Gram matrix of the preimages
has eigenvalue gap both $\ell^2\sqrt D$ and $2N\sinh(2t)$.
Consequently $\liminf Nt\ge\ell^2/4$ along any sequence with
$t\to0$. Conversely take $z=p,w=i\sqrt3 q$ and $N=2pq$, where
$p+q\sqrt3=(2+\sqrt3)^j$, $j\ge1$. The area-preserving map taking
$\ell z,\ell w$ to the square basis has $D=1$ and attains this
asymptotic strain. The quadratic expansion and $\ell^4=4/3$
give the liminf. By density of the irrational rotation
$N\mapsto\sqrt3 N\bmod1$, infinitely many $N$ have fractional part
$\{\sqrt3N\}\in[1/4,1/2]$. For these $N$, $T\ge\lceil\sqrt3N\rceil$
gives $D\ge\sqrt3N$, so the same gap formula yields $t\ge cN^{-1/2}$.
The expansion near $t=0$ and compactness away from zero give excess
at least $c'/N$ on this subsequence.
\end{proof}
For general LLL states on a square torus these Bravais states supply
competitors. The arithmetic lower bound concerns the Bravais class.

\subsection{The optimal coefficient on the phase family}

On $mA$ the equal-modulus states $u_{c(f)}$ of Section~\ref{sec:phase}
admit a sharp global estimate. We use the cell-unit normalization and
the distance $d=d_\triangle^{\rm ph}(u_{c(f)})$ to all compatible
triangular rays, at the prescribed holonomy. Write $\delta(f)=\delta(u_{c(f)})$.

\begin{proposition}\label{prop:sharp-phase-coefficient}
For every integer $m\ge10^6$ and every holonomy, the best coefficient
of Corollary~\ref{cor:phase-global} is
\[
 c_{\rm ph}(m)= L_-(a_2/m)
       =\kappa_\triangle\ell^4m^{-4}+O(m^{-6}).
\]
It is approached by infinitesimal sinusoidal variations of a character.
The inequality $\delta(f)>c_{\rm ph}(m)d^2$ is strict for $d>0$.
\end{proposition}
\begin{proof}
Transport first to the reference holonomy as in Section~\ref{sec:phase}
and use $P,q,U_*$ from Proposition~\ref{prop:phase-comparison}. For
$n\ge1$, $r\in\Z$, set $a_{nr}=P(-1)^{nr+1}q^{n^2+r^2}$ and
$B_{nr}\psi_t=\psi_{t+n}-\psi_{t+n-r}-\psi_t+\psi_{t-r}$.
Write $\langle h\rangle_m=m^{-1}\sum_{t\in\Z_m}h_t$. The Poisson
series for $W_r$ in \eqref{eq:phaseenergy} and Parseval give
\[
 \delta(e^{i\psi})=\sum_{n,r}a_{nr}\langle 2(1-\cos B_{nr}\psi)\rangle_m.
\]
The quadratic form and its Fourier multiplier at $x=j/m$ are
\begin{align*}
 Q_m(\psi)&=\sum_{n,r}a_{nr}\langle|B_{nr}\psi|^2\rangle_m,\\
 H(x)&=\sum_{n,r}a_{nr}|e^{2\pi inx}-1|^2|e^{2\pi irx}-1|^2.
\end{align*}
Linearizing Proposition~\ref{prop:phase-comparison} on a
real Fourier mode bounds $H(x)/|e^{2\pi ix}-1|^4$ between $Pq^2$ and
$2P(q+U_*)^2$ for $j\ne0$. For $2\le j\le m/2$,
$\sin(\pi j/m)/\sin(\pi/m)\ge\sqrt2$. Since $U_*<q/50$, the least
positive multiplier is $\lambda=H(1/m)$ and
$m^{-4}/5\le\lambda\le40m^{-4}$, using $1/25<q<1/10$ and $1/2<P<1$.
The triangular rays form a finite set at each fixed $m$, as in
Corollary~\ref{cor:phase-global}. Along
$f_t=\exp(iy\cos(2\pi t/m))$ the constant ray is therefore nearest
for sufficiently small $|y|$, and $\delta(f)/d^2\to\lambda$.

Conversely, suppose $d>0$ and $\delta(f)\le\lambda d^2$. For the unit
ratios $h_t=f_t\overline{f_{t-1}}$, Proposition~\ref{prop:phase-comparison}
gives $\sqrt{S(f)}\le224d/m^2$. The sum of their successive angular
distances is at most $(\pi/2)m\sqrt{S(f)}\le352d/m$.
Since $d\le\sqrt2$, lift the arguments to an interval of this length.
Their mean is $2\pi k/m$ because $\prod_t h_t=1$. Subtracting the mean
and taking a periodic primitive gives a real mean-zero list $\psi$,
with $f_t=e^{i\psi_t}$ up to a character and a constant phase.
For $J_t=\psi_{t+1}-2\psi_t+\psi_{t-1}$ this gives
$\|\psi\|_\infty\le352d<512$,
$\|J\|_{2,m}\le448d/m^2$, and $\|J\|_\infty\le\sqrt m\,\|J\|_{2,m}$.
Each $B_{nr}\psi$ is a signed sum of $n|r|$ translates of $J$. Since
$|2(1-\cos x)-x^2|\le x^4/12$ and
$\sum_{n,r}|a_{nr}|n^4r^4\le2(\sum_{n\ge1}n^4\,10^{-n})^2<1$,
\[
 |\delta(f)-Q_m(\psi)|\le4\cdot10^9d^4m^{-7}.
\]
On $|x|\le512$, $2(1-\cos x)\le x^2-2^{-19}x^4$ by Taylor's
inequality for $|x|\le3$ and $x^2-4\ge x^2/2$ otherwise. Comparison
to the removed character thus gives $d^2\le V-2^{-19}V^2$,
$V=\langle\psi^2\rangle_m$. Since $Q_m(\psi)\ge\lambda V$,
\[
 \delta(f)\ge\lambda d^2+(2^{-19}\lambda-4\cdot10^9m^{-7})d^4
 >\lambda d^2
\]
at the stated threshold, a contradiction.

Finally put $t=a_2/m$ and $v=u_{c(1)}$. The sinusoidal tangent is
$i(T_t v+T_{-t}v)/2$. Reflection in the $a_2$ axis makes $C(t)$ in
\eqref{eq:cell-symbol} real. After factoring out $e^{-\pi|t|^2}$ its
nonorigin terms have absolute sum at most
$\sum_{a\ne0}e^{-(1-2/m)\pi|a|^2}<1$, since in primitive coordinates
$|a|^2\ge\ell^2(i^2+j^2)/2$ and $e^{-(1-2/m)\pi\ell^2/2}<1/6$.
Thus $C(t)>0$. The two equal imaginary coefficients in the quadratic
block of Theorem~\ref{thm:cell-dispersion} select $4S(t)-2\ThetaTri-2C(t)$.
The expansion of this branch proves the stated asymptotic. Transporting
the basis and the comparison rays by the same magnetic translation
preserves every estimate.
\end{proof}

Under \textup{(G)} the same number bounds the best full-space global
coefficient from above. A lower bound of this order throughout the
full Hilbert space remains open.

\paragraph{Vortex displacements and the contact energy.}
For a real one-periodic $\phi\in C^2$ take $f_t=e^{i\phi(t/m)}$.
With $D=\kappa_\triangle\ell^4/(2\pi)^4$ one has
\begin{equation}\label{eq:phase-profile-limit}
 m^4\delta(f)\longrightarrow D\int_0^1|\phi''(x)|^2\,dx .
\end{equation}
Indeed $m^2B_{nr}\phi(t/m)$, where the differences act on the sampled
list, converges uniformly to $nr\phi''(t/m)$ for fixed $n,r$, by
integrating $\phi''$ over the two increments. Its modulus is at most
$n|r|\|\phi''\|_\infty$. Dominated convergence in the cosine series
above gives the coefficient $\sum a_{nr}n^2r^2$. It equals $D$ by the
Taylor expansion of $H$ at zero and Proposition~\ref{prop:sharp-phase-coefficient}.

If $z_0$ is a zero of the primitive reference field, the $m^2$ zeros
are simple for large $m$ and have lifts
\[
 z_{r,s}=z_0+r a_1+s a_2+u_r,\qquad
 u_r=-\frac{a_2}{2\pi m}\phi'(r/m)+O_\phi(m^{-2})
 \quad (0\le r,s<m).
\]
To see this, set $u_0=m u_{c(1)}$ and use $G(v,z)=T_{-va_2}u_0(z)$ and its Fourier
coefficients $g_n(z)$ from the proof of Theorem~\ref{thm:phase-windows}.
At $x=r/m$ the local field, after removing a constant phase and
normalizing as in that proof, is
$\sum_n g_n(z)e^{i(\phi(x+n/m)-\phi(x))}$. Taylor's bound and
$\sum n^2\sup_B|g_n|<\infty$ on each fixed disk $B$ give an error
$O_\phi(m^{-2})$ from $G(\phi'(x)/(2\pi m),z)$ there. The latter
has a simple zero at $z_0-a_2\phi'(x)/(2\pi m)$. Rouch\'e's
theorem for the entire factors gives the claimed error and one zero
per disk. The disjoint disks account for all $m^2$ zeros.
For $\phi\in C^3$ the same field error is $O_\phi(m^{-2})$ after one
$x$ derivative, by applying Taylor's bound also to $\phi'$.
Cauchy's estimate on a larger disk gives the same bound for the
holomorphic derivative of the error of the entire factors. Implicit
differentiation at the simple roots, whose derivatives stay bounded
away from zero, gives an $O_\phi(m^{-2})$ derivative of the zero
displacement error in the variable $x$. Hence
$u_{r+1}-u_r=-a_2\phi''(r/m)/(2\pi m^2)+O_\phi(m^{-3})$.
The rows are separated by $1/\ell$. Their engineering shear is
$\gamma_r=\ell(u_{r+1}-u_r)\cdot(a_2/\ell)$. At mean density
$\bar n$ and contact coupling $g>0$, \eqref{eq:phase-profile-limit}
therefore yields the excess interaction energy per unit area
\[
 \frac{g\bar n^2}{2}\,\delta(f)=
 \frac{g\bar n^2\kappa_\triangle}{8\pi^2}
 \frac1m\sum_{r=0}^{m-1}\gamma_r^2+o_\phi(m^{-4}).
\]
This identifies $C_2=g\bar n^2\kappa_\triangle/(8\pi^2)$ with the affine-shear modulus of Sonin~\cite{sonin}.

The same zero comparison applies to arbitrary one-row phases.
If $m\sqrt{\delta(f)}\le c$ for a sufficiently small
absolute $c>0$, every zero matches a distinct site of one translated
triangular lattice within $C m\sqrt{\delta(f)}$. Indeed the angular
variation of $h_t$ is at most $C m\sqrt{\delta(f)}$. In the preceding
local series the telescoping product $f_{r+n}/f_r$ consequently differs
from $e^{2\pi ikn/m}$ by at most $C|n|m\sqrt{\delta(f)}$, where $2\pi k/m$
is the mean lifted argument. The same simple-zero comparison to $G(k/m,z)$
applies at every site. To see that the factor $m$ is sharp in order, take dyadic $m$.
The norm argument in Proposition~\ref{prop:obstruction} leaves only the
orientation $A$. For a fixed nonconstant smooth $\phi$, the aligned
reference attains a matching error $O(m^{-1})$, so an optimal translation
is $O(m^{-1})$ modulo $A$. Each indexed site is then the unique nearest
site. Optimizing the translation subtracts the mean of $u_r$, and $m$
times the least root-mean-square displacement tends to
$\ell\|\phi'\|_{L^2(0,1)}/(2\pi)>0$, whereas $\delta(f)\asymp_\phi m^{-4}$.

\paragraph{Windows in a strained crystal and in a bicrystal.}
For a one-flux Bravais state with primitive period lattice $\mathcal L$ of area
one, let $t=\min_{SA=\mathcal L,\,S\in{\rm SL}(2,\R)}\log\|S\|_{\rm op}$.
There are only finitely many images of a basis of $A$ under the indicated
maps of bounded norm, so the minimum is attained. Its zero set is a
translate of $\mathcal L$, and $\delta=\sum_{a\in\mathcal L}g_1(a)-\ThetaTri$. As
$\delta\to0$ in this class,
\[
 t=\frac{\pi}{\sqrt{\kappa_\triangle}}\sqrt\delta+O(\delta).
\]
This follows by inverting the uniform strain expansion in the proof of
Proposition~\ref{prop:commensurate-square}, whose compactness argument
shows that vanishing Bravais excess forces $t\to0$. Write a minimizing
map as $S=Re^{tH}$ with $H$ symmetric traceless.
For every center $x$, the
affine map $y\mapsto x+RS^{-1}(y-x)$ matches the lattice to a translate
of $RA$. Its linear part and inverse differ from the identity by at most
$e^t-1$ in operator norm. Keeping pairs with either endpoint in the
disk $B_L(x)$ of radius $L$ gives a buffered match with
error at most $L(e^t-1)$.

A dyadic version of the shear in Proposition~\ref{prop:uniform-shear} illustrates
the dependence on the window size. On $mA$ with $m=2^j$, $j\ge1$, let
$\mathcal L_m=\Z a_1+\Z(a_2+a_1/m)$. For its one-flux state $u$,
\[
 d_2(Z_Q(u),mA)=\frac{\ell}{\sqrt{12}}\sqrt{1-m^{-2}},\qquad
 \delta=\frac{\kappa_\triangle\ell^4}{4\pi^2m^2}+O(m^{-3}).
\]
The singular values of its shear map give logarithmic strain
$\operatorname{arsinh}(\ell^2/(2m))$, so the Gaussian expansion above
gives the second formula. The dyadic norm argument again reduces
the comparison to translations of $A$. With row height $h=1/\ell$,
choose the vertical translation $y\in[-h/2,h/2]$. Every match costs
at least $|y|$. For $|y|<\ell/\sqrt{12}$, one has
$(h-|y|)^2\ge y^2+\ell^2/4$, so each site has a nearest partner
in the same row, giving a bijective cyclic matching there. For an
arbitrary horizontal translation $x$, the $m$ horizontal row offsets
$s\ell/m-x$ modulo $\ell$ can be centered in an interval of length
$\ell$. The resulting arithmetic progression has variance
$\ell^2(1-m^{-2})/12$, attained as mean square by choosing $x$ to
make its mean zero. Taking $y=0$ realizes the minimum because the larger
vertical shifts already exceed it.

For the two-grain fields \eqref{eq:two-grain-projection} let $W$ denote
their two interfaces, of total length $\ell_{\rm wall}$, and let $M$
be the common supremum of the normalized primitive fields. Simplicity of
the primitive zeros and compactness on the primitive cell give constants
$c,\varepsilon_0>0$ such that the primitive modulus is at least
$c\varepsilon$ at distance at least $\varepsilon$ from its zeros, for
$0<\varepsilon<\varepsilon_0$. Allowing each window its own orientation
and translation gives
\[
 \frac{|\{x\in Q:B_L(x)\ \text{has no buffered }\varepsilon
                    \text{-matching}\}|}{|Q|}
 \le\min\!\left\{1,\frac{2\ell_{\rm wall}}{|Q|}
       \left(L+2\varepsilon+
          \sqrt{\frac{2}{\pi}\log\frac{8M}{c\varepsilon}}\right)\right\}.
\]
In fact outside the wall strip of the displayed half-width,
\eqref{eq:two-grain-Gaussian-error} gives error at most
$c\varepsilon/2$ on $B_{L+2\varepsilon}(x)$. Rouch\'e's theorem on
the disjoint $\varepsilon$-disks about reference zeros pairs all sites
with either endpoint in $B_L(x)$, and the lower modulus bound excludes
extra zeros. The strip has area at most twice its half-width times
$\ell_{\rm wall}$. This bound concerns the prescribed interfaces.
A bound on the bad fraction from $\delta$ alone for general states
is still open.

\subsection{Density intensities and changes of interaction}

For a nonzero torus field let $v=u/\|u\|_{L^2(Q)}$ and set
\[
 r_k=\frac{\int_Q |u(x)|^2 e^{-2\pi i k\cdot x}\,d^2x}
             {\int_Q |u(x)|^2\,d^2x},\qquad
 q_k=e^{\pi|k|^2}|r_k|^2=|\langle v,T_{Jk}v\rangle_Q|^2
 \quad(k\in\Lambda^*).
\]
Thus a density image determines the weights of $\mu_v$. For a radial
certificate $f$ in (G), write $D_f=g_1-f+\widehat f$. Radiality and
the Fourier identity for $\mu_v$ give, by \eqref{eq:two-slacks},
\[
 \delta(u)=\sum_{k\ne0}D_f(k)q_k.
\]
The omitted term is the triangular value, since lattice Poisson
summation gives $D_f(0)=1-f(0)+\widehat f(0)=\ThetaTri$.
Suppose measured amplitudes $\widetilde r_k$ have absolute errors
at most $\eta_k$ on a finite set $E\subset\Lambda^*\setminus\{0\}$.
With $t_+=\max(t,0)$, the two margins in \eqref{eq:lower} give
\[
 \delta(u)\ \ge\ 2a_0\sum_{k\in E}e^{\pi|k|^2-\pi h s(k)}
       \dist(s(k),\Nodes)^2\bigl(|\widetilde r_k|-\eta_k\bigr)_+^2 .
\]
Only the measured band is required. The estimate uses the periodic
density and the known amplitude errors.

The freedom to replace $g_1$ by $D_f$ has a simple origin. Every radial
Schwartz test $p$ with $\widehat p=-p$ has zero integral against
$\mu_v$ by Proposition~\ref{prop:selfdual}. For example, let
$L_j(t)=\sum_{r=0}^j\binom jr(-t)^r/r!$ and
$p_j(k)=g_1(k)L_j(2\pi|k|^2)$. The Fourier transform of
\[
 \sum_{j\ge0}z^j p_j(k)
 =\frac1{1-z}\exp\!\left(-\pi |k|^2\frac{1+z}{1-z}\right)
 \quad (|z|<1)
\]
is the same expression with $z$ replaced by $-z$. Hence every odd
Laguerre channel integrates to zero. The correction $\widehat f-f$
has precisely this Fourier parity. The cancellation holds for pure LLL states on every integer-flux torus.

For a real even multiplier $w$ define the normalized interaction
$\mathcal B_w(u)=\sum_{k\in\Lambda^*}w(k)|r_k|^2$ whenever the sum
converges absolutely. Contact interaction has $w=1$. Two consequences
illustrate the role of the certificate in selecting the lattice.

\paragraph{Radial interactions.}
Let $g_\alpha(k)=e^{-\pi\alpha |k|^2}$ and
$\Theta_A(\alpha)=\sum_{a\in A}g_\alpha(a)$. Assume that at each
scale used below there is a radial Schwartz witness with
$f_\alpha\le g_\alpha$, $\widehat f_\alpha\ge0$ and
$1-f_\alpha(0)+\widehat f_\alpha(0)=\Theta_A(\alpha)$.
For $w(k)=c+\int_{(0,\infty)}g_t(k)\,d\nu(t)$ with $c\ge0$ and
$\nu$ a finite positive measure, the two-slack argument at scale
$1+t$ and Tonelli's theorem give
\[
 \mathcal B_w(u)-c\ThetaTri-\int_{(0,\infty)}\Theta_A(1+t)\,d\nu(t)
 \ \ge\ c\,\delta(u).
\]
Every compatible triangular ray attains equality in each Gaussian
comparison. If $c>0$, (G) and Corollary~\ref{cor:rig-equality}
therefore classify all minimizers. If $c=0$ and $\nu\ne0$, the
same classification follows from a strict off-node margin at the
scales $1+t$ for $\nu$-almost every $t$. Indeed, zero integrated excess
forces zero excess at such a scale, and \eqref{eq:rig-integer-support}
then gives the conclusion by Theorem~\ref{thm:rig-integer-shell}.
Signed perturbations of contact admit a different estimate. For
$w=1+\epsilon g_1^{-1}\varphi(s)$, $\varphi\in C^\infty_c([0,\infty))$
real, Theorem~\ref{thm:intro-radial} under (G) and (I) gives
\[
 \left|\mathcal B_w(u)-\sum_{a\in A}w(a)g_1(a)-\delta(u)\right|
 \le |\epsilon|C_\varphi\delta(u).
\]
In particular the equality rays persist when $|\epsilon|C_\varphi<1$.

\paragraph{Anisotropic selection on a fixed cell.}
Assume (G) and fix a compatible cell and holonomy with $N\ge2$.
Take a real even multiplier $a$ with
$M=\sum_{k\in\Lambda^*}g_1(k)|a(k)|<\infty$. For a compatible
primitive triangular lattice $L$ set
$V(L)=\sum_{k\in L^*}g_1(k)a(k)$. Choose $c_\Lambda>0$ such that
$\delta\ge c_\Lambda d([u],\mathcal Z_{\Lambda,\tau})^2$ for unit
states as in Theorem~\ref{thm:cell-global-explicit}. If
$4|\epsilon|M<c_\Lambda$, the minimizers for $w=1+\epsilon a$
are exactly the triangular rays of the orientations minimizing
$\epsilon V(L)$.

Indeed, for a nearest triangular unit ray $v_0$, choose phases with
$d=\|v-v_0\|_{L^2(Q)}$. Its intensities $q_k(v_0)$ equal the
indicator of $L^*$. Where this indicator vanishes the overlap
changes by at most $2d$, giving $q_k(v)\le4d^2$. Where it equals
one, $T_{Jk}v_0=\lambda v_0$, $|\lambda|=1$, and
$1-q_k(v)\le\|(T_{Jk}-\lambda)v\|^2\le4d^2$. Hence the excess
above $\ThetaTri+\min_L\epsilon V(L)$ is at least
$(c_\Lambda-4|\epsilon|M)d^2$, with the claimed equality cases.
For example, let $a(k)=\chi(|k|)\cos(6(\arg k-\phi))$, with
smooth $\chi$ equal to one at $\ell$ and supported in an annulus
containing no other triangular shell. A crystal with shortest
reciprocal direction $\psi$ has
$V(L)=6e^{-\pi\ell^2}\cos(6(\psi-\phi))$.

\paragraph{Scales in the spherical application.}
The all-scale input has a second consequence. Assume the Gaussian
family of~\cite{atomic} has its stated Schwartz, sign and lattice-contact
properties for every $\alpha>0$ and the atomic profile estimates of
Section~\ref{sec:certificate} with $z$ replaced by
$z_\alpha=[\pi(\alpha/b-h)]^{-1}$ for $\alpha\ge1$.
Poisson summation gives the calibration above for each $\alpha>0$.
On $1\le\alpha\le B$ the proof of Proposition~\ref{prop:quantitative-certificate}
then gives \eqref{eq:lower} with $g_1,f$ replaced by $g_\alpha,f_\alpha$
and $a_0$ replaced by $.00024037/(Q_1z_\alpha e^{1/z_\alpha})$.
Since $z_\alpha\le z_1$ and the nearest positive node to
$s\in[0,1]$ is one, both slacks on this interval are at least
\[
 \frac{.00024037\,e^{-\pi h}}
      {Q_1 z_1\exp(\pi(B/b-h))}(1-s)^2 .
\]
Taking $B=2$ supplies \emph{both} planar hypotheses of
Corollary~\ref{cor:spherical-rate} for the same witnesses. With
the ordered logarithmic excess per point $\Delta_N$ and the number
$D_N$ of nonhexagonal spherical Voronoi cells defined there, this
gives $D_N/N\le C(\sqrt{\Delta_N}+N^{-1/6})$. The constant is uniform
in the configuration and in $N$.

\subsection{Local vortex counts and triangular density periods}
\label{subsec:local-count-and-repeat}

For a nonzero magnetic-periodic LLL field on an integer-flux cell
$Q$, let $\rho=|u|^2/\langle |u|^2\rangle_Q$, and let $X$ be
uniform on $Q$. In the plane lift, let $n_R(x)$ count the zeros in
$B_R(x)$ with multiplicities. For $L>0$ and $0<\varepsilon<\ell/10$,
call $B_L(x)$ bad if no translated and rotated copy of $A$ admits
a matching to the zeros with displacement at most $\varepsilon$
that covers both point sets inside $B_L(x)$ and uses partners inside
$B_{L+\varepsilon}(x)$. Define the mean error of two triangular repeats
of the density on a disk of radius $r>0$ by
\[
 H_r=\mathbb E_X\min\left\{1,\min_{O\in\mathrm{SO}(2)}
 \sum_{j=1}^2\frac1{\pi r^2}\int_{B_r(0)}
 |\rho(X+y+Oa_j)-\rho(X+y)|\,d^2y\right\}.
\]
The orientation in this measurement can vary with the center.

\begin{proposition}\label{prop:local-vortex-count}
Under \textup{(G)} there are absolute $C,K$ such that, for $R\ge1$,
\[
 \mathbb P\{|n_R(X)-\pi R^2|>K(R+1)\}
 \le\min\{1,C(R+1)\delta\}.
\]
In particular, the fraction of empty disks of any radius larger
than a fixed absolute $R_*$ is $O(\delta)$, uniformly in the radius.
Independently of \textup{(G)}, for fixed $r,L,\varepsilon$ there is
a nondecreasing function $\omega(t)\to0$ as $t\downarrow0$ such that
\[
 \mathbb P\{B_L(X)\text{ is bad}\}
 \le\omega\bigl(|\beta_Q(u)-\ThetaTri|+H_r\bigr).
\]
Both statements are uniform in the periods, flux and boundary phases.
\end{proposition}
\begin{proof}
Let $\eta$ be the normalized squared modulus of the inverse Fourier
transform of a nonzero nonnegative smooth bump supported in $B_{\ell/4}$.
This Schwartz probability kernel is positive near zero and its Fourier
transform is supported in $B_{\ell/2}$. Put $S=\eta*\rho$.
For $0<|k|\le\ell/2$ the margin in \eqref{eq:lower} is bounded below
by an absolute positive constant, since $s(k)\le1/4$. The form factor
\eqref{eq:form-factor}, the nonnegative overlap deficit and Parseval,
with the constant Fourier mode removed, give
$\langle|S-1|^2\rangle_Q\le C\delta$. Thus for
\[
 D(x)=\int_{\R^2}(1+|y|)^{-3}|S(x+y)-1|^2\,d^2y
\]
one has $\mathbb ED(X)\le C\delta$.

There exist absolute $d_0>0$ and $K_0<\infty$ such that
$D(x)\le d_0$ implies $\int_{B_1(x)}|\log\rho|\le K_0$.
Otherwise translate magnetically to $x=0$ and take a sequence with
$D(0)\to0$ and divergent logarithm norms. If $c=\int_{B_1}\eta>0$,
positivity gives $c\int_{B_1(y)}\rho\le\int_{B_2(y)}S
\le C(1+|y|)^{3/2}$ by weighted Cauchy--Schwarz.
The holomorphic mean-value bound and Montel's theorem give locally
uniform convergence of a subsequence of the entire factors. The mass
bound on unit disks and the Schwartz tails give local uniform convergence
of $S$ to the convolution of the limiting density. This convolution is
identically one. The limiting entire factor is therefore nonzero as a
function. To see that the logarithmic moduli converge in $L^1(B_1)$,
take a slightly larger disk with zero-free boundary, factor out the finitely
many zeros, use Rouch\'e's theorem and $L^1$ continuity of translates
of $\log|z|$, and use uniform convergence of the zero-free factors on
the smaller disk. This contradicts divergence.

Test $\Delta\log\rho=4\pi(\sum_z\delta_z-1)$ against smooth inner and
outer cutoffs for $B_R$. For $R\ge2$ their Laplacians are bounded
absolutely and supported in $R-1\le |y|\le R+1$, and their integrals
differ from $\pi R^2$ by $O(R+1)$. Cover this annulus by $O(R+1)$ unit
disks. The probability that any of their translated centers has
$D>d_0$ is at most $C(R+1)\delta$ by Markov's inequality. On the
complement the logarithm bound proves the count estimate. For $1\le R<2$
the outer cutoff suffices with a larger $K$. An empty disk of radius
$R\ge R_*$ contains the concentric empty disk of radius $R_*$, where
$\pi R_*^2>K(R_*+1)$.

For the matching assertion take a sequence with
$|\beta_Q(u)-\ThetaTri|+H_r\to0$. Magnetically translate each
normalized field to the sampled center. The expected $L^2$ mass on
each $B_s$ is $\pi s^2$. The holomorphic mean-value inequality,
Markov's inequality on the integer disks with summable exceptional
probabilities, and Montel's theorem give tight laws for the entire
factors in the compact-open topology. The density of each subsequential
limit has stationary law. The bounded continuous statistic defining
$H_r$ vanishes almost surely there. For each sample both density
periods $Oa_j$ extend from the observation disk to the plane by real
analyticity. In a nonzero sample the magnetic translate by either
period has the same modulus as the original field, hence differs by
a constant phase by the removable-singularity theorem. This gives a
one-flux triangular section, with one simple zero per cell and cell
means $m,\ThetaTri m^2$ for $\rho,\rho^2$, respectively. Set $m=0$
for an identically zero sample.

The original point intensities have mean one and bounded second
moments. Uniform integrability gives $\mathbb E\rho(0)=1$ in the limit,
and Fatou gives $\mathbb E\rho(0)^2\le\ThetaTri$. Tiling large disks
by primitive cells bounds their averages of $\rho^j$ between
$1\pm O(1/s)$ times the respective cell means for disk radius $s$,
uniformly in orientation and translation. Stationarity therefore gives
$\mathbb Em=1$ and $\mathbb Em^2\le1$, so $m=1$ almost surely.
In every such sample choose a zero-free circle of radius between
$L$ and $L+\varepsilon$. Rouch\'e's theorem on this circle and on
disjoint small circles about its enclosed zeros shows that every
sufficiently close entire factor has the required matching. Weak
convergence now gives vanishing bad-window probability. Taking its
supremum over states with $|\beta_Q(u)-\ThetaTri|+H_r\le t$
produces the asserted modulus.
\end{proof}
The first estimate controls counts without measuring a preferred
orientation. Controlling $H_r$ by the deficit alone would extend the
matching conclusion to arbitrary near minimizers. Under \textup{(G)}
and \textup{(I)}, a stationary local limit of densities with
$\delta\to0$ does satisfy, almost surely,
\[
 \supp\widehat\rho\subset \{0\}\cup
       \{k\in\R^2:s(k)\in\Eset\}.
\]
Indeed $\mathbb E\rho(0)=1$ gives temperedness almost surely by
integrating $(1+|x|)^{-3}\rho(x)$. For a smooth Fourier cutoff
$\widehat\psi$ supported on a compact set disjoint from these circles
and the origin, dominate $|\widehat\psi|^2$ by a smooth radial test
vanishing on the shells. Parseval, the form factor and
Theorem~\ref{thm:intro-radial} give
$\langle|\psi*\rho|^2\rangle_Q\le C_\psi\delta$ before passage to the
limit. Truncating the physical convolution at radius $s_0$ costs at most
$\int_{|x|>s_0}|\psi|$ in expected absolute value, by stationarity.
Consequently $\psi*\rho=0$ in the limit, first at each rational
translation and then everywhere by continuity. A countable family of
Fourier cutoffs equal to one on balls covering the complement gives
the support assertion. The support condition leaves the angular
distribution on each circle undetermined.
For the straight two-grain geometry in Proposition~\ref{prop:small-angle},
let $L_0t$ be a common tangential period, $|t|=1$, and let the
two bulk orientations be $O_+,O_-$ with relative angle $\theta$.
The closure difference in the reference lattice is
$L_0(O_+^{-1}-O_-^{-1})t$ and its norm is $2L_0|\sin(\theta/2)|$.
If this difference is the sum of elementary Burgers vectors of length
$\ell$ pointing in the same direction and $\theta\ne0$, their mean
spacing is $\ell/(2|\sin(\theta/2)|)$.
This geometric identity leaves the energetic cost of the dislocation
cores and their interaction undetermined.

\subsection{Straight optical walls}
\label{subsec:optical-boundary}

The free disk functional has no trapping potential. To put a wall at
a prescribed position, measure length in units of the square root of
the area per vortex and set the bulk particle density and contact
coupling to one. Let $\mu=\ThetaTri$, $P\in\{\ell,\sqrt3\,\ell\}$,
$T=MP$ for $M\in\N$, and use a tangential period $T$. The primitive
bulk lattice with periods $(P,0),(P/2,1/P)$ makes angles $0$ and
$\pi/6$, respectively, between the wall and the nearest lattice
direction. For a normal shift $\zeta/P$, $0\le\zeta\le1$, use the
Landau-gauge expansion
\[
 y_j=(j+M\zeta)/T,\qquad
 u(x,y)=\frac{2^{1/4}}{\sqrt T}
     \sum_{j\in\Z}c_j e^{-2\pi i y_jx-\pi(y-y_j)^2}.
\]
For a relaxation depth $H$ put $J_H=M\lceil HP\rceil$. Set
$c_j=0$ for $j<-J_H$ and $c_j=d_j$ for $j>J_H$, where
$d_{Mk}=\sqrt M e^{i\pi k^2/2}$ and $d_j=0$ for $M\nmid j$.
The remaining coefficients are arbitrary complex numbers. At width
$w>0$ let $V_w(y)=2\mu/(1+e^{y/w})$ and at $w=0$ take
$V_0(y)=2\mu\,{\bf1}_{y<0}$. For the spatial average
$\langle f\rangle_x=T^{-1}\int_0^T f(x,y)\,dx$, set
\[
 \rho_{\rm w}(y)=\langle|u|^2\rangle_x,\qquad
 f_w(y)=\big\langle |u|^4/2+(V_w-\mu)|u|^2\big\rangle_x .
\]
The crystal has pressure $P_b=\ThetaTri/2$. Define its surface excess
per unit length with dividing line $y=0$ by
\[
 \sigma_w(u)=\lim_{Y\to\infty}P\int_Y^{Y+1/P}
     \left(\int_{-\infty}^s f_w(y)\,dy+P_bs\right)ds .
\]
The bulk line averages are periodic of period $1/P$, and the orbitals
have Gaussian tails. Averaging the cutoff therefore gives a finite
limit independent of the phase at the last row.

\begin{proposition}[Pressure and the broad-wall limit]\label{prop:optical-wall}
At a stationary free normal shift,
$\int(-V'_w)\rho_{\rm w}=P_b$. In particular $\rho_{\rm w}(0)=1/4$
at the sharp step. Along a differentiable branch stationary in both
the coefficients and the shift, with the same free indices,
\[
 \frac{d\sigma_w}{d\log w}=\int_{\R}y[-V'_w(y)]\rho_{\rm w}(y)\,dy .
\]
For $H=w\log(2+w)$ let $s_{P,M}(w)=\inf_{c,\zeta}\sigma_w(u)$. For
fixed $P,M$, all sufficiently large $w$ satisfy
\[
 \ThetaTri w-C_{P,M}\sqrt{w\log(2+w)}
 \ \le s_{P,M}(w)\le\ThetaTri w+C_{P,M}.
\]
The lower bound assumes the disk lower estimate of Theorem~\ref{thm:disk},
which follows under \textup{(G)}. The upper bound is unconditional.
\end{proposition}
\begin{proof}
A normal translation by $a$ shifts the far cutoff to $s-a$. After
averaging over one normal period the endpoint contributes $aP_b$,
while the potential changes by
$\int[V_w(y+a)-V_w(y)]\rho_{\rm w}(y)\,dy$. Differentiating gives
the pressure identity, also valid distributionally at the sharp step.
On a stationary branch only the explicit derivative of the potential
contributes, and $w\partial_wV_w=-yV_w'$.

Write $h=\mu-V_w=\mu\tanh(y/(2w))$. For the upper bound take $\zeta=0$,
$c_{Mk}=d_{Mk}A(k/P)$ and all other coefficients zero, where
$A^2=h_+/\mu$ up to $H$ and $A=1$ above $H$. This monotone amplitude
has total variation one. The energy equals
\[
 \int_{\R}\left(\tfrac12\ThetaTri A^4-h A^2+
            P_b{\bf1}_{y>0}\right)dy+O_P(1).
\]
Indeed orthogonality in $x$ averages $h$ against Gaussian translates
on the mesh $1/P$. Replacing each average by its value at the center
costs at most a Gaussian first-moment constant times $\mathrm{Var}(h)$.
In the quartic term pair the indices $r+k,r+\epsilon-k$,
$\epsilon=0,1$. Replacing their two amplitudes by $A(r/P)^2$
costs at most $|k|+|\epsilon-k|$ after summing over $r$, multiplied
by the summable Gaussian $e^{-\pi(2k-\epsilon)^2/(2P^2)}$.
The pair sums are bounded, their bulk squared moduli give the cell
mean $\ThetaTri$, and the remaining Riemann sums have uniformly bounded
variation after bulk subtraction. The cutoff at $H$ costs
$O(w e^{-2H/w})$ by completing the square. The integral of the pointwise
minimum plus the bulk subtraction is
$P_b\int_0^\infty[1-\tanh^2(y/(2w))]\,dy=\ThetaTri w$.

The trial bound allows us to restrict the lower estimate to fields with
$\sigma_w\le2\ThetaTri w$. For these fields set
\[
 B=\max\{1,\sqrt M,\max_j|c_j|\}.
\]
At distance $s\ge1$
beyond the relaxed band, the field on the vacuum side and its
difference from the bulk field on the liquid side have absolute value
at most $C B e^{-cs^2}$, up to a fixed rounding offset depending on
$P,M$. Choose
\[
 Y_0=H+C\bigl(1+\sqrt{\log(2+B)}\bigr).
\]
Beyond $Y_0$ the Gaussian bounds have integrable first through fourth
powers with uniformly bounded integrals. The positive far potential energy and
the bounded primitive of the mean-zero bulk oscillation imply, for
$Y\ge Y_0$,
\[
 \sigma_w\ge \int_{-Y}^Y
       \langle |u|^4/2-h|u|^2\rangle_x\,dy+P_bY-C .
\]
At $Y_0$ this yields $\int_{-Y_0}^{Y_0}\langle |u|^4\rangle_x
\le C(w+Y_0)$. Since $\rho_{\rm w}=(\sqrt2/T)\sum_j
|c_j|^2e^{-2\pi(y-y_j)^2}$, keeping the largest free orbital in this
bound gives $B^4\le C(w+H+1+\sqrt{\log(2+B)})$. In particular
$B=O((1+H)^{1/4})$. Choose $R=\sqrt H$ and
$Y=H+C(1+\sqrt{\log(2+H)})+2R$. The fields are bounded in collars
of width $2R$ at $\pm Y$ and the integrated second and fourth powers
on $[-Y,Y]$ are $O(H)$.

Convolve $|u|^2,|u|^4$ with the uniform disk measure of radius $R$,
writing $m_R,q_R$ for the two convolutions. The disk bound gives
$q_R\ge(\ThetaTri-C/R)m_R^2$. Transferring this symmetric convolution
to the indicator of $[-Y,Y]$ incurs $O(R)$ for the quartic integral
by the collar bound. Transferring it to $h{\bf1}_{[-Y,Y]}$ incurs
$O(R+HR^2/w^2)$ for the potential integral, by
$\|h''\|_\infty=O(w^{-2})$ in the interior and the mass bound.
Minimizing the resulting quadratic polynomial over $m_R\ge0$ gives
$-h_+^2/(2(\ThetaTri-C/R))$. Replacing the denominator by $\ThetaTri$
costs $O(Y/R)$ after integration. The omitted tail of the pointwise
minimum plus the bulk subtraction is $O(we^{-Y/w})$. Combining these
errors gives the stated $O_{P,M}(\sqrt H)$ remainder.
\end{proof}

The leading coefficient for the two orientations is the same. In units
with bulk density $\bar n$, contact coupling $g$ and physical logistic
width $w_{\rm phys}$ and step height $2g\bar n\ThetaTri$, it gives
$g\bar n^2\ThetaTri w_{\rm phys}$ per unit length at fixed $P,M$.
Wall shape changes the coefficient. For
$V_s(y)=\mu\operatorname{erfc}(y/(\sqrt2s))$, the same bounds with
$H=s\log(2+s)$ have leading term $\ThetaTri s/\sqrt\pi$, since
$\|(\mu-V_s)''\|_\infty=O(s^{-2})$, the positive tail past $H$ is
$O(se^{-H^2/(2s^2)})$, and
$\int_0^\infty(1-\operatorname{erf}^2 t)\,dt=\sqrt{2/\pi}$
by integration by parts. Here $\operatorname{erf}(t)
=(2/\sqrt\pi)\int_0^t e^{-v^2}dv$ and $\operatorname{erfc}=1-\operatorname{erf}$.

A comparison of concrete finite-width stationary branches
resolves a smaller effect. For $P=\sqrt3\,\ell$, $M=4$, $H=22$ at
the sharp step, minimization over the free coefficients and registry
gave line energies $0.0803180$, $0.0803612$, and $0.0823730$ for
two reconstructed edges and the primitive edge, respectively.
The two reconstructed profiles were obtained by starting with
wall-aligned orbitals near the edge and the prescribed far crystal,
then continuing stationary profiles in $w$. In a tangential length
$4P$, the deeper and shallower profiles exhibit five and four aligned
rows of seven vortices, respectively, in the near-edge reconstruction.
Following these three branches, the numerically lowest changes from
the deeper to the shallower one at $w\simeq0.09598$, then to the
primitive one at $w\simeq0.09646$. The primitive $P=\ell$ termination
gave $0.0519598$ at $w=0$, $M=1$, $H=14$. Increasing $H$ from
$22$ to $30$ changes each of the two tilted-branch crossings by less
than $10^{-6}$. For the Gaussian step at $H=22$ the deeper branch
crosses directly to the primitive one among the same three profiles,
at $10$--$90\%$ width $1.123$ in magnetic-length units
($\ell_B=1/\sqrt{2\pi}$). These attained energies
and crossing locations are numerical comparisons within the specified
family. The global ordering of all terminations is undetermined.
At the longer period $T=15\sqrt3\,\ell$, $H=10$, a sharp-wall trial
relaxed for 600 steps gave $0.0807365$, compared with $0.0823733$
for the primitive edge in the same cylinder. The first visible row
contained 26 vortices and 15, respectively. The trial reached the
iteration limit and gives a variational upper bound.
The reconstructed spacing $T/26=1.07377\ldots$ is close to
the bulk nearest-neighbor distance $\ell=1.07457\ldots$.

One cost of a reconstructed layer can be isolated analytically. Fit
$m$ aligned periods to $M$ tilted repeats by the area-preserving
strain $\operatorname{diag}(e^t,e^{-t})$, $t=\log(\sqrt3 M/m)$.
Let $F(t)=\sum_{a\in A}\exp[-\pi(e^{2t}a_x^2+e^{-2t}a_y^2)]$.
The one-flux form factor gives ratio $F(t)$, since the reciprocal
of an area-one planar lattice is its quarter-turn. Minimizing
$F(t)n^2/2-\ThetaTri n$ over mean densities $n\ge0$ gives the bulk
excess per area $\ThetaTri(F(t)-\ThetaTri)/(2F(t))$.
On $m+\sqrt3 M=(2+\sqrt3)^j$, $j\in\N$, one has
$t=-1/(6M^2)+O(M^{-4})$. By sixfold symmetry $F'(0)=0$ and
$F''(0)=\sum_{a\ne0}(2\pi^2|a|^4-4\pi|a|^2)e^{-\pi|a|^2}>0$.
Thus the coherent strain costs $F''(0)/(144M^4)+O(M^{-6})$ per area, and
the energy of the interface with the far crystal is an additional term.

The symmetry of the vessel also constrains the orientation signal.
Rotation invariance in a circular trap with radial confinement makes
all absolute orientations degenerate. A square with four identical
walls interchanges the two orientations under rotation by $\pi/2$,
since the triangular lattice has period $\pi/3$ in angle. For a
rectangle of side lengths $L_x,L_y$, suppose the surface energy is
additive over faces up to $o(L_x+L_y)$ at fixed aspect ratio. If
$\sigma_0,\sigma_{30}$ are the line energies of the two terminations
at a horizontal wall, the corresponding single-crystal energies obey
\[
 E_{30}-E_0=2(L_x-L_y)(\sigma_{30}-\sigma_0)+o(L_x+L_y).
\]
This prediction requires the stated control of corner and
opposite-wall effects.

\subsection{Weak optical pinning and registry slips}
\label{subsec:optical-pinning}

A repulsive line in a crystal with bulk on both sides probes the
orientation at first order in its amplitude. On the rectangular
cell of tangential length $P\in\{\ell,\sqrt3\,\ell\}$ and normal length
$Y=2M/P$, $M\in\N$, put
$U_{w,Y}(y)=\sum_{j\in\Z}e^{-(y-jY)^2/(2w^2)}$, $w>0$.
At fixed mean density $\bar n$ and contact coupling $g>0$, the excess
per tangential length minimized over unit LLL vectors and holonomies is
\[
 {\cal E}_P(\lambda)=Y\inf_{v,\tau}\left\{
  A_0\delta(v)+\lambda\bar n\int_Q U_{w,Y}|v|^2\right\},
 \qquad A_0=g\bar n^2/2,\quad\lambda>0 .
\]
Under \textup{(G)}, as $\lambda\downarrow0$ on each fixed cell,
\begin{align*}
 {\cal E}_P(\lambda)&=\lambda C_P+O_{P,Y,w,g,\bar n}(\lambda^2),
 &C_P&=\bar n\sqrt{2\pi}\,w\,\vartheta_4(q_P),\\
 q_P&=e^{-(\pi/2+2\pi^2w^2)P^2},
 &\vartheta_4(q)&=\sum_{k\in\Z}(-1)^k q^{k^2}.
\end{align*}
In particular $C_\ell<C_{\sqrt3\,\ell}$ for every $w>0$.
A primitive triangular state shifted by $\zeta/P$ has
line-averaged density divided by $\bar n$ equal to
$\sum_k e^{-\pi k^2P^2/2}e^{2\pi i k(Py-\zeta)}$ by the Gaussian
orbital expansion and Poisson summation. The fence multiplies each
coefficient by $\sqrt{2\pi}w e^{-2\pi^2w^2k^2P^2}$.
The Jacobi triple product writes the remaining sum as
$\prod_{j\ge1}(1-q_P^{2j})(1+2q_P^{2j-1}\cos(2\pi\zeta)+q_P^{4j-2})$.
Its minimum at $\zeta=1/2$ is strictly decreasing in $q_P$, proving
the slope and its ordering for rigid crystals without \textup{(G)}.
Every compatible triangular orientation contains $(P,0)$, and the
vectors of $A$ of squared length $P^2$ form one sixfold orbit for
each of the norms $1,3$, by $4(u^2+uv+v^2)=(2u+v)^2+3v^2$.
Thus each cell admits just the indicated orientation. In the full
space use $\delta\ge c_\Lambda d^2$ for distance $d$ to a minimizing
ray at the same holonomy. Its fence integral differs by at most
$2\|U_{w,Y}\|_\infty d$ by Cauchy--Schwarz. Completing the square
gives lower error at most
$\lambda^2Y\bar n^2\|U_{w,Y}\|_\infty^2/(A_0c_\Lambda)$, uniformly
in the free registry. The optimally translated rigid state gives the
upper bound.

A periodic optical potential can also fix the relative translation
of adjacent rows. On $mA$ use the reference phases and basis
$X,Z,e_j$ of Section~\ref{sec:phase}. For
$-V_0\cos(2\pi k_0\cdot x)$ with $k_0=Ja_1$, $V_0>0$, the energy
per area at fixed mean density is exactly
\[
 e(v)=A_0\beta(v)-B\operatorname{Re}\langle v,X^{-m}v\rangle_Q,
 \qquad B=\bar nV_0 e^{-\pi\ell^2/2},
\]
by the form factor and $Jk_0=-a_1$. Under \textup{(G)}, the full
minimum is $A_0\ThetaTri-B$ and the minimizing rays are precisely
$m^{-1/2}\sum_{t=0}^{m-1} e_{r+mt}$ for $0\le r<m$.
Indeed equality in both termwise bounds forces $X^m v=v$ and a
triangular lattice of zero-set periods containing $a_1$, hence having
orientation $A$. Such a ray is a $Z^m$ eigenvector. In each residue
class $r$, invariance under the cyclic shift $X^m$ fixes precisely
the displayed ray, which conversely is a one-flux state. Other
holonomies follow if the origin of the potential is transported with
the state.

\begin{proposition}[Tension of a registry slip in the row family]
\label{prop:registry-slip}
For $v=u_{c(f)}$ with $|f_t|=1$, put $h_t=f_t\overline{f_{t-1}}$.
If successive $h_t$ are never antipodal, define
$J_t=\arg(h_{t+1}\overline h_t)\in(-\pi,\pi)$ and
$d=(2\pi)^{-1}\sum_tJ_t$. Let
\[
 \sigma_m(f)=\frac m\ell\bigl[A_0\delta(f)
                 +B\langle1-\operatorname{Re} h_t\rangle_m\bigr],
 \qquad \epsilon=\sqrt{B/A_0},\qquad
 K_{\rm reg}=\frac{A_0D}{\ell^2},\quad
 D=\frac{\kappa_\triangle\ell^4}{(2\pi)^4}.
\]
Here $\sigma_m$ is the excess per length $m\ell$ along the rows.
For each fixed integer $d$, in every joint limit $\epsilon\to0$,
$m\epsilon\to\infty$,
\[
 \frac{\inf_{\deg h=d}\sigma_m(f)}{\sqrt{K_{\rm reg}B}}
       \longrightarrow 8\sqrt2\,|d| .
\]
A recovery profile for a single slip has exponential tail length
$\sqrt{2K_{\rm reg}/B}$ in the normal coordinate. These row-family
assertions use neither \textup{(G)} nor \textup{(I)}.
\end{proposition}
\begin{proof}
Write $W(s)=1-\cos s$. The rescaled energy
$\mathcal F=\ell\sigma_m/\sqrt{A_0 B}$ equals
$m\delta(f)/\epsilon+\epsilon\sum_tW(\arg h_t)$ by the exact coupling.
Bounded $\mathcal F$ implies $\sum_tJ_t^2=O(\epsilon)$ by
Proposition~\ref{prop:phase-comparison} and the arc--chord bound.
Lift $h_t=e^{i\eta_t}$ with $\eta_{t+1}-\eta_t=J_t$, extending
$\eta_{t+m}=\eta_t+2\pi d$. In the cosine series used to prove
Proposition~\ref{prop:sharp-phase-coefficient}, each double difference
of the phase of $f$ is, modulo $2\pi$, a signed rectangular sum of
$n|r|$ translates of $J$. For $r>0$ it equals
$\sum_{i=0}^{r-1}\sum_{j=0}^{n-1}J_{t-i+j}$, with reversed sign
and a shifted index for $r<0$. Taylor's inequality and the
finite absolute Gaussian moments of $a_{nr}$ give
$m\delta(f)=\mathcal Q(J)+O(\|J\|_\infty^2\sum_tJ_t^2)
=\mathcal Q(J)+O(\epsilon^2)$. The quadratic term uses the
unnormalized squared sequence norm and has Fourier multiplier
\[
 M(x)=\sum_{n,r}a_{nr}|S_n(x)S_{|r|}(x)|^2,\qquad
 S_j(x)=\sum_{l=0}^{j-1}e^{2\pi ilx},\quad S_0=0 .
\]
In particular $M(0)=D$ by \eqref{eq:phase-profile-limit}.
Linearizing Proposition~\ref{prop:phase-comparison} on each nonconstant
real Fourier mode and canceling its squared second-difference
multiplier gives $M(x)\ge Pq^2>0$ at each nonintegral rational
frequency, with the constants $P,q$ of that proposition. Continuity
extends the lower bound to all $x$.

Linearly interpolate $\eta_t$ on mesh $\epsilon$ in $[0,m\epsilon]$
and average $k=\lfloor\epsilon^{-1/2}\rfloor$ consecutive translates
of this lift to obtain $\widetilde\eta$ of the same degree. The
averaged derivative has multiplier $S_k/k$ on the increments. Its
modulus is at most one, and at most $(2k\,\dist(x,\Z))^{-1}$ away
from integers. By continuity at zero and the uniform positive lower
bound away from zero, $M(x)\ge(D-o(1))|S_k(x)/k|^2$ uniformly.
Parseval gives $\mathcal Q(J)/\epsilon\ge(D-o(1))\int|\widetilde\eta'|^2$.
The $L^2$ difference of $\widetilde\eta$ from the piecewise constant
lift is at most $(k+1)\epsilon\|\eta'\|_2=o(1)$ since
$\|\eta'\|_2^2=\sum J_t^2/\epsilon=O(1)$. Lipschitz continuity
of $\sqrt W$ and boundedness of the potential term then give
$|\epsilon\sum_t W(\eta_t)-\int W(\widetilde\eta)|=o(1)$ even on the
growing intervals. Thus
\[
 \mathcal F\ge\int_0^{m\epsilon}
 [D|\widetilde\eta'|^2+W(\widetilde\eta)]\,dx-o(1)
 \ge 2\sqrt D\,|d|\int_0^{2\pi}\sqrt{W(s)}\,ds-o(1).
\]
The last integral equals $4\sqrt2$.

For recovery take $p(x)=4\arctan\exp(x/\sqrt{2D})$,
which solves $\sqrt D\,p'=\sqrt{W(p)}$. Smoothly cut its exponentially
decaying tails to their limiting constants. Place $|d|$ such transitions
with the required sign in $[0,m\epsilon]$, giving a profile $p_d$,
and sample it on the mesh. Rotating all ratios by at most $\pi/m$
enforces $\prod_t h_t=1$, so they integrate to a periodic $f$ with
the same degree. This changes the square root of the potential
density by $O(\sqrt{m\epsilon}/m)$ in $L^2$. For each fixed $n,r$
the rectangular increment sum has squared norm divided by $\epsilon$
tending to $n^2r^2\int|p_d'|^2$, and bounded by the same expression
by Cauchy--Schwarz. Gaussian domination and Riemann sums give the
matching energy after the cutoffs recede. Each row advances the normal
coordinate by $1/\ell$, so $x$ equals $\epsilon\ell$ times the normal
distance. This gives the stated tail length. The crystals on both
sides have the same orientation, with a winding of the registry by
one lattice period per slip.
\end{proof}

\subsection{Static response to displaced vortices and to a density grating}
\label{subsec:forced-response}

Consider a rectangular torus of width $W=2h/\ell$ and length
$L=m\ell$, $h,m\in\N$, with the phases for which the triangular
zeros are $A$. At fixed mean density $\bar n>0$ the physical contact
energy is $E=(g/2)\int_Q|\Psi|^4$, $g>0$. Prescribe the $m$
zeros on the internal row through the origin to be
\[
 (i\ell,0)+d\,e\cos(Ki\ell),\quad 0\le i<m,\qquad
 K=2\pi p,\quad p=j/L,\quad 0<p<1/(2\ell),
\]
where $e=(e_x,e_y)$ is a real unit vector and $j$ a positive integer.
Let $E(d)$ be the minimum on the local branch through this crystal
with all other vortices free, and $C_2=g\bar n^2\kappa_\triangle/(8\pi^2)$.
Taking $d\to0$ at each fixed cell first, put
$\mathcal S=\lim_{d\to0}[E(d)-E(0)]/(Ld^2)$.

\begin{proposition}\label{prop:row-response}
As $p\downarrow0$, if $Wp\to\infty$ then $\mathcal S/(2C_2K)\to1$.
For $e=(1,0)$, the derivative of the displacement of a vortex
at $(x,y)\in A$ with respect to $d$ at zero is
\[
 e^{-|Ky|}\big((1-|Ky|)\cos(Kx),\,Ky\sin(Kx)\big)+o(1)
\]
uniformly for $Ky$ in bounded sets. If instead $Wp\to c\in(0,\infty)$
and $\alpha=\pi c$, the limiting value of $\mathcal S/(2C_2K)$ is
\[
 \frac{e_x^2}{\coth\alpha-\alpha/\sinh^2\alpha}
 +\frac{e_y^2}{\coth\alpha+\alpha/\sinh^2\alpha}.
\]
\end{proposition}
\begin{proof}
Use the mean-density-one reference $U=e^{-\pi|z|^2/2}F$ with
$F(0)=0$. In direction $T_t U$ the zero derivative at the origin is
$D_t=-U(-t)/F'(0)=t+O(|t|^2)$ in complex notation. At another
site $a\in A$ it acquires the character $e^{2\pi i q\cdot a}$
for $t=-Jq$ by \eqref{eq:torus-weyl-law}.
At the positive horizontal frequency write
$q=(p,\eta)$, $\eta\in W^{-1}\Z\cap[-\ell/2,\ell/2)$.
With tangent coefficients $z=(c_t,\overline{c_{-t}})$ in the
translate basis, the positive-frequency coefficient of the real
two-component displacement is $B_tz$, where
\[
 B_t=\tfrac12\begin{pmatrix}
 D_t&\overline{D_{-t}}\\ D_t/i&-\overline{D_{-t}}/i
 \end{pmatrix}.
\]
The pair quadratic form from \eqref{eq:cell-symbol} has matrix $M_t$
with diagonal $4S(t)-2\ThetaTri$ and off-diagonals
$2C(t),2\overline{C(t)}$ in this order. The constraint is
$\sum_\eta B_tz=e/2$. All other horizontal sectors minimize at zero.
Completing the square gives
\[
 \mathcal S=\frac{g\bar n^2 W}{2}\,(e/2)^*G_p^{-1}(e/2),\qquad
 G_p=\sum_\eta B_tM_t^{-1}B_t^* .
\]
In each horizontal character there is a nonzero $t$ modulo $A$
with $D_t\ne0$ (for the constant character use a vertical mode).
The complex row-zero map is therefore onto at the tangent level.
After quotienting by constant phase the fixed-cell Hessian is positive,
so the implicit function theorem lifts the constrained quadratic
minimum to the local branch.

Near zero, $C(t)=e^{-\pi|t|^2}(\ThetaTri+O(|t|^6))$ and
$L_-(t)=\kappa_\triangle|t|^4+O(|t|^6)$. The soft unit eigenvector
is $(1,-1)/\sqrt2+O(|t|^6)$ and the other eigenvalue stays positive.
Consequently, uniformly in direction,
\[
 B_tM_t^{-1}B_t^*
 =\frac{(Jq)(Jq)^T}{2\kappa_\triangle |q|^4}+O(|q|^{-1}).
\]
Away from the zero coset the blocks are bounded by
\eqref{eq:cell-symbol-gap}. Summing the error and dividing by $W$
costs $O(1+\log(1/p)+(Wp)^{-1})$. For $Wp\to\infty$ the scaled
sum is a Riemann sum in $\eta/p$ and gives
$G_p/W=(\pi/(4\kappa_\triangle p))(I+o(1))$.
The two diagonal integrals reduce to
$\int_{\R}(1+v^2)^{-2}dv
=\int_{\R}v^2(1+v^2)^{-2}dv=\pi/2$.
For $Wp\to c$ retain the mesh $1/c$ and differentiate
$\sum_{n\in\Z}(n^2+c^2)^{-1}=\pi\coth(\pi c)/c$ to obtain the two
stated factors. For a row at height $y$, multiply the summands of
$G_p$ by $e^{2\pi i\eta y}$ and apply the resulting matrix to
$G_p^{-1}e/2$. The inverse Fourier transform of
$(p^2+\eta^2)^{-1}$ is $\pi e^{-2\pi p|y|}/p$, and differentiation in
$p$ and $y$ evaluates the profile. The scaled integrands have common
integrable majorants, giving the asserted uniformity.
\end{proof}

A density probe has a different coupling. Apply
$-V_s\cos(2\pi(G+q)\cdot x+\phi)$ with $0\ne G\in A^*$ and
$q\in\Lambda^*$ small, $2Jq\notin A$. Let $d_\perp$ denote the
peak amplitude of the Fourier component of the vortex displacement at
$q$ along $e=-Jq/|q|$. On the local stationary branch, along a fixed
direction with $G\cdot e\ne0$,
\[
 \lim_{|q|\to0}(2\pi |q|)^2
  \left.\frac{d\,d_\perp}{dV_s}\right|_{0^+}
   =\frac{\pi\bar n}{C_2}e^{-\pi|G|^2/2}|G\cdot e|.
\]
Indeed, writing $t=-Jq$ and $\xi=\pi q\wedge G$, the form factor gives
the linear density coefficient, up to the common bulk phase, as
$e^{-\pi|G+q|^2/2}(e^{i\xi}c_t+e^{-i\xi}\overline{c_{-t}})$.
On the soft unit eigenvector its modulus is
$\sqrt2\pi e^{-\pi|G|^2/2}|q\wedge G|+O(|q|^2)$.
If $h_s$ is the complex soft amplitude, its contact energy per area
is $g\bar n^2L_-(t)|h_s|^2/2$ to second order. Minimizing this
quadratic form against the linear probe gives $|h_s|/V_s$ equal
to the soft density coefficient's modulus divided by $g\bar n L_-(t)$
in linear response. Its vortex displacement has peak
$\sqrt2|q||h_s|(1+O(|q|))$, and the hard branch contributes $O(|q|V_s)$
at fixed $g,\bar n$. This proves the formula and exhibits its
dependence on the probe direction.

\section{Vortex order from density images}\label{sec:density-readout}

The four-row and five-row wall terminations of
Section~\ref{subsec:optical-boundary} both have seven vortices in their
outer row. Their difference is the depth at which the bulk periodicity
returns. We first give a criterion for inferring local triangular order
from a periodic density. At a wall the density varies in the normal
direction, so we retain this coordinate and resolve the tangential
Fourier modes as a function of depth.

\subsection{A finite-band criterion in the bulk}
Let $\rho=|u|^2/\langle|u|^2\rangle_Q$ on a magnetic torus, let
$r_k=\langle\rho(x)e^{-2\pi i k\cdot x}\rangle_Q$, and write
$\beta=\beta_Q(u)=\sum_{k\in\Lambda^*}|r_k|^2$.
Fix a finite set $E\subset\Lambda^*$. Suppose $m_k\le |r_k|$ are
nonnegative lower bounds on the measured amplitudes for $k\in E$, and
$B\ge\beta$ is an upper bound on the second moment of the normalized
density. For a rotation $O\in\mathrm{SO}(2)$ define
\[
 U_E(O)=2\sum_{j=1}^2\left(
 B-\sum_{k\in E}m_k^2\cos^2(\pi k\cdot Oa_j)
 \right)^{1/2}.
\]
\begin{corollary}[Triangular repeats from measured intensities]
\label{cor:diffraction-readout}
For every radius $r>0$ the mean recurrence error of
Section~\ref{subsec:local-count-and-repeat} satisfies
$H_r\le\min\{1,\min_O U_E(O)\}$. In particular, for a sequence of
pure LLL states with $\beta\to\ThetaTri$ and $\min_O U_E(O)\to0$,
the fraction of bad windows tends to zero for every fixed window radius
and tolerance as in Proposition~\ref{prop:local-vortex-count}.
The band, the orientation and the cell may vary along the sequence.
\end{corollary}
\begin{proof}
Fix $O$. In the definition of $H_r$ use this orientation at each
center. Averaging over centers and using periodicity gives at most
$\sum_j\langle|\rho(\cdot+Oa_j)-\rho|\rangle_Q$. Cauchy--Schwarz and
Parseval bound the $j$th term by
\[
 \left(4\sum_{k\in\Lambda^*}|r_k|^2
        \sin^2(\pi k\cdot Oa_j)\right)^{1/2}
 =2\left(\beta-\sum_{k\in\Lambda^*}|r_k|^2
                         \cos^2(\pi k\cdot Oa_j)\right)^{1/2}.
\]
Retaining the measured terms in the last sum proves the bound. The
matching assertion follows from the second part of
Proposition~\ref{prop:local-vortex-count}, independently of (G) and (I).
\end{proof}
For an exact triangular state with primitive lattice $L=OA$ the
nonzero density frequencies are precisely $L^*$, with
$|r_k|^2=e^{-\pi|k|^2}$ there, by the one-flux form factor. The
six shortest peaks determine $L$ up to its sixfold symmetry.
A spatial translation by $t$ multiplies $r_k$ by $e^{-2\pi i k\cdot t}$,
so the phases at two primitive reciprocal basis vectors, relative to a
reference crystal, determine $t$ modulo $L$. In the corollary the
unmeasured power is accounted for by $B$. The required moment is
that of the original density, and the sufficient test uses one
orientation across the observed cell.

\subsection{Thickness of a reconstructed edge}
Use the cylinder and length units of Section~\ref{subsec:optical-boundary}.
For a tangential period $T=4P$, $P=\sqrt3\,\ell$, and a wall at
$y=0$, define the line amplitudes $h_n$ and the powers $S_n$ averaged
over two normal bulk periods by
\[
 h_n(y)=\frac1T\int_0^T |u(x,y)|^2e^{-2\pi i nx/T}\,dx,\qquad
 S_n(y)=\frac P2\int_{y-1/P}^{y+1/P}|h_n(v)|^2\,dv .
\]
The $n=7$ mode resolves the wall-aligned rows and $n=4$ the prescribed
far crystal. A translation along the wall preserves both powers. The
depth where $S_7=S_4$ can thus be compared between terminations
without choosing a common tangential origin.

The orbital expansion in Section~\ref{subsec:optical-boundary} gives a
direct way to evaluate the powers. For $n\ge0$,
\[
 h_n(y)=\frac{\sqrt2}{T}\,e^{-\pi n^2/(2T^2)}
   \sum_{j\in\Z}c_j\overline{c_{j+n}}
   \exp\!\left[-2\pi\!\left(y-\tfrac12(y_j+y_{j+n})\right)^2\right].
\]
This follows by integrating each orbital pair in $x$ and completing
the square in $y$.

\begin{figure}[htbp]
\centering
\begin{tikzpicture}
\begin{axis}[
 width=.93\linewidth,height=5.9cm,
 xmin=1,xmax=8,ymin=-1.42,ymax=1.1,
 xtick={1,2,3,4,5,6,7,8},ytick={-1,-0.5,0,0.5,1},
 xlabel={Depth into the gas $y$},ylabel={$(S_7-S_4)/(S_7+S_4)$},
 tick label style={font=\small},label style={font=\small},
 legend style={at={(0.5,1.02)},anchor=south,font=\small,draw=none},
 legend columns=2,axis lines=left,tick align=outside,
 ]
\addplot[black!40,thin,forget plot] coordinates {(1,0)(8,0)};
\addplot[black!85,solid,thick,no marks] coordinates {
(1.0,0.98545) (1.1,0.98594) (1.2,0.98808) (1.3,0.99087) (1.4,0.99227)
(1.5,0.99093) (1.6,0.98739) (1.7,0.98408) (1.8,0.98265) (1.9,0.97829)
(2.0,0.95955) (2.1,0.92282) (2.2,0.88216) (2.3,0.85443) (2.4,0.84288)
(2.5,0.83925) (2.6,0.83216) (2.7,0.81205) (2.8,0.77603) (2.9,0.73500)
(3.0,0.71210) (3.1,0.72611) (3.2,0.77237) (3.3,0.82020) (3.4,0.83476)
(3.5,0.80922) (3.6,0.77438) (3.7,0.75997) (3.8,0.73054) (3.9,0.60355)
(4.0,0.38897) (4.1,0.18252) (4.2,0.03037) (4.3,-0.08986) (4.4,-0.23501)
(4.5,-0.44719) (4.6,-0.67928) (4.7,-0.84370) (4.8,-0.92665) (4.9,-0.95963)
(5.0,-0.96904) (5.1,-0.96982) (5.2,-0.96975) (5.3,-0.97172) (5.4,-0.97607)
(5.5,-0.98205) (5.6,-0.98801) (5.7,-0.99237) (5.8,-0.99479) (5.9,-0.99582)
(6.0,-0.99617) (6.1,-0.99632) (6.2,-0.99661) (6.3,-0.99713) (6.4,-0.99778)
(6.5,-0.99834) (6.6,-0.99863) (6.7,-0.99863) (6.8,-0.99847) (6.9,-0.99827)
(7.0,-0.99814) (7.1,-0.99809) (7.2,-0.99808) (7.3,-0.99808) (7.4,-0.99809)
(7.5,-0.99811) (7.6,-0.99815) (7.7,-0.99823) (7.8,-0.99835) (7.9,-0.99852)
(8.0,-0.99870)
};
\addlegendentry{Four aligned rows}
\addplot[black!75,dashed,thick,no marks] coordinates {
(1.0,0.99678) (1.1,0.99427) (1.2,0.99109) (1.3,0.98875) (1.4,0.98807)
(1.5,0.98831) (1.6,0.98822) (1.7,0.98692) (1.8,0.98453) (1.9,0.98226)
(2.0,0.98176) (2.1,0.98384) (2.2,0.98754) (2.3,0.99045) (2.4,0.99053)
(2.5,0.98756) (2.6,0.98351) (2.7,0.98121) (2.8,0.97939) (2.9,0.96819)
(3.0,0.93809) (3.1,0.89616) (3.2,0.86110) (3.3,0.84284) (3.4,0.83698)
(3.5,0.83247) (3.6,0.81820) (3.7,0.78726) (3.8,0.74429) (3.9,0.70937)
(4.0,0.70646) (4.1,0.74230) (4.2,0.79510) (4.3,0.82693) (4.4,0.81561)
(4.5,0.77850) (4.6,0.75436) (4.7,0.74099) (4.8,0.66224) (4.9,0.47505)
(5.0,0.25630) (5.1,0.08234) (5.2,-0.04496) (5.3,-0.17219) (5.4,-0.35605)
(5.5,-0.59075) (5.6,-0.78835) (5.7,-0.90091) (5.8,-0.95011) (5.9,-0.96679)
(6.0,-0.96984) (6.1,-0.96951) (6.2,-0.97041) (6.3,-0.97369) (6.4,-0.97905)
(6.5,-0.98522) (6.6,-0.99040) (6.7,-0.99365) (6.8,-0.99523) (6.9,-0.99584)
(7.0,-0.99608) (7.1,-0.99634) (7.2,-0.99681) (7.3,-0.99748) (7.4,-0.99816)
(7.5,-0.99862) (7.6,-0.99877) (7.7,-0.99867) (7.8,-0.99848) (7.9,-0.99832)
(8.0,-0.99823)
};
\addlegendentry{Five aligned rows}
\addplot[only marks,mark=*,mark size=1.8pt,black!85,forget plot]
 coordinates {(4.22434,0)};
\addplot[only marks,mark=o,mark size=2pt,black!75,forget plot]
 coordinates {(5.16217,0)};
\addplot[black!85,thick,mark=|,mark size=2.4pt,forget plot]
 coordinates {(3.737,-1.15)(5.018,-1.15)};
\addplot[black!75,dashed,thick,mark=|,mark size=2.4pt,forget plot]
 coordinates {(4.675,-1.31)(5.959,-1.31)};
\end{axis}
\end{tikzpicture}
\caption{Change from edge to bulk periodicity in two computed profiles
at $w=0.09$. Positive contrast means the mode with seven repeats
over the circumference $T$ has greater power. Dots mark equal power in the two modes.
The segments below the curves give the depth ranges of vortices with
five or seven Delaunay neighbors, using the same line styles.}
\label{fig:edge-power-depth}
\end{figure}
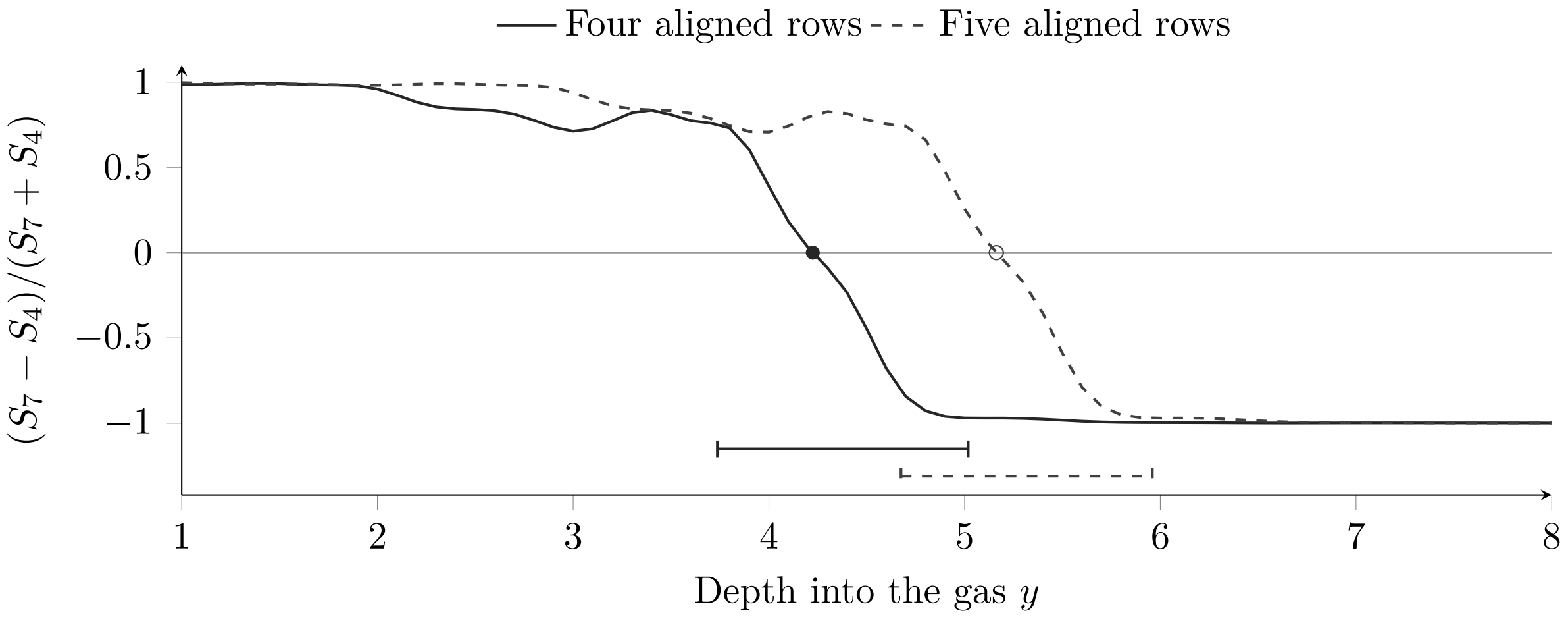

Figure~\ref{fig:edge-power-depth} shows the two profiles at logistic
width $w=0.09$ and relaxation depth $H=22$. For the four- and five-row
terminations the equal-power depths are respectively
\(4.224\) and \(5.162\), a shift of \(0.938\).
Both depths agree to the displayed precision under 32- and 64-point
Gauss--Legendre integration of $S_n$ followed by bisection.
An independent estimate uses the vortex positions. Phase winding and
refinement of the zeros give four sites of Delaunay degree five and
four of degree seven on each branch in $1.48<y<12$, with periodic
neighbors along the wall. Their normal coordinates span
$[3.737,5.018]$ and $[4.675,5.959]$, respectively. Matching those
eight sites by degree and allowing a common translation gives a normal
shift of $0.940$ and a root-mean-square residual of $0.0022$.
Both measurements locate the change in layer thickness at about one
aligned row spacing ($1/\ell\simeq0.931$) for these two computed profiles.

\subsection{Optical resolution and surface work}
For a density image blurred by an isotropic Gaussian of standard
deviation $s$, let $I_n(y)$ be its $n$th tangential coefficient in
the same convention as $h_n$. With
$G_s(y)=(2\pi s^2)^{-1/2}e^{-y^2/(2s^2)}$, separation of the two
Cartesian coordinates gives the exact transfer formula
\[
 I_n(y)=e^{-2\pi^2s^2n^2/T^2}(G_s*h_n)(y),\qquad
 A_n(y)=\frac{|I_n(y)|}{I_0(y)} .
\]
Here $I_0$ is the local line-averaged intensity. The normal convolution
acts on the complex coefficient before taking its modulus. This
matters where the crystal changes with depth.

Table~\ref{tab:wall-image-transfer} gives a numerical example for
the five-row termination at a sharp step ($w=0$, $H=14$).
Physical lengths are obtained by multiplying the area-one coordinates
by $\sqrt{2\pi}\,\ell_B$, where $\ell_B$ is the magnetic length.
We use the optical calibration $s_{\rm phys}=0.670\,\mu{\rm m}$ and
$\ell_B=1.6\,\mu{\rm m}$ reported by Yao et al.~\cite{yao-edge}.
The wavelengths of the two signals are then $4.27$ and
$7.46\,\mu{\rm m}$, respectively. They can be tested at their physical
wavelengths in a field of view of different length.
\begin{table}[H]
\centering\small
\begin{tabular}{@{}c rr rr@{}}
\toprule
 & \multicolumn{2}{c}{Ideal density} & \multicolumn{2}{c}{Blurred density}\\
\cmidrule(lr){2-3}\cmidrule(l){4-5}
Depth $y_{\rm phys}/\ell_B$ & $A_7$ & $A_4$ & $A_7$ & $A_4$\\
\midrule
2.51  & 0.4964 & 0.0134 & 0.2100 & 0.0069\\
15.04 & 0.0364 & 0.2805 & 0.0199 & 0.1331\\
\bottomrule
\end{tabular}
\caption{Calculated density amplitudes for one sharp-wall profile.
Each entry is normalized by the mean intensity at the same depth
and resolution.}\label{tab:wall-image-transfer}
\end{table}
The ordering reverses between the two depths even after blur. The
smaller blurred amplitude gap is $0.1132$, so absolute errors at most
$0.056$ in each normalized amplitude preserve both orderings. This
is a tolerance for the computed profile. The experiment of
\cite{yao-edge} supplies the optical calibration and studied
chiral transport. Testing the static prediction requires a crystalline
bulk in the contact-interaction LLL regime.

Line-averaged densities also give an energetic test with no vortex
assignment. For two differentiable stationary branches $i,j$ with
free normal registry, use the same dividing line and bulk pressure
$P_b$ as in Proposition~\ref{prop:optical-wall}. At fixed barrier
height define the centroid of the normal force on branch $i$ by
\[
 Y_i(w)=P_b^{-1}\int_{\R}y[-V_w'(y)]\,\rho_{{\rm w},i}(y)\,dy .
\]
The pressure identity normalizes the force to $P_b$. Integrating
the work identity of that proposition along the two branches gives
\[
 (\sigma_i-\sigma_j)(w_2)-(\sigma_i-\sigma_j)(w_1)
   =P_b\int_{w_1}^{w_2}\!\bigl[Y_i(w)-Y_j(w)\bigr]\,\frac{dw}{w}
   \qquad(0<w_1<w_2).
\]
For example, at $w=0.096456$ and $H=22$ the four-row and primitive
terminations of the \emph{same} $30^\circ$ bulk meet. Direct density
integration gives $Y_{\rm four}-Y_{\rm primitive}\simeq0.00697$ in
area-one length units, or $d(\sigma_{\rm four}-\sigma_{\rm primitive})/dw
\simeq0.0419$ in the units of Section~\ref{subsec:optical-boundary}.
One reference value fixes the absolute energy difference. The force
centroids then measure its change as the wall is softened.

\clearpage
\appendix

\section{Omitted proofs}\label{app:omitted-proofs}

\subsection{Proof of Proposition~\ref{prop:dimension}}\label{app:proof-dimension}

\begin{appendixproof}
Write the lattice as $\Lambda=d_1\Z+d_2\Z$ with the oriented basis
$(d_1,d_2)$ in complex coordinates. Write $\tau_{d_j}=e^{i\theta_j}$
as in the discussion following \eqref{eq:torus-cocycle}.
For $u(z)=e^{-\pi|z|^2/2}F(z)$, the boundary rule \eqref{eq:boundary} becomes
\[
 F(z+\lambda)=\tau_\lambda^{-1}
               e^{\pi z\bar\lambda+\pi|\lambda|^2/2}F(z).
\]
To expand along the first lattice direction, set $\zeta=z/d_1$.
The two period shifts become $\zeta\mapsto\zeta+1$ and
$\zeta\mapsto\zeta+\omega$, where $\omega=d_2/d_1$ and
$|d_1|^2\operatorname{Im}\omega=d_1\wedge d_2=N$. To cancel the multiplier
for the first shift, define
\[
 H(\zeta)=e^{i\theta_1\zeta-\pi|d_1|^2\zeta^2/2}F(d_1\zeta).
\]
Applying the boundary rule for $F$ in the two basis directions gives
\[
 \begin{aligned}
 H(\zeta+1)&=H(\zeta),\\
 H(\zeta+\omega)&=e^{-i\theta_2+i\theta_1\omega}
                  e^{-2\pi iN\zeta-\pi iN\omega}H(\zeta).
 \end{aligned}
\]
The first identity lets us regard $H$ as a holomorphic function of
$e^{2\pi i\zeta}$ on $\C\setminus\{0\}$ and expand it as a Laurent series
$\sum_{n\in\Z}c_ne^{2\pi in\zeta}$. In the second identity, the factor
$e^{-2\pi iN\zeta}$ shifts the Fourier index by $-N$. Comparing the
coefficients of $e^{2\pi in\zeta}$ gives
\[
 c_{n+N}=e^{i\theta_2-i\theta_1\omega+\pi i\omega(2n+N)}c_n.
\]
Thus each residue class modulo $N$ has one initial coefficient.
Iterating the recurrence in both directions gives
\[
 c_{r+kN}=c_r\exp\!\big[ik\theta_2-ik\theta_1\omega
                         +\pi i\omega(2rk+Nk^2)\big]
       \qquad(0\le r<N,\ k\in\Z).
\]
Conversely, choose $c_0,\ldots,c_{N-1}$ arbitrarily. On each compact subset
of the $\zeta$-plane, the absolute values of the series terms are bounded
by $C e^{-\pi N(\operatorname{Im}\omega)k^2+C|k|}$ for some $C>0$.
The series therefore converges locally uniformly to an
entire function satisfying both shift identities. Recovering $F$ and $u$
then gives the two prescribed boundary phases and hence, by
\eqref{eq:torus-cocycle}, the boundary rule for the whole lattice.
The $N$ initial coefficients thus parametrize $\LLL_{\Lambda,\tau}$
linearly and uniquely.
\end{appendixproof}

\subsection{Proof of Lemma~\ref{lem:projection-error}}\label{app:proof-projection-error}

\begin{appendixproof}
Use $\partial_{\bar w}(z-w)^{-1}=-\pi\delta_z$ and
$\partial_{\bar w}K(z,w)=(\pi z-\pi w/2)K(z,w)$.
Integration by parts against $\partial_{\bar w}v$ gives the point
mass $v(z)$; the derivative of $K$ and the $\pi wv/2$ term in
$\DD v$ together give $-\int K(z,w)v(w)\,d^2w$.
For instance, first insert a smooth radial cutoff equal to one on
$B_M$ and zero outside $B_{2M}$ with derivative bounded by $C/M$,
then let $M\to\infty$. The kernel decays as a Gaussian, $|v|$ and
$|\DD v|$ are periodic and bounded, and $1/|z-w|$ is locally
integrable. With $H(x)=e^{-\pi|x|^2/2}/(\pi|x|)$ for $x\ne0$,
the pointwise majorant is
$\int_{\R^2} H(z-w)|\DD v(w)|\,d^2w$.
Periodizing $H$ preserves its integral
$2\int_0^\infty e^{-\pi r^2/2}\,dr=\sqrt2$ on the cell.
Young's inequality proves the $L^4$ bound.
\end{appendixproof}

\subsection{Proof of Lemma~\ref{lem:rig-tangent-hyperbolic}}\label{app:proof-rig-tangent-hyperbolic}

\begin{appendixproof}
Conjugation by $W_{X,Y}$ changes each Weyl coefficient only by a
phase. Translating by $-a$ moves the coset to zero; multiplying the
coordinate at $s$ by $e^{-2\pi i c s/p^n}$ then cancels its character.
If $r=0$, $f$ is constant.
Write $w_t=z_tb+y_t$, $y_t\perp b$.  For each unit $X$, the
linearized Fourier condition makes
\[
 D_X(t)=|w_{t+X}\rangle\langle b|+|b\rangle\langle w_t|
\]
constant in $t$, after dropping a common normalization factor.
The off-diagonal blocks relative to $\mathbb Cb\oplus b^\perp$
make $y_t$ constant.  The scalar block makes
$z_{t+X}+\overline{z_t}$ constant.  For nonzero Fourier index $k$,
set $\widehat z(k)=d^{-1}\sum_t z_t e^{-2\pi i kt/d}$, $d=p^n$.
The units $X=1,2$ yield
\[
 \zeta^k\widehat z(k)+\overline{\widehat z(-k)}=0,
 \qquad
 \zeta^{2k}\widehat z(k)+\overline{\widehat z(-k)}=0,
 \qquad \zeta=e^{2\pi i/p^n}.
\]
Their difference forces $\widehat z(k)=0$, so $z_t$ is constant
and $w=f\otimes b'$.

For $r\ge1$, $v$ occupies one residue class modulo $p$.  For a unit
$X$, the sequence
$D_X(t)=|w_{t+X}\rangle\langle v_t|+|v_{t+X}\rangle\langle w_t|$
is again constant.  Since $p>2$, some residue of $t$ places both
$t,t+X$ outside that class; thus its constant value is zero.
Fix $t_0$ with $v_{t_0}\ne0$.  For every $s$ outside the class,
$X=s-t_0$ is a unit and $D_X(t_0)=0$ gives $w_s=0$.
Compress both vectors to the class.  The condition reduces modulo
$p^{n-1}$ exactly as in Lemma~\ref{lem:rig-hyperbolic}, with comb
parameter $r-1$.  Induction, with the trivial case $n=0$, finishes
the proof.
\end{appendixproof}

\subsection{A uniform lower bound for the Bloch symbol}\label{app:cell-certificate}

We verify \eqref{eq:cell-symbol-gap} for the two lattice sums
in \eqref{eq:cell-symbol}. Write $\ell=(2/\sqrt3)^{1/2}$ and
$M_j=\sum_{a\in A}|a|^j e^{-\pi |a|^2}$.
Take $a=\ell(p+qe^{i\pi/3})$, and set $j=\max(|p|,|q|,|p+q|)$.
For $j\ge1$ there are $6j$ sites and
$\sqrt3\,\ell j/2\le |a|\le\ell j$, by extremizing $p^2+pq+q^2$
on the six sides. Write $r=|t|$. At $r=0$, $L_-(0)=0$. For $0<r\le1/4$ the degree-six lower
Taylor bound for cosine on the real axis and
$e^{-u}\le1-u+u^2/2$ for $u\ge0$ give
\[
 \frac{L_-(t)}{r^4}\ge
 \kappa_\triangle-r^2\left(\frac{4(2\pi)^6 M_6}{720}+2B_6\right),\qquad
 B_6=\sum_a g_1(a)
 \left(\frac{z_a^6}{6!}+\frac{z_a^{12}e^{z_a/4}}{4^6\,12!}\right),
 \quad z_a=2\pi|a|.
\]
Indeed the degrees between six and twelve in the complex exponential
sum vanish, giving $|C(t)|\le e^{-\pi r^2}(\ThetaTri+B_6r^6)$.
For the exterior use the Hermitian matrix with diagonal
$4S-2\ThetaTri$ and off-diagonal entries $2C,2\bar C$. On $r<0.7$
the operator norm of either pure coordinate second derivative is bounded by the following expression, where $y_+=\max(y,0)$:
\[
 4(2\pi)^2 M_2+2\sum_a
 \bigl(4\pi^2(|a|+0.7)^2+2\pi\bigr)e^{-\pi(|a|-0.7)_+^2}.
\]
This follows by twice differentiating the cosine sum and the complex
shifted Gaussian. For example, the $x$ logarithmic derivative of the
latter has modulus at most $2\pi(|a|+0.7)$. For each positive sum
above, including the moments and $\ThetaTri$, the contribution of
ring $j\ge13$ is at most $6j(10j)^{12}\exp(3j-2j^2)$ by the length
bounds: for $j\ge13$, $0.9j\le |a|\le1.1j$ gives
$2\pi |a|/4<2j$ and $\pi(|a|-0.7)^2>2j^2$.
The first such term is less than $10^{-60}$ and the successive
ratios are less than $1/2$. Summing $j\le12$ by outward rounding and
adding $[0,10^{-12}]$ to each positive sum gives
\[
 9.40619719473<\kappa_\triangle<9.40619719484,\qquad
 \kappa_\triangle-\tfrac1{16}\bigl(4(2\pi)^6M_6/720+2B_6\bigr)>1.37658 .
\]
The same calculation gives $\ThetaTri<1.160$ and a second derivative
bound of $1200$.

By rotation and reflection it suffices to check the sector
$0\le\arg t\le\pi/6$. The Voronoi inequalities against the two nearest neighbors
$a_1,a_2$ imply $x\le\ell/2$ and, within this sector,
$y\le x/\sqrt3\le\ell/(2\sqrt3)$. Thus the sector in the hexagon lies in
$[0,139/256]\times[0,80/256]$, where $r<0.7$. Use squares of side
$1/256$. Every vertex of a square meeting $r\ge1/4$ has $r\ge1/4-\sqrt2/256>0.244$.
The following finite test proves that the matrix exceeds $I/100$
at the 8209 grid vertices with $r\ge0.244$.

Truncate $S$ (in its cosine representation) and $C$ at $j\le4$
(61 sites). The tails have absolute value less than $10^{-10}$
by summing $6j e^{-2(j-1)^2}$ for $j\ge5$. At each site factor the
complex summand into its $x$ and $y$ parts, each a Gaussian times a
unit phase. For $S$ take the real part and use the unshifted Gaussian.
For every scalar component choose an integer $q$, $|q|\le D=2^{26}$,
and enclose that component in $[(q-1)/D,(q+1)/D]$ by interval arithmetic.
Multiply and add the rounded factors as integers with common denominator
$D^2$. All intermediate numerators have modulus at most $122 D^2<2^{63}$.
Each final real component has error at most $4\cdot61/D+10^{-10}
<e=10^{-5}$. With tildes denoting these rational grid values, the
two exact rational tests at every retained vertex are
\[
 b_0=4(\widetilde S-e)-2(1.160)-1/100>0,\qquad
 b_0^2>4\bigl[(|\operatorname{Re}\widetilde C|+e)^2+
                   (|\operatorname{Im}\widetilde C|+e)^2\bigr].
\]
For any unit vector, linear interpolation of its matrix quadratic form
has error at most $1200/(8\cdot256^2)$ in either coordinate. Two
successive interpolations therefore give
$L_-\ge 1/100-1200/(4\cdot256^2)=2221/409600>0.7^4/100$ throughout
the exterior. Together with the interior bound this proves
\eqref{eq:cell-symbol-gap}.

\subsubsection*{Finite arithmetic for the symbol bound}

Here are the interval operations, finite sums and integer tests used
above. They specify the calculation using integer arithmetic only.
Put $B=2^{192}$. An interval is a pair of integers $[l,u]$ denoting
$[l/B,u/B]$. Round each lower endpoint down and each upper endpoint
up to the nearest multiple of $1/B$. Addition and subtraction take
the extreme endpoint sums and differences; multiplication takes the
minimum and maximum of the four endpoint products. For division by
a positive integer divide both endpoints before rounding. For a
positive interval, reciprocation sends $[l,u]$ to
$[\lfloor B^2/u\rfloor,\lceil B^2/l\rceil]$. Take powers as the range
of $x^n$ on the interval (include zero when necessary).
Square root on a nonnegative interval sends its endpoints to
$\lfloor\sqrt{Bl}\rfloor$ and $\lceil\sqrt{Bu}\rceil$.
Thus every operation encloses its exact real value.

For $\pi$ use $\pi=16\arctan(1/5)-4\arctan(1/239)$. For $q=5,239$
the exact rational lower and upper endpoints for $\arctan(1/q)$
before rounding are
\[
 d_q=\sum_{j=0}^{49}\frac{(-1)^j}{(2j+1)q^{2j+1}},\qquad
 d_q+\frac1{101q^{101}} .
\]
These bounds follow from the alternating series; the tangent addition
formula gives the identity for $\pi$. For an interval argument $x$ of
an exponential or trigonometric function, halve with outward rounding
until the resulting interval $y$ is in $[-1/8,1/8]$. Starting with
$t_0=1$, compute $t_j=t_{j-1}y/j$ through $j=40$. Enclose $e^y$
by $\sum_{j=0}^{40}t_j+[-1/B,1/B]$ in real units. For cosine and
sine take, respectively, the real and imaginary sums of
$\sum_{j=0}^{40}i^jt_j$, adding the same error to each.
Taylor's remainder in each case is at most $2(1/8)^{41}/41!<1/B$.
Undo each halving by squaring for the exponential or by the pair
$(c,s)\mapsto(c^2-s^2,2cs)$ for cosine and sine. This construction
uses an inclusion for every argument in the input interval.

For the inner estimates, enumerate the integer pairs
\[
 \mathcal A_d=\{(p,q)\in\Z^2:\max(|p|,|q|,|p+q|)\le d\},
 \qquad (X,Y)=\bigl(\ell(p+q/2),\,\ell\sqrt3\,q/2\bigr).
\]
Use $d=12$ and $r_a=(X^2+Y^2)^{1/2}$. For $j=0,2,4,6$ sum
$r_a^j e^{-\pi r_a^2}$ for $M_j$ (so $M_0=\ThetaTri$).
For $B_6$ and the second sum in the derivative bound use the
summands displayed above with $|a|=r_a$. Add $[0,10^{-12}]$ to each
of these six sums for the omitted rings. Substitution gives the
following outward bounds; the last two rows require only one endpoint.
\[
\begin{array}{lc}
 \text{quantity} & \text{enclosure or bound}\\ \hline
 \ThetaTri & [1.159595266963,\,1.159595266966]\\
 \kappa_\triangle & [9.40619719473,\,9.40619719484]\\
 \kappa_\triangle-\bigl(4(2\pi)^6M_6/720+2B_6\bigr)/16 & >1.37658\\
 \text{upper bound for the matrix second derivatives} & <1140.380
\end{array}
\]

For completeness we give the factors and the accumulated integer
tests for the outer region. Write $D_0=2^{26}$. To encode a scalar
component with interval $[l,u]$, take
\[
 q_0=\left\lfloor\frac{(l+u)D_0+B}{2B}\right\rfloor,\qquad
 |q_0|\le D_0,\qquad
 (q_0-1)B\le D_0 l\le D_0u\le(q_0+1)B.
\]
The two inequalities are checked for each scalar component. Encode
a complex number by applying this rule independently to its real
and imaginary parts. At a vertex $t=(x,y)=(i_x/256,i_y/256)$ define the
following two complex pairs of factors, indexed by $\nu=0,1$ and
$(p,q)\in\mathcal A_4$:
\[
 E_x^\nu=e^{-\pi(X+\nu x)^2}
                 \bigl(\cos(2\pi Yx)-i\sin(2\pi Yx)\bigr),\qquad
 E_y^\nu=e^{-\pi(Y+\nu y)^2}
                 \bigl(\cos(2\pi Xy)+i\sin(2\pi Xy)\bigr).
\]
If the encodings are $(u,v)$ and $(w,z)$, add $(uw-vz,uz+vw)$ to
two integer accumulators initially zero for this value of $\nu$.
After all 61 terms divide by $D_0^2$. Use the first real accumulator
for $\widetilde S$ and the second complex pair for $\widetilde C$.
The phases multiply to $\exp(2\pi i\,a\wedge t)$. Each real part
or imaginary part of one product has error at most $4/D_0$, using
the component bounds by one for the exact and encoded factors.

The table gives the counts and integer minima over the four indicated
index ranges. For each successive $i_x$ in a row and each integer
$0\le i_y\le80$, keep the vertex exactly if
$10^6(i_x^2+i_y^2)\ge(256\cdot244)^2$. Let $b_0$ be as in the grid
test above, let $e=10^{-5}$, and put
\[
 E_0=b_0^2-4\{(|\Re\widetilde C|+e)^2+
                      (|\Im\widetilde C|+e)^2\}.
\]
All operations on the accumulators after division by $D_0^2$ in
this test are exact rational operations.
\[
\begin{array}{crrr}
 i_x & \#(i_x,i_y)&\min\lfloor10^5 b_0\rfloor&
                        \min\lfloor10^5 E_0\rfloor\\ \hline
 0,\ldots,34 &745&171021&5057\\
 35,\ldots,69&1794&155955&5190\\
 70,\ldots,104&2835&140985&8621\\
 105,\ldots,139&2835&135146&26356
\end{array}
\]
Positivity of the last two columns gives both required strict
inequalities at all $8209$ vertices.

\section{A defect bound for spherical logarithmic energy}\label{app:sphere}

Let $X=(x_1,\ldots,x_N)$ consist of distinct points of the unit sphere
$S^2=\{x\in\R^3:|x|=1\}$, with $N\ge2$. Use Euclidean chord distance for the
ordered logarithmic energy
\[
 H_N(X)=-\sum_{i\ne j}\log|x_i-x_j|,\quad
 H_N^*=\min_X H_N(X),\quad \Delta_N=(H_N(X)-H_N^*)/N.
\]
Angular distance $d_g$ gives the Voronoi cell
$V_i=\{x\in S^2:d_g(x,x_i)\le d_g(x,x_j)\ \text{for all }j\}$.
Let $D_N$ count the $V_i$ with other than six positive-length edges.
Put $\ell_N=\sqrt{N/(4\pi)}$, $d_{ij}=\ell_N|x_i-x_j|$,
$a=\min_{p\in A\setminus\{0\}}|p|=b^{-1/2}$ and
$\Theta_A(t)=\sum_{p\in A}e^{-\pi t|p|^2}$.

\begin{corollary}\label{cor:spherical-rate}
Suppose that for each $\beta>0$ there is a real radial
$f_\beta\in\Sch(\R^2)$ satisfying, with $g_\beta(w)=e^{-\pi\beta|w|^2}$,
\begin{equation}\label{eq:sphere-all-cal}
 f_\beta\le g_\beta,\qquad \widehat f_\beta\ge0,\qquad
 1-f_\beta(0)+\widehat f_\beta(0)=\Theta_A(\beta).
\end{equation}
The second hypothesis is a margin at specified scales. For a given set
$T\subset(0,\infty)$, require a single $c>0$ such that for every $\beta\in T$,
\begin{equation}\label{eq:sphere-short-margin}
 g_\beta(w)-f_\beta(w)\ge c(1-b|w|^2)^2
       \qquad (|w|\le a).
\end{equation}
If $T=[1,2]$ in \eqref{eq:sphere-short-margin}
then for every $N$ and $X$
\[
 D_N/N\le C\big(\Delta_N^{1/2}+N^{-1/6}\big).
\]
In particular $D_N\le C N^{5/6}$ for an exact minimizer.
If $T=\{1\}$,
the corresponding bound is $D_N/N\le C(\Delta_N^{1/4}+N^{-1/12})$.
The constants are independent of $N$ and $X$.
\end{corollary}
The all-scale calibration \eqref{eq:sphere-all-cal} is an additional
planar hypothesis. Proposition~\ref{prop:quantitative-certificate}
implies \eqref{eq:sphere-short-margin} at scale one, since the closest
positive node to $b|w|^2\in[0,1]$ is $1$.

\subsection{The finite Gaussian comparison}
Let $\sigma$ be uniform probability on $S^2$. With the self pairs
included, define for $t>0$
\begin{align*}
 G_X(t)&=\frac1N\sum_{i,j}e^{-\pi t d_{ij}^2},&
 B_N(t)&=\frac{1-e^{-Nt}}t,\\
 j_X(t)&=\frac{G_X(t)-B_N(t)-\mathbf1_{[1,\infty)}(t)}t,&
 j_A(t)&=\frac{\Theta_A(t)-t^{-1}-\mathbf1_{[1,\infty)}(t)}t .
\end{align*}
Write $J_X=\int_0^\infty j_X(t)\,dt$ and $J_A=\int_0^\infty j_A(t)\,dt$.
For fixed $x$ and uniform $y$, $|x-y|^2$ is uniform on $[0,4]$.
Thus $W_2=\int-\log|x-y|\,d\sigma(y)=\tfrac12-\log2$,
and the spherical Gaussian has constant row integral $B_N(t)/N$.
The Euclidean Gaussian is positive definite, also upon restriction to
$S^2$. Testing $\sum_i\delta_{x_i}-N\sigma$ therefore gives $G_X\ge B_N$.
The diagonal gives $G_X\ge1$. In particular $j_X\ge0$ below $1$ and
$j_X\ge-t^{-2}$ above $1$.

For a unit-area lattice $L$ define the Epstein sum
$Z_L(s)=\sum_{p\in L\setminus\{0\}}|p|^{-s}$ for $\operatorname{Re}s>2$,
continued by Gaussian Mellin transformation. Set
$C_A=Z_A'(0)+\frac12\log(4\pi)$. In these conventions the exact
identity underlying the spherical comparison of \cite{kitamura} is
\begin{equation}\label{eq:sphere-budget-id}
 \frac{J_X-J_A}{2}=
 \frac{H_N(X)-N^2W_2}{N}+\tfrac12\log N-C_A .
\end{equation}
Indeed Frullani's identity applied to the scaled chords gives
\[
 2\left(\frac{H_N(X)-N^2W_2}{N}+\log\ell_N\right)
 =\int_0^\infty [G_X(t)-1-B_N(t)+e^{-\pi t}]\,\frac{dt}{t}.
\]
The coefficient of the last Gaussian is $1$ because the ordered
off-diagonal and uniform-background masses per site are $N-1$ and $N$.
The difference between the integral on the right and $J_X$ is
$-(\gamma+\log\pi)$, where $\gamma$ is Euler's constant, by the
expansion $\Gamma(q)=q^{-1}-\gamma+O(q)$.
For the lattice, splitting the Mellin integral at $1$ and applying
Poisson summation at the lower endpoint gives near $q=0$
\[
 \pi^{-q}\Gamma(q) Z_A(2q)
       =-1/q+\int_0^\infty j_A(t)t^q\,dt .
\]
Comparison of constant terms gives $2Z_A'(0)=J_A-\gamma-\log\pi$
and proves \eqref{eq:sphere-budget-id}. All integrals defining $J_X,J_A$
converge for each distinct finite configuration and fixed lattice,
by the Taylor expansion at $0$ on the sphere and by Poisson summation
at $0$ on the lattice.

We next bound the negative part uniformly in the sites. Choose a fixed
nonnegative nonzero $\psi\in C_c^\infty(B_1(0))$ on $\R^2$.
For $0<r\le1/2$ use the northern chart
$\iota(v)=(v,\sqrt{1-|v|^2})$ with area factor
$J_{\rm cap}(v)=(1-|v|^2)^{-1/2}$. Set $\chi(\iota(v))=\psi(v/r)$ inside the cap
$|v|<r$ and $\chi=0$ elsewhere. Write
$g(v)=\psi(v/r)J_{\rm cap}(v)$ on this disk, zero off it, and
$D=\int\psi(v/r)^2 J_{\rm cap}(v)\,dv$, so $D\asymp r^2$ and
$\|\nabla g\|_2\le C_\psi$. In integrals with $\psi(v/r)$ the integrand
is understood to vanish off this disk. For $\beta=t/(1-r^2)$ let
\[
 K(x,y)=\frac{4\pi}{D}\int_{{\rm SO}(3)}
 \chi(Rx)\chi(Ry) f_\beta\big(\ell_N(\operatorname{pr}Rx-
                 \operatorname{pr}Ry)\big)\,dR ,
\]
where $\mathrm{SO}(3)=\{R\in\R^{3\times3}:R^TR=I_3,\det R=1\}$,
$I_3$ is the identity matrix, $dR$ is its Haar probability measure,
and $\operatorname{pr}(x_1,x_2,x_3)=(x_1,x_2)$ is horizontal
orthogonal projection. Its Fourier representation gives a positive
definite kernel. Rotation invariance gives a constant row integral
$b_K=\iint K\,d\sigma\,d\sigma$ and $K(x,x)=f_\beta(0)$.
Testing the same centered measure yields $N^{-1}\sum_{i,j}K(x_i,x_j)
\ge Nb_K$. Changing variables $w=\ell_N(v-v')$ gives exactly
\begin{align*}
 Nb_K&=\frac{\widehat f_\beta(0)\|g\|_2^2}{D}
 -\frac1{2D}\int f_\beta(w)\|g-g(\cdot-w/\ell_N)\|_2^2\,dw\\
 &\ge\widehat f_\beta(0)-\frac{C}{Nr^2\beta^2}.
\end{align*}
Here $\|g\|_2^2\ge D$, and the translation difference is at most
$|w|\|\nabla g\|_2/\ell_N$ in $L^2$. The sign in front of the last
integral permits the pointwise upper bound $f_\beta\le g_\beta$,
whose second moment is $1/(\pi\beta^2)$. This gives a constant
uniform in $\beta$.

When both rotated sites lie in the cap, their projected scaled
distance $d'$ satisfies $(1-r^2)d_{ij}^2\le (d')^2\le d_{ij}^2$ by
the gradient bound for the graph of $\iota$. Their normalized average
cutoff product $w_{ij}=(4\pi/D)\int\chi(Rx_i)\chi(Rx_j)\,dR$ belongs
to $[0,1]$ by Cauchy--Schwarz. Hence
$K(x_i,x_j)\le w_{ij}e^{-\pi t d_{ij}^2}$.
Restoring the Gaussian diagonal and using \eqref{eq:sphere-all-cal}
gives
\begin{equation}\label{eq:sphere-cap-compare}
 G_X(t)\ge\Theta_A(t)-C\left(\frac{r^2}t+
                              \frac{1}{Nr^2t^2}\right).
\end{equation}
Indeed $|\Theta_A'(t)|\le C/t^2$, by Poisson summation for $t\le1$
and exponential decay for $t\ge1$, so replacing $\beta$ by $t$ in
the theta term costs at most $Cr^2/t$.
Take $L=\log N$ and $r^2=\sqrt{L/N}$ for large $N$. Since
\[
 j_X-j_A=(G_X-\Theta_A+e^{-Nt}/t)/t,
\]
the integral of $(j_A-j_X)_+$ on $[1/L,L]$ is at most
$C(r^2L+L^2/(Nr^2))$, where $s_+=\max(s,0)$.
Below $1/L$, use $j_X\ge0$ and
$\Theta_A(t)-1/t=t^{-1}(\Theta_A(1/t)-1)$, since $A^*$ is a rotation
of $A$. Above $L$, use $j_X\ge -t^{-2}$.
The resulting tail integrals are $O(e^{-\pi a^2L})$ since
$\Theta_A(s)-1\le C e^{-\pi a^2s}$ for $s\ge1$. Therefore
\begin{equation}\label{eq:sphere-low-budget}
 \int_0^\infty(j_A-j_X)_+\,dt
          \le C N^{-1/2}(1+\log N)^{3/2}.
\end{equation}

\subsection{Recovery at each integer cardinality}
We prove the unconditional estimate
\begin{equation}\label{eq:sphere-ring-trial}
 H_N^*\le N^2W_2-\tfrac12 N\log N+C_A N+C N^{2/3}.
\end{equation}
For a site of third coordinate $z$, use the height variable
$x=(1+z)/2\in[0,1]$ and longitude $\phi\in[0,2\pi)$,
so $d\sigma=dx\,d\phi/(2\pi)$. Put
$v(x)=x(1-x)$, $u(x)=\frac12\log(x/(1-x))$, $y=\sqrt3/2$.
For large $N$ take $h=N^{-1/6}$, $K_0=\lceil\sqrt N\rceil$,
start at $x=K_0/N$, and let $x_{\rm top}=1-K_0/N$.
At the left end $x$ of each band choose
\[
 m=\operatorname{round}\sqrt{4\pi yNv(x)},\qquad d=m/N,\qquad
 n=\left\lfloor\frac{\min(hv(x),x_{\rm top}-x)}{d}\right\rfloor .
\]
Place $n$ equally spaced rings of $m$ equally spaced sites at the
midpoints of the intervals of width $d$ in $[x,x+nd]$. Rotate
successive rings alternately by $0,\pi/m$, and add to the whole band
an independent uniform longitude shift. Advance to the end of the
band and stop after the first band truncated by $x_{\rm top}-x$,
allowing this last band to have no rings. Throughout the construction
$Nv(x)\ge c\sqrt N$, $d\asymp\sqrt{v(x)/N}$, and $hv(x)/d\ge cN^{1/12}$.
Each untruncated band has width at least $hv(x)/2$ and
$|v(s)-v(x)|\le hv(x)$ throughout it. The process terminates since it
consumes at least one site per such band. The uncovered area fraction
$\rho$ is at most $2K_0/N+C/\sqrt N$ and $N\rho$ is an integer.
Draw exactly $N\rho$ independent uniform sites in the uncovered region,
independently of the bands. All sites are distinct almost surely.
Writing $d$ for each band's own mesh, we have
\begin{equation}\label{eq:sphere-band-cost}
 \sum_{\rm bands}d\le \frac{C}{\sqrt N}+
 \frac{C}{h\sqrt N}\int_0^1\frac{ds}{\sqrt{v(s)}}\le\frac C{h\sqrt N}.
\end{equation}
For a full band this follows by integrating the lower bound for its
width with $v(s)\asymp v(x)$; the possible truncated band costs
$O(N^{-1/2})$.

We compute the logarithmic energy of these rings. For $x\ge s$ the
chord between $(x,\phi)$ and $(s,\phi')$ is
\[
 2\sqrt{x(1-s)}\,\big|1-e^{-[u(x)-u(s)]}e^{i(\phi-\phi')}\big|.
\]
Thus the negative logarithm averaged in the angular difference is
\[
 k(x,s)=-\log 2-\tfrac12\log\max(x,s)
                     -\tfrac12\log(1-\min(x,s)).
\]
Let $\mathcal T$ be the set of ring heights. For $t\in\mathcal T$ write
$I_t$ for its interval, $d_t=m_t/N$ for the width, and
$\lambda_t=m_t^2/(4\pi Nv(t))$. The expected one-site measure,
normalized to mass one, is uniform in longitude and has height
marginal $dx+\nu$, where
\[
 \nu=\sum_{t\in\mathcal T}\big(d_t\delta_t-\mathbf1_{I_t}\,dx\big),
 \qquad U(s)=\nu([0,s]).
\]
The independent double integral with this marginal is
\[
 W_2+\iint k(x,s)\,d\nu(x)d\nu(s)
       =W_2+\int_0^1\frac{U(s)^2}{2v(s)}\,ds .
\]
The constant potential of $\sigma$ eliminates the cross term.
For the last equality write $-\log\max(x,s)=\int_{\max(x,s)}^1 dz/z$
and $-\log(1-\min(x,s))=\int_0^{\min(x,s)}dz/(1-z)$, and use that
$\nu$ has mass zero. On each $I_t$ the centered sawtooth has
$\int_{I_t}U(s)^2\,ds=d_t^3/12$, whence, as a contribution to
the energy divided by $N$,
\begin{equation}\label{eq:sphere-ring-radial}
 N\int_{I_t}\frac{U(s)^2}{2v(s)}\,ds
       =d_t\left[\frac{\pi\lambda_t}{6}+O\big(d_t/v(t)\big)\right].
\end{equation}
Indeed $v$ changes by at most $d_t$ there, and
$|\lambda_t-y|\le C(h+(Nv(t))^{-1/2})\le Ch$ from rounding and
variation across the band.

There are three corrections to the independent double integral
multiplied by $N^2$. On an individual ring of $m$ sites the correction
is $-m[k(t,t)+\log m]$, because
$\prod_{j=1}^{m-1}|1-e^{2\pi ij/m}|=m$. After division by $N$ this is
$d_t[-\frac12\log N-\frac12\log(\pi\lambda_t)]$.
Two distinct rings in one band, with heights $t$ and $t+rd$ for
integer $r\ge1$, contribute an extra $d V_r(m[u(t+rd)-u(t)])$ to
the normalized energy, where
\[
 V_r(q)=-2\log|1-(-1)^r e^{-q}|.
\]
This follows by taking the product of $1-\zeta e^{2\pi ij/m}$ over
one ring, which gives $1-\zeta^m$, and counting both pair orders.
Rings in different bands have zero mean angular correction by their
independent shifts. Finally the $N\rho$ independent residual sites
contribute a correction $-\rho I_{\rm res}$ after division by $N$,
where $I_{\rm res}$ is the independent logarithmic double integral
for the normalized residual area measure. This is at most $\rho\log2$
since every chord is at most $2$.

Within a band, $u'=1/(2v)$ and $|u''|\le C/v(t)^2$. Thus
\[
 m[u(t+rd)-u(t)]\ge cr,\qquad
 |m[u(t+rd)-u(t)]-2\pi\lambda_t r|\le C r^2d/v(t).
\]
As $|V_r'(q)|\le Ce^{-cr}$ for $q\ge cr$, replacing the argument
by $2\pi\lambda_t r$ costs $C d_t^2/v(t)$ after summing in $r$ at $t$.
The total of these errors and those in \eqref{eq:sphere-ring-radial}
is $O(N^{-1/2})$, because $d_t/v(t)\le C/\sqrt{Nv(t)}$ and
$\int_0^1v(s)^{-1/2}\,ds<\infty$. Extending each right-neighbor sum to
all $r\ge1$ costs at most $Cd\sum_{r\ge1}\min(n,r)e^{-cr}\le C'd$
per band, covered by \eqref{eq:sphere-band-cost}.
The resulting finite constant per unit ring mass is
\[
 C(\lambda)=\pi\lambda/6-\tfrac12\log(\pi\lambda)
       -2\sum_{r\ge1}\log|1-(-1)^r e^{-2\pi\lambda r}|.
\]

To identify this constant and its first variation, put
$A_\lambda=\lambda^{-1/2}(\Z+(1/2+i\lambda)\Z)$ and
$\widetilde Z_\lambda(s)=\lambda^{-s/2}Z_{A_\lambda}(s)$.
In the series for $\widetilde Z_\lambda$, the row of vertical
index zero is $2\zeta(s)$, with $\zeta$ the Riemann zeta function.
In the other rows, apply Poisson summation in the horizontal integer
to the Mellin integral of
$e^{-t((j+n/2)^2+n^2\lambda^2)}$. The horizontal frequency zero gives
\[
 \frac{2\sqrt\pi\,\Gamma((s-1)/2)}{\Gamma(s/2)}
                 \lambda^{1-s}\zeta(s-1),
\]
whose derivative at zero is $\pi\lambda/6$. Each remaining frequency
$k\ne0$ in row $n\ne0$ contributes to the derivative
$(-1)^{kn}e^{-2\pi|kn|\lambda}/(2|k|)$. Indeed
$(1/\Gamma(s/2))'|_{s=0}=1/2$ and
\[
 \int_0^\infty t^{-3/2}e^{-(n\lambda)^2t-\pi^2 k^2/t}\,dt
       =\frac{\sqrt\pi}{\pi |k|}e^{-2\pi|kn|\lambda}.
\]
The terms with $kn\ne0$ and their first derivatives converge normally
for $s$ near zero, locally uniformly in $\lambda>0$, by the exponential
decay of these Gaussian integrals after $t=\pi|k|v/(|n|\lambda)$.
Summing first in $|k|$ gives the logarithmic series above.
Using $\widetilde Z_\lambda(0)=2\zeta(0)=-1$,
$2\zeta'(0)=-\log(2\pi)$ and the factor $\lambda^{s/2}$ gives
$C(\lambda)=Z_{A_\lambda}'(0)+\frac12\log(4\pi)$. In particular
$C(y)=C_A$. The linear map from $A_y$ to $A_\lambda$ is
$\operatorname{diag}(\sqrt{y/\lambda},\sqrt{\lambda/y})$.
Its derivative at $y$ has trace zero, and the sum of $pp^T$ over each
sixfold orbit in $A_y$ is scalar. Hence
$\partial_\lambda Z_{A_\lambda}(s)|_{\lambda=y}=0$ for
$\operatorname{Re}s>2$ by differentiating each convergent orbit sum.
The preceding Poisson formula continues this identity to $s=0$ and
allows a derivative in $s$ there. This gives $C'(y)=0$. The displayed
series for $C$ has bounded second derivative near $y$, so
$C(\lambda_t)=C_A+O(h^2)$.

The total ring mass is $1-\rho$. Combining the preceding estimates
therefore gives
\[
 \frac{\mathbb E H_N-N^2W_2}{N}+\tfrac12\log N-C_A
  \le C\big(h^2+(h\sqrt N)^{-1}+N^{-1/2}(1+\log N)\big)
  \le C'N^{-1/3}.
\]
Taking the infimum over configurations proves \eqref{eq:sphere-ring-trial}.
The finitely many smaller $N$ are included by enlarging the constant.

\subsection{From the Gaussian deficit to short pairs}
If $X^*$ minimizes $H_N$, \eqref{eq:sphere-budget-id} gives
$J_X-J_{X^*}=2\Delta_N$. Equations \eqref{eq:sphere-ring-trial}
and \eqref{eq:sphere-low-budget} give the two finite budgets
\[
 J_{X^*}-J_A\le CN^{-1/3},\qquad
 \int_0^\infty(j_A-j_X)_+\,dt\le C N^{-1/2}(1+\log N)^{3/2}.
\]
Adding the signed integral and its negative part therefore gives
\[
 \int_0^\infty(j_X-j_A)_+\,dt\le E_N,\qquad
 E_N=2\Delta_N+C_0 N^{-1/3},
\]
with an absolute $C_0$ sufficiently large. Define the short-pair moment
$M_N=N^{-1}\sum_{i\ne j}(1-bd_{ij}^2)_+^2$. In the cap construction,
take $r=N^{-1/4}$. If \eqref{eq:sphere-short-margin} holds at
$\beta=t/(1-r^2)$ and $1/2\le t\le2$, then
\begin{equation}\label{eq:sphere-short-moment}
 c' M_N\le G_X(t)-\Theta_A(t)+C N^{-1/2}.
\end{equation}
For $d_{ij}<a$ the difference between the spherical Gaussian and the
cap kernel contains contributions from weight $w_{ij}$ with
$d'\le d_{ij}$, and from the unused weight $1-w_{ij}$.
The former gives at least $w_{ij}c(1-bd_{ij}^2)^2$ by
\eqref{eq:sphere-short-margin}, and the latter at least
$(1-w_{ij})e^{-2\pi a^2}(1-bd_{ij}^2)^2$. Summing over ordered
pairs gives \eqref{eq:sphere-short-moment} from the row estimate
used in \eqref{eq:sphere-cap-compare}, with $c'=\min(c,e^{-2\pi a^2})$.

In the uniform-margin case $\beta\in[1,2]$ for
$5/4\le t\le3/2$ and large $N$. Integrating
\eqref{eq:sphere-short-moment} in $dt/t$ over this fixed interval
gives $M_N\le C(E_N+N^{-1/2})$, since
$(G_X-\Theta_A)/t\le j_X-j_A$.
With only the scale-one margin take $t_0=1-r^2$.
Put $v_0=(G_X(t_0)-\Theta_A(t_0))_+$ and
$L_0=\sup_{[1/2,1]}|\Theta_A'|$.
If $v_0>0$, on the interval to the left of $t_0$ of length
$\min(1/4,v_0/[2(1+L_0)])$ we have $G_X-\Theta_A\ge v_0/2$.
This follows from monotonicity of $G_X$ and the derivative bound for
$\Theta_A$, since $t_0\ge3/4$ for large $N$.
Thus $E_N\ge c v_0\min(1,v_0)$ and, when $E_N\le1$,
\eqref{eq:sphere-short-moment} gives
$M_N\le C(\sqrt{E_N}+N^{-1/2})$.

\subsection{From short pairs to the actual Voronoi cells}
For every configuration the following deterministic estimate holds:
\begin{equation}\label{eq:sphere-vor-mom}
 D_N/N\le C\big(\sqrt{M_N}+N^{-1}\big).
\end{equation}
To see this, set $r_* =a/(2\ell_N)$ and
$r_i=\min(r_*,\frac12\min_{j\ne i}d_g(x_i,x_j))$.
Each $V_i$ contains the geodesic disk of radius $r_i$ about $x_i$.
Assume first that the Euclidean convex hull of the sites has
dimension three. Every site is an exposed vertex since the unit
sphere is strictly convex. Its normal cone intersected with $S^2$
is $V_i$, because geodesic proximity maximizes the Euclidean dot
product. Thus $k_i$, the number of positive-length edges of $V_i$,
is the degree of that hull vertex, and $k_i\ge3$.
Euler's formula and the minimum of three edges per hull face give
$\sum_i k_i\le6N-12$, including configurations with nonsimplicial faces.

Write $F(k)=k\tan(\pi/k)$ for real $k\ge3$. For large $N$,
$8r_*<1/2$, and we claim the area inequality
\[
 |V_i|\ge c_* r_i^2 F(k_i),\qquad c_*=\cos^3(8r_*).
\]
If $V_i$ lies in the geodesic cap of radius $8r_*$ about $x_i$,
central projection onto its tangent plane gives a convex $k_i$-gon
containing a Euclidean disk of radius $\tan r_i$. The inverse area
Jacobian at angular radius $s$ is $\cos^3 s\ge c_*$. For a plane
polygon containing a unit disk centered at the origin, move the
support lines inward until tangent. The successive outward normals
have angular gaps $\theta_j<\pi$ with sum $2\pi$, since the polygon
is bounded. The new polygon has area
$\sum_j\tan(\theta_j/2)\ge k_i\tan(\pi/k_i)$ by convexity, and is
contained in the original polygon. This proves the claim in the cap.
If $V_i$ extends beyond the cap, choose a point of $V_i$ at angular
distance $8r_*$ from $x_i$ on such a radial segment, and two points
at distance $r_i$ in opposite directions perpendicular to this segment.
Their spherical triangle lies in both $V_i$ and the cap by geodesic
convexity. Its projected area is $\tan(8r_*)\tan r_i
\ge8r_*r_i\ge F(3)r_i^2$, which proves the claim also in this case.

Let $w_i=\max_{j\ne i}(1-bd_{ij}^2)_+$. Chord distance is at most
geodesic distance, so $r_i^2\ge r_*^2(1-w_i)$. Also
$\sum_i w_i\le N\sqrt{M_N}$ by Cauchy--Schwarz.
The function $F$ is decreasing, and its strict convexity follows from
\[
 F''(k)=2\pi^2 k^{-3}\sec^2(\pi/k)\tan(\pi/k)>0 .
\]
Consequently the gap from its tangent at six at any other integer
$k\ge3$ is at least
$g_0=\min_{k\in\{5,7\}}[F(k)-F(6)-F'(6)(k-6)]>0$.
Since the sum of $k_i-6$ is nonpositive, we obtain
\begin{align*}
 \sum_i F(k_i)&\ge NF(6)+g_0D_N,\\
 4\pi&\ge c_* r_*^2\big(NF(6)+g_0D_N-F(3)N\sqrt{M_N}\big).
\end{align*}
Now $Nr_*^2F(6)=4\pi$ and $c_*^{-1}-1=O(N^{-1})$,
proving \eqref{eq:sphere-vor-mom}. If the sites are coplanar they
belong to one circle of circumference at most $2\pi$ for $N\ge3$.
At least $N/2$ of the consecutive arcs have length at most $4\pi/N$.
Their scaled chord lengths are at most $4\pi\ell_N/N\le a/2$ for
large $N$. Hence $M_N\ge(1/2)(1-1/4)^2=9/32$ and
\eqref{eq:sphere-vor-mom} follows from $D_N\le N$. Small $N$ are
absorbed by the term $C/N$.

Finally insert the two short-pair bounds into
\eqref{eq:sphere-vor-mom}. When $E_N>1$ either $N$ is bounded or
$\Delta_N$ is bounded from below by an absolute positive constant,
and $D_N/N\le1$ suffices. This proves Corollary~\ref{cor:spherical-rate}.

\paragraph*{Declarations.}
\emph{AI usage.} The author used OpenAI's ChatGPT and Codex to help develop
and check parts of the mathematical arguments, draft and revise the text,
and write and run code for the numerical experiments and figures.
The author takes full responsibility for the paper.
\emph{Data and provenance.} The numerical data and code are available in the
\href{https://github.com/qihao-cheng/Abrikosov-LLL}{public GitHub repository}.
The working draft in
\href{https://github.com/qihao-cheng/Abrikosov-LLL/blob/29f24fdce994ed1bf5558b639113504e1fb05a12/paper/merged/torus.tex\#L232-L267}{commit \texttt{29f24fd}}
(4 November 2026) records the author's independent derivation of the sharp
magnetic-periodic bound from the Gaussian certificate of~\cite{atomic}.

\end{document}